\let\KernelLabel\label%
\documentclass[aps,prl,reprint,superscriptaddress,floatfix]{revtex4-2}
\let\label\KernelLabel
\usepackage{graphicx}
\usepackage{microtype}
\usepackage{amsmath,amssymb}
\usepackage{hyperref}
\usepackage{orcidlink}
\hypersetup{hidelinks}
\makeatletter%
\def\@bibdataout@aps{\immediate\write\@bibdataout{@CONTROL{apsrev42Control,author="48",editor="1",pages="0",title="\longbibliography@sw{0}{}",year="1"}}\if@filesw\immediate\write\@auxout{\string\citation{apsrev42Control}}\fi}
\makeatother

\AddToHook{cmd/thebibliography/after}{\rightskip=0pt plus 1.2em\relax}

\newcommand{\RE}{\operatorname{Re}}
\newcommand{\IM}{\operatorname{Im}}
\newcommand{\FP}{\operatorname{FP}}
\makeatletter%
\newenvironment{smtable}[1][0.7\textwidth]{\par\addvspace{\intextsep}\noindent\hfil\begin{minipage}{#1}\small\def\@captype{table}\centering}{\end{minipage}\hfil\par\addvspace{\intextsep}}
\newenvironment{smfigure}[1][0.8\textwidth]{\par\addvspace{\intextsep}\noindent\hfil\begin{minipage}{#1}\small\def\@captype{figure}\centering}{\end{minipage}\hfil\par\addvspace{\intextsep}}
\makeatother

\begin{document}

\title{Odd-Order Nonlinear Overtone Resonances in Black Hole Ringdown}

\author{Alan Zhang\orcidlink{0009-0000-1187-0755}}
\email{zhana142@mcmaster.ca}
\affiliation{Department of Physics and Astronomy, McMaster University, Hamilton, Ontario L8S 4M1, Canada}
\affiliation{Perimeter Institute for Theoretical Physics, Waterloo, Ontario N2L 2Y5, Canada}

\begin{abstract}
Only odd-order products of Kerr quasinormal modes can resonate with overtones on the same damping ladder. A cubic tone of the dominant $(2,2)$ mode nearly coincides with the first overtone. This enhances the coupling but makes the two tones hard to distinguish. In a merger simulation the predicted cubic amplitude is a tenth of the overtone's. A linear fit absorbs it as a 0.2\% frequency shift. Near extremality, exterior reflection breaks the symmetry that protects the overtone. The dominant mode also produces a distinct cubic tone in the $(6,6)$ harmonic. We isolate it by subtracting the quadratic signal predicted from lower harmonics. In four simulations the cubic coupling agrees with Kerr to 2\% in modulus and leads in phase by about $2^\circ$. Combining heavy-seed mergers over one mission, we forecast sensitivities of up to $13\sigma$ for LISA, $23\sigma$ for Taiji and $7\sigma$ for TianQin.

\end{abstract}

\maketitle

\textit{Introduction}---What does an overtone fit measure near a nonlinear resonance? The mass and spin of the remnant fix its quasinormal modes (QNMs)~\cite{Berti:2009kk,Berti:2025hly}, so measuring several modes tests the Kerr metric~\cite{Dreyer:2003bv}. Overtones of the dominant $(\ell,m)=(2,2)$ harmonic fit simulations from the strain peak onward~\cite{Giesler:2019uxc}. Near-peak fits to GW150914 were debated~\cite{Isi:2019aib,Cotesta:2022pci}. The data after the peak of GW250114 are consistent with the fundamental and its first overtone~\cite{LIGOScientific:2025rlw,LIGOScientific:2025obp}.

The same interval contains quadratic QNMs in theory and simulations~\cite{Cheung:2022rbm,Mitman:2022qdl,Cheung:2023vki,Bucciotti:2024zyp,Ma:2024qcv,Bourg:2024jme,Khera:2024bjs,Giesler:2024hcr}, and evidence for them has been reported in GW250114~\cite{Wang:2026gw250114}. Calculations reach third order on Kerr~\cite{Khera:2026cub,Khera:2026rxn} and arbitrary order on Schwarzschild~\cite{Chen:2026wlo}. Cubic residues factorize at intermediate poles~\cite{Zhu:2026kka}. Fits to simulations have identified a cubic tone in the (6,6) harmonic~\cite{Dyer:2025hdt}. Cubic tones can decay almost as fast as overtones~\cite{Khera:2026cub}.

Nonlinear evolutions of perturbed black holes show third-order changes in mode amplitudes~\cite{Zhu:2024dyl}. With varying mass and spin, fits could not separate a component at three times the fundamental's damping rate from the first overtone~\cite{May:2024rrg}. Related predictions include third-order quasi-resonances in the eikonal limit~\cite{Fransen:2025cgy} and a pseudo-resonant channel in the limit of many spacetime dimensions~\cite{Emparan:2026lss}.

Equal damping alone does not imply resonance. A product at a quasinormal frequency $\omega$ that excites the mode produces a term proportional to $\tau e^{-i\omega\tau}$. Its coefficient is the drive. An analogous coincidence of radial exponents in static tides produces cubic Love numbers~\cite{Bucciotti:2026ydb,Zhang:2026cln,ParraMartinezPodo2026} and, at extremality, horizon logarithms~\cite{Zhang:2026cln,ZhangZhouLong}.

\begin{figure}[t]
\centering
\includegraphics[width=\columnwidth]{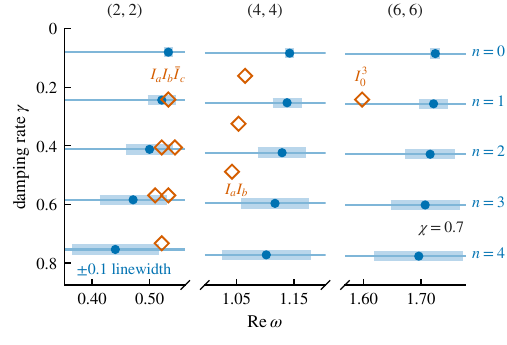}
\caption{Quasinormal frequencies of unit-mass Kerr at spin 0.7, in broken $m=2,4,6$ windows of equal scale. Circles mark $(m,m,n)$ modes, with $I_n=(2,2,n)$. Bands at damping rate $\gamma=-\operatorname{Im}\omega$ span $\pm0.1\gamma$ in real frequency. Diamonds mark products of $I_0,I_1$, with overbars for conjugation. Cubic products $I_aI_b\bar I_c$ (left) land on rungs $n_t=a+b+c+1$, 0.05 to 0.11 linewidths from the modes. Quadratics $I_aI_b$ (middle) fall between rungs, at least 0.22 linewidths from any mode. The cube $I_0^3$ (right) shares the first (6,6) overtone rung but misses the mode by 0.49 linewidths.}
\label{fig:ladder}
\end{figure}

We derive an odd-order selection rule and compute the drive in third-order Kerr gravity. Two cubic products of the dominant mode decay equally fast (Fig.~\ref{fig:ladder}). The product with one conjugate hides in the first overtone. The cube allows a direct measurement in the $(6,6)$ harmonic.

\textit{Half-integer ladders}---On Kerr of unit mass and spin $\chi$, linear perturbations with dependence $e^{-i\omega t+im\phi}$ decay at rate $\gamma=-\operatorname{Im}\omega>0$. The overtone index in $(\ell,m,n)$ is $n=0,1,\ldots$, with 0 the fundamental and 1 the first overtone. Write $I_n=(2,2,n)$. At fixed multipole the spectrum obeys
\begin{equation}
 \omega_n = R - i\,(n+\tfrac12)\,\Gamma + \xi_n ,
 \label{eq:ladder}
\end{equation}
with small residuals $\xi_n$ in two regimes~\cite{Berti:2009kk}. At large $L=\ell+\tfrac12$, photon-sphere waves have $R/L$ and $\Gamma$ set by the real frequency and Lyapunov exponent of the unstable spherical photon orbit~\cite{Cardoso:2008bp,Dolan:2009nk,Dolan:2010wr,Yang:2012he}. Near extremality, as $\epsilon=\sqrt{1-\chi^2}\to0$, corotating families with a real near-horizon parameter $\delta$, which we call principal~\cite{SM}, have zero-damped modes with $\Gamma=\epsilon/2$, the surface gravity at leading order~\cite{Hod:2008zz,Yang:2013uba,Casals:2019vdb}. They include the dominant (2,2) family.

A product of $p$ unconjugated and $q$ conjugated modes (sets $\mathcal U,\mathcal C$) radiates at frequency and azimuth
\begin{equation}
 \Omega=\sum_{i\in\mathcal U}\omega_i-\sum_{j\in\mathcal C}\bar\omega_j ,\qquad
 m_\Omega=\sum_{i\in\mathcal U}m_i-\sum_{j\in\mathcal C}m_j .
 \label{eq:product}
\end{equation}
Conjugation subtracts real parts while every factor adds its damping rate. Within one non-axisymmetric family, matching the azimuth and the leading damping rate requires
\begin{equation}
 p=q+1 ,\qquad n_t=\sum_i n_i+q .
 \label{eq:rule}
\end{equation}
Only odd orders, $p+q=2q+1$, qualify. At cubic order the leading frequency and damping cancel in the detuning $\Delta=\Omega-\omega_t$. Only the small residuals $\xi_n$ remain. In Fig.~\ref{fig:ladder} the detuning separates each cubic diamond from the circle on its rung. We measure the separation in target linewidths, $d=|\Delta|/\gamma_t$. Quadratic products have integer damping levels and fall between rungs. At spin 0.7, $2\omega_{220}$ lies 0.46 linewidths from the nearest (4,4) mode~\cite{SM}.

\begin{figure}[t]
\centering
\includegraphics[width=\columnwidth]{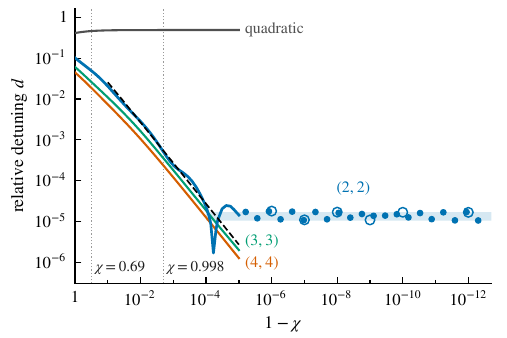}
\caption{Relative detuning $d$ of $(\ell,\ell,0)^2\overline{(\ell,\ell,0)}\to(\ell,\ell,1)$ against $1-\chi$ from Schwarzschild toward extremality, for $\ell=2$ (blue) and $\ell=3,4$ (green, vermilion). Curves use continued fractions. Near extremality the (2,2) circles use direct integration (filled) and the Mano-Suzuki-Takasugi series (open). For (2,2), the dashed line is $d=0.134\,\epsilon^2$, the band marks the reflection floor from $1.0\times10^{-5}$ to $1.7\times10^{-5}$, and the dip between them comes from interference in Eq.~\eqref{eq:nhek}. The (3,3) and (4,4) floors lie below the frame. Gray gives the distance of $2\omega_{220}$ from the nearest (4,4) mode. Dotted verticals mark spin 0.69, representative of the remnants of GW150914 and GW250114, and the Thorne limit 0.998.}
\label{fig:detuning}
\end{figure}

\textit{Detuning and the far-zone floor}---Both limits admit a closed form for the detuning~\cite{SM}. At the photon sphere the residuals $\xi_n$ are polynomials in $n+\tfrac12$~\cite{Dolan:2009nk,Dolan:2010wr} whose leading terms cancel between the product and its target, and $d$ falls as $1/L$. For $I_0^2\bar I_0\to I_1$, exact Teukolsky frequencies~\cite{Teukolsky:1973ha,Leaver:1985ax,Stein:2019mop} give $d=0.1017$ for Schwarzschild and 0.0475 at spin 0.7.

Near extremality, matching the throat to the far zone~\cite{Mano:1996vt,Hod:2008zz,Yang:2013uba,Casals:2019vdb} yields
\begin{equation}
 \Delta = H\epsilon^3 + \tfrac{\epsilon}{2}\big[(1+2i\delta)b_0-\bar b_0\big] + O(\epsilon^4,|b_0|\epsilon^2\log\epsilon,|b_0|^2\epsilon),
 \label{eq:nhek}
\end{equation}
where the leading far-zone reflection amplitude $b_0$ has constant modulus and phase $\mathrm{const}-2\delta\log\epsilon$. All terms of order $\epsilon$ and $\epsilon^2$ independent of $b_0$ cancel. For (2,2) the smooth Mano-Suzuki-Takasugi term $H\epsilon^3$~\cite{Mano:1996vt} gives $d=0.134\,\epsilon^2$, the dashed line of Fig.~\ref{fig:detuning}. Below $1-\chi\sim10^{-5}$ reflection takes over, and $d$ oscillates in $\log\epsilon$ between $1.0\times10^{-5}$ and $1.7\times10^{-5}$ down to extremality. Searches across intermediate spins find no exact coincidence on a principal ladder~\cite{SM}.

\textit{Resonant response}---Consider a source at frequency $\Omega$ near an overtone pole $\omega_t$. Switching it on at $\tau=0$ excites the difference quotient $(u-v)/(i\Delta)$ of $u=e^{-i\omega_t\tau}$ and $v=e^{-i\Omega\tau}$. It tends to $\tau u$ as $\Delta\to0$. Adding the free overtone gives
\begin{equation}
 \psi=B\,u+C\,v=B_{\rm d}\,u+K\,\frac{u-v}{i\Delta} ,
 \label{eq:pair}
\end{equation}
with $B_{\rm d}=B+C$ and $K=-i\Delta C$. The split amplitudes $B$ and $C$~\cite{Khera:2026cub} determine the dressed overtone $B_{\rm d}$ and the drive $K$. At a simple pole the residue fixes the limiting drive. The regular response also contributes at finite detuning. Since $C=iK/\Delta$, the split amplitudes grow as $1/d$ at fixed nonzero drive and fixed linewidth. Their divergent parts cancel in the waveform, leaving $B_{\rm d}$ and $K$ finite.

Scalar models show the mechanism~\cite{SM}. On the exact P\"oschl-Teller ladder~\cite{Ferrari:1984zz}, quadratic couplings give no secular term, while a cubic vertex that is odd about the barrier peak gives the $\tau e^{-i\omega_1\tau}$ term. For $\Box\phi=\lambda\phi^3$ on Kerr, the first-overtone pole supplies 96\% to 97\% of the (2,2) cubic amplitude up to spin 0.9.

\begin{figure}[t]
\centering
\includegraphics[width=\columnwidth]{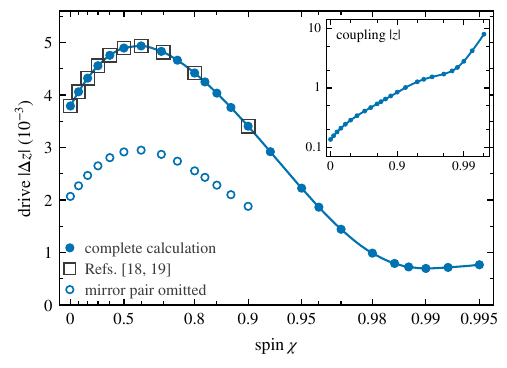}
\caption{Modulus of the drive $-i\Delta z$ of $I_0^2\bar I_0$ in the spherical (2,2) strain against spin. Filled circles give the full calculation with a solid interpolation. Squares show the results of Refs.~\cite{Khera:2026cub,Khera:2026rxn} from their data~\cite{KheraYang:2026data}. Open circles omit the channels pairing the mirror with its conjugate. The inset shows the modulus of $z$ on a logarithmic scale.}
\label{fig:coupling}
\end{figure}

For $I_0^2\bar I_0$ in vacuum Kerr we compute the metric sourced by $I_0I_0$ ($m=4$) and $I_0\bar I_0$ ($m=0$) at second order, then solve the third-order Teukolsky equation~\cite{SM}. The neutral frequency lies on the radial branch cut. We average the two lateral continuations, which differ by 0.2\% of the result at spin 0.69~\cite{Khera:2026cub,Khera:2026rxn}. For a fundamental of amplitude $A_0$ in the spherical (2,2) strain, the cubic tone in that harmonic is $C=z|A_0|^2A_0$, with
\begin{equation}
 z(0)=0.135+0.017i,\qquad z(0.692)=0.398+0.090i
 \label{eq:kerr}
\end{equation}
at spins 0 and 0.692, the latter for the GW150914-like remnant in SXS:BBH:0305. Figure~\ref{fig:coupling} shows $|z|$ through spin 0.995 in the inset. At zero spin the Regge-Wheeler-Zerilli value agrees with the Kerr calculation to 0.2\% and with a time evolution requiring no analytic continuation. At 0.692 the numerical error is $10^{-4}$~\cite{SM}.

A real, reflection-symmetric perturbation includes the mirror of each mode. The $m=0$ second-order field is real only if the mirror pairs with its own conjugate. Up to spin 0.9 the corresponding cubic terms raise $|z|$ by a factor of 1.7 to 1.8~\footnote{The first version of Ref.~\cite{Khera:2026cub} (arXiv:2610.20547v1) omitted these terms. Section~S9 of the Supplemental Material~\cite{SM} compares with both versions.}. Our values agree with the independent calculation of Refs.~\cite{Khera:2026cub,Khera:2026rxn} to $10^{-4}$ at the ten spins the two share, from 0 to 0.9~\cite{KheraYang:2026data,SM}, and continue to spin 0.995.

From spin 0 to 0.8 the coupling $|z|$ grows fourfold as the pole approaches. The drive $-i\Delta z$ in Fig.~\ref{fig:coupling} stays nearly constant in modulus, between $3.8\times10^{-3}$ and $4.9\times10^{-3}$. From spin 0.8 to 0.99 the drive falls sixfold. It stays near $7\times10^{-4}$ through spin 0.995, where $|z|=8.0$.

\textit{What an overtone fit measures}---In SXS:BBH:0305~\cite{Boyle:2019kee}, $3M_{\rm i}$ after the strain peak ($M_{\rm i}$ is the initial mass), the predicted cubic amplitude is a quarter of the fundamental's and a tenth of the fitted overtone's~\cite{Khera:2026cub}. The damping rates differ by only $|\operatorname{Im}\Delta|$. Delaying the fit cannot separate the tones.

Imposing the predicted cubic coupling changes the fitted overtone amplitude by a tenth. A linear fit measures the sum $B_{\rm d}$ to leading order. This sum and the drive $K$ are well conditioned. For a response starting from zero, $K\tau$ contributes only 0.5\% of the overtone per damping time. Absorbing the drive into the overtone frequency shifts it by $iK/B_{\rm d}$, or $-0.19\%$ in real frequency and $-0.29\%$ in damping rate.

In a two-mode fit the shift alone would reach one standard deviation at a ringdown signal-to-noise ratio near 500. In this simulation omitted radiation biases the fit fifty times as much. Fitting enough overtones to remove the bias absorbs the drive. The $\pm30\%$ constraint from GW250114~\cite{LIGOScientific:2025rlw} exceeds the shift by more than a factor of a hundred. Such fits cannot isolate the drive even with planned detectors~\cite{SM}. In free-frequency searches of simulations, the lowest quadratic tones outlast the overtone and were found in the dominant harmonic~\cite{Giesler:2024hcr}. No cubic tone was reported on its rung.

\textit{Near-horizon protection}---Why does the drive fall as the detuning shrinks? In the near-extremal Kerr throat~\cite{Bardeen:1999px,Porfyriadis:2014fja,Gralla:2018xzo}, $\mathrm{SL}(2,\mathbb R)$ symmetry makes the fundamental zero-damped mode of a principal family a highest-weight primary of weight $h=\tfrac12-i\delta$ and the first overtone its descendant, of weight $h+1$ and the same Casimir $h(h-1)$. Conjugation maps $h$ to $\bar h=1-h$. A covariant source built from two fundamentals and one conjugate is a primary of weight $w$. It shares the overtone's leading frequency but has a different Casimir,
\begin{equation}
 w=2h+\bar h=h+1,\qquad w(w-1)-h(h-1)=2h\neq0 .
 \label{eq:casimir}
\end{equation}
Since the Casimir commutes with the throat wave operator, the mismatch forces the pole residue to vanish in the absence of reflection. Explicit throat calculations confirm the selection rule for scalar vertices and for sources of spin weight $-1$ and $-2$~\cite{SM}. For static tides on extremal Reissner-Nordstr\"om the cubic product matches a primary of another multipole exactly, forcing horizon logarithms and cubic Love numbers~\cite{Zhang:2026cln,ZhangZhouLong}.

In gravity the neutral field sourced by $I_0\bar I_0$ has a weight-one component. A Noether identity keeps the boundary clock of the isolated throat at rest~\cite{Maldacena:2016upp,SM}. From spin 0.97 to 0.995 the ratio of the first-overtone and fundamental pole residues agrees with the primary prediction $-i\Delta/\kappa$ to about 20\%, where $\kappa$ is the surface gravity~\cite{SM}.

Far-zone reflection breaks the protection. It sets the detuning floor in Eq.~\eqref{eq:nhek}, drives the clock and rotates the phase of the outgoing strain~\cite{ZhangKerrSlow}. For the $(2,2)$ mode and its mirror we average the two neutral continuations. As $\log\epsilon$ winds, the scaled drive $\epsilon^2(-i\Delta z)/\kappa$ approaches a closed curve around the origin. Its limiting modulus stays above $2.29\times10^{-6}$~\cite{ZhangKerrSlow,SM}. The plateau in Fig.~\ref{fig:coupling} is a finite-spin effect.

\begin{figure}[t]
\centering
\includegraphics[width=\columnwidth]{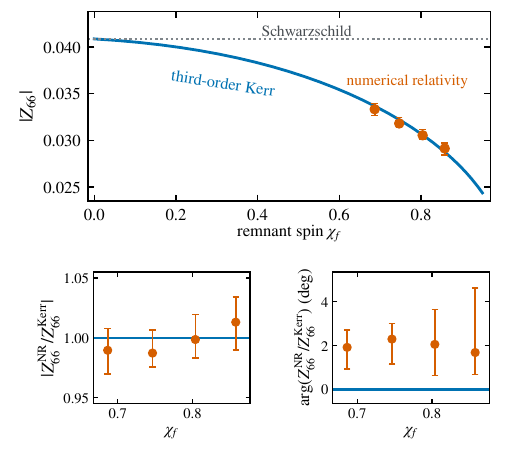}
\caption{Cubic coupling of $h_{22}$ into $h_{66}$. Numerical relativity (NR, circles), Kerr (solid) and Schwarzschild (dotted) above. The lower panels show the NR/Kerr ratio, with positive phase for an NR lead. Circles give complex medians over 21 fits of Eq.~\eqref{eq:reg} with seven starts spanning $12M_{\rm i}$ and three to five overtones. Bars span the central 68\% of overlapping fits.}
\label{fig:nr}
\end{figure}

\textit{The other cubic product}---The cube $I_0^3$ decays as fast as the product with one conjugate but oscillates three times as fast as the fundamental. At $m=6$ it shares the damping level of the first (6,6) overtone yet misses it by 0.30 linewidths for Schwarzschild and 0.48 at spin 0.69, mainly in real frequency. This separation lets us measure $Z_{66}$, the spherical (6,6) strain per $A_0^3$, in numerical relativity. Its calculation requires only the direct vertex and the $m=4$ exchange~\cite{SM}. For Schwarzschild $|Z_{66}|=0.0409$, in agreement with Ref.~\cite{Chen:2026wlo}. By spin 0.86 the modulus has fallen by 30\% (Fig.~\ref{fig:nr}).

In the remnant frame of SXS mergers with Cauchy-characteristic extraction~\cite{Boyle:2019kee,MaganaZertuche:2021syq,SXS:CCEcatalog} we fit the spherical (6,6) strain as
\begin{equation}
 h_{66}=\sum_k a_k\,e^{-i\omega_kt}+h^{(2)}_{66}+Z_{66}\,h_{22}^3 ,
 \label{eq:reg}
\end{equation}
where the free amplitudes $a_k$ multiply (6,6) modes, (7,6) modes mixed into this harmonic, and a constant. The linear parts of the measured lower harmonics and Kerr couplings fix $h^{(2)}_{66}$. The sole free nonlinear coefficient multiplies $h_{22}^3$, the measured harmonic cubed with percent-level overtone corrections~\cite{SM}.

Two quadratic controls check the fit. The coefficient of $h_{22}^2$ in $h_{44}$ agrees with Kerr to better than 1\%. For $h_{22}h_{44}$ in $h_{66}$ the simulations gave $0.538\pm0.010$ before theory gave 0.533. Four equal-mass mergers with equal aligned spins pass both controls and leave remnant spins from 0.69 to 0.86~\cite{SM}.

In Fig.~\ref{fig:nr} the moduli range from 0.987 to 1.013 times the Kerr prediction and fall with spin by 13\%, compared with 15\% in Kerr. Every fit at the highest spin lies below every fit at the lowest. The four median phases lead Kerr by $1.7^\circ$ to $2.3^\circ$. The lead recurs in curvature and decreases for later strain fits. Adding a quadratic product involving $(8,8)$ reduces the lead but leaves a dependence on the fit window~\cite{SM}.

For the nonspinning binary ($\chi_f=0.69$), the residual grows by a factor of 15 to 27 if we omit the Kerr cubic and 4 to 7 if we substitute its Schwarzschild value. Four more simulations at spins 0.43 to 0.55 pass two less stringent quadratic controls in curvature. Even when we refit the leading quadratic term, including the Kerr cubic reduces the pooled curvature residual by a factor of at least 1.88~\cite{SM}.

Earlier work identified a cubic tone at mass ratio 4~\cite{Dyer:2025hdt} and tested third-order couplings through waveform mismatches~\cite{Khera:2026cub}. Using the measured parents gives both modulus and phase. Repeating the fit in the dominant harmonic with $|h_{22}|^2h_{22}$ returns moduli from 0.2 to 8 against $|z|=0.41$. The larger, resonant coupling is the harder one to measure.

\begin{figure}[t]
\centering
\includegraphics[width=\columnwidth]{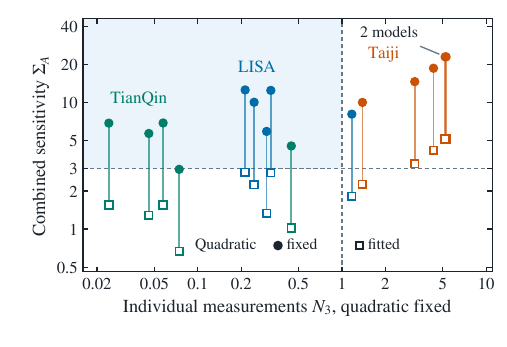}
\caption{Mission forecasts for $A$ in five heavy-seed models. Lines join rms sensitivities \mbox{$\Sigma_A=\sqrt{\langle I_{\rm mission}\rangle}$} with quadratic amplitude fixed and fitted. Brackets denote the mean total Fisher information over realizations of each population. $N_3$ counts expected individual $3\sigma$ measurements with fixed quadratic couplings. Shading marks $N_3<1$ and $\Sigma_A>3$. LISA and Taiji observe for four years, TianQin for five at half duty. Two Taiji forecasts overlap. One TianQin forecast falls just below threshold at $\Sigma_A=2.96$.}
\label{fig:missions}
\end{figure}

\textit{Measuring the cube across mergers}---In nearly equal-mass mergers the $(6,6)$ harmonic is mostly nonlinear for the first $20M_{\rm i}$ of ringdown. For mass ratios up to 1.5 and a signal-to-noise threshold of 5, LISA could detect the harmonic in 1.5 to 22 mergers per year for heavy seeds and fewer than one per decade for light seeds~\cite{LISA:2017pwj,Klein:2015hvg,Barausse:2020mdt,Barausse:2023yrx,Yi:2024elj,SM}.

We fit a common real multiplier $A$ of $Z_{66}(\chi_f)$ across mergers, with $A=1$ in general relativity. With quadratic couplings fixed by Kerr theory, nine of the fifteen heavy-seed forecasts in Fig.~\ref{fig:missions} predict fewer than one individual $3\sigma$ measurement per mission. Combining mergers lifts eight of the nine above $3\sigma$. Across all models the rms sensitivities reach 13, 23 and 7 standard deviations for LISA, Taiji and TianQin~\cite{Hu:2017mde,TianQin:2015yph,Shi:2024ttu,SM}. Fitting one complex quadratic amplitude per merger retains 5\% of the information, taking all nine below $3\sigma$.

\textit{Outlook}---Higher odd orders populate higher rungs. At $\chi=0.7$ the quintic $I_0^3\bar I_0^2$ lies 0.082 linewidths from $I_2$. A linear response proportional to $\tau e^{-i\omega\tau}$ can arise at an exceptional point~\cite{Motohashi:2024fwt,Yang:2025dbn}. Odd-order products occur across the spin range and contribute to nonlinear coupling near extremal horizons~\cite{Yang:2014tla,Iuliano:2024ogr}. With more waveforms, Eq.~\eqref{eq:reg} could test higher orders and a wider range of spins and mass ratios. The resonant drive itself calls for a different test. Evolving a single mode at two amplitudes~\cite{May:2024rrg,Zhu:2024dyl} would isolate it.

\begin{acknowledgments}
The author thanks Neev Khera and Huan Yang for correspondence and for making their channel-resolved couplings public. The author acknowledges graduate scholarship and research support through McMaster University. Research at Perimeter Institute is supported in part by the Government of Canada through the Department of Innovation, Science and Economic Development and by the Province of Ontario through the Ministry of Colleges, Universities, Research Excellence and Security. Some of the derivations and numerical code in this work were developed with AI tools, mainly Claude Code and Codex. The author checked all derivations, numbers and conclusions and takes full responsibility for this work.
\end{acknowledgments}

\textit{Data availability}---Code and data are available~\cite{KerrResCode}.

\onecolumngrid
\clearpage
\begin{center}
{\large\bfseries Supplemental Material for\\[3pt] ``Odd-Order Nonlinear Overtone Resonances in Black Hole Ringdown''}
\end{center}
\vspace{4pt}
\raggedbottom
\setlength{\intextsep}{10pt plus 3pt minus 2pt}
\setcounter{equation}{0}
\setcounter{figure}{0}
\setcounter{table}{0}
\setcounter{section}{0}
\setcounter{secnumdepth}{1}
\renewcommand{\theequation}{S\arabic{equation}}
\renewcommand{\thesection}{S\arabic{section}}
\renewcommand{\thetable}{S\arabic{table}}
\renewcommand{\thefigure}{S\arabic{figure}}
\renewcommand{\theHequation}{S\arabic{equation}}
\renewcommand{\theHsection}{S\arabic{section}}
\renewcommand{\theHtable}{S\arabic{table}}
\renewcommand{\theHfigure}{S\arabic{figure}}

\noindent Sections~\ref{sec:conv}--\ref{sec:nhek} treat the linear spectrum and the detunings, Sec.~\ref{sec:pair} the near-degenerate pair, and Secs.~\ref{sec:pt} and~\ref{sec:scalar} the barrier and scalar Kerr tests. Sections~\ref{sec:grav} and~\ref{sec:kerr3} give the third-order calculation on Schwarzschild and on Kerr, and Sec.~\ref{sec:obs} what overtone fits measure. Sections~\ref{sec:z66}--\ref{sec:lisa} treat the same-sign product: its coupling, the test in numerical relativity and the forecast for LISA, Taiji and TianQin. Section~\ref{sec:theorem} derives the protection in the isolated throat and relates it to the reflected Kerr response. The code and data are described in Ref.~\cite{KerrResCode}.

\section{Conventions and the two ladders}\label{sec:conv}

We use units with the remnant mass $M=1$, the spin $\chi=a/M$, the time dependence $e^{-i\omega t+im\phi}$, damping rates $\gamma=-\IM\omega>0$ and $\epsilon=\sqrt{1-\chi^2}$. Quasinormal modes (QNMs) $(\ell,m,n)$ are continued in spin from Schwarzschild, where $n$ is the overtone index; we write $I_n=(2,2,n)$. Gravitational perturbations have spin weight $s=-2$, the scalar models of Secs.~\ref{sec:pt} and~\ref{sec:scalar} have $s=0$, and spheroidal eigenvalues are normalized to ${}_sA_{\ell m}(0)=\ell(\ell+1)-s(s+1)$~\cite{Teukolsky:1973ha}.

A conjugated factor of a product enters its frequency as $-\bar\omega$; on a mode label a bar denotes this reflected pole, which also reverses $m$. For a product frequency $\Omega$ and a target $\omega_t$ we set
\begin{equation*}
\Delta=\Omega-\omega_t,\qquad D=i\Delta,\qquad d=|\Delta|/\gamma_t .
\end{equation*}
For fixed $(\ell,m)$ the overtones form approximately half-integer ladders,
\begin{equation}
\omega_n=R-iN\Gamma+u_n,\qquad N=n+\tfrac12,
\label{s:ladder}
\end{equation}
with small residuals $u_n$ in two regimes.

\paragraph{Photon orbit.} For $L=\ell+\frac12\to\infty$ at fixed $\mu=m/L$ and $N$, the modes are trapped at the unstable spherical photon orbit with azimuthal ratio $\mu$: $R=Lu_c(\mu)$, where $u_c$ combines the polar and precessional frequencies for an inclined orbit, and $\Gamma$ is the Lyapunov exponent of the orbit in coordinate time~\cite{Cardoso:2008bp,Dolan:2010wr,Yang:2012he}. Section~\ref{sec:eik} derives
\begin{equation*}
\RE u_n=(d_0+B_2N^2)/L,\qquad \IM u_n=(d_1N+C_3N^3)/L^2 .
\end{equation*}
Even at low $\ell$ the spectrum is close to a ladder. The ratio $\gamma_{\ell\ell1}/\gamma_{\ell\ell0}$, which is 3 on an exact ladder, lies between 2.7 and 3.3 at every entry of Table~\ref{tab:eik}.

\paragraph{Throat.} Near extremality put
\begin{equation*}
\Omega_H=\chi/[2(1+\epsilon)],\qquad h_a=[(1-\chi)/2]^{1/2}=\epsilon/2+O(\epsilon^3)
\end{equation*}
and
\begin{equation}
\delta^2=\tfrac74m^2-(s+\tfrac12)^2-{}_sA_{\ell m}(m/2).
\label{s:delta}
\end{equation}
The zero-damped modes with $m>0$ are~\cite{Hod:2008zz,Yang:2013uba,Casals:2019vdb}
\begin{equation}
\omega_n=m\Omega_H+h_a\,(m-\delta-iN+b_n)+o(\epsilon),
\label{s:zdm}
\end{equation}
where $b_n$ is a small shift due to reflection from the far zone (Sec.~\ref{sec:nhek}). Without $b_n$ this is Eq.~\eqref{s:ladder} with $R=m/2-\epsilon\delta/2$ and $\Gamma=\epsilon/2$, the surface gravity at leading order. Families with real $\delta$ are principal; for $\delta=i\eta$ (supplementary families) the damping is $\frac\epsilon2(N+\eta)$, off the half-integer ladder. For $s=-2$, Table~\ref{tab:sync} gives the synchronous eigenvalues ${}_{-2}A_{\ell m}(m/2)$ and $\delta$.

\begin{smtable}[0.5\textwidth]
\caption{Synchronous eigenvalues ${}_{-2}A_{\ell m}(m/2)$ and $\delta$ of Eq.~\eqref{s:delta} for $s=-2$.}
\label{tab:sync}
\begin{ruledtabular}
\begin{tabular}{lll}
$(\ell,m)$ & ${}_{-2}A_{\ell m}(m/2)$ & $\delta$\\ \hline
$(2,2)$ & $0.543690376$ & $2.050928966$\\
$(3,3)$ & $5.695722352$ & $2.793613726$\\
$(4,4)$ & $13.042371350$ & $3.564776101$\\
$(3,2)$ & $8.251190916$ & $1.871146952\,i$\\
$(4,2)$ & $16.856932052$ & $3.479501696\,i$\\
\end{tabular}
\end{ruledtabular}
\end{smtable}

\paragraph{Spectrum.} We solve Leaver's continued fractions for the coupled radial and angular problems~\cite{Leaver:1985ax}, with Nollert's tail for the radial fraction~\cite{Nollert:1993zz}, continue each root in $\arcsin\chi$ and polish it in quadruple precision. An independent radial integration agrees to $10^{-13}$. Zero-damped branches, labeled by a near-horizon index $k$ where it differs from $n$, are traced back to Schwarzschild ancestors as high as $n=12$; near-extremal candidates with $m=0$ lie on the branch cut and are excluded as targets.

\section{The odd-order rule}\label{sec:rule}

\paragraph{Signed sums.} Kerr is stationary and axisymmetric, so every vertex conserves frequency and azimuth, and derivatives multiply the exponentials without changing them. A source built from the set $U$ of $p$ linear modes and the conjugates of the set $C$ of $q$ others radiates at
\begin{equation}
\Omega=\sum_U\omega_i-\sum_C\bar\omega_i,\qquad m_\Omega=\sum_Um_i-\sum_Cm_i,\qquad
\gamma_\Omega=\sum_{U\cup C}\gamma_i .
\label{s:signed}
\end{equation}
The conditions $m_t=m_\Omega$, $\RE\omega_t=\RE\Omega$ and $\gamma_t=\gamma_\Omega$ define a kinematic coincidence; a resonance requires in addition a nonzero projected source and residue (Secs.~\ref{sec:pt}--\ref{sec:kerr3} and~\ref{sec:theorem}).

\paragraph{One family.} Let all factors and the target belong to one family $(\ell,m)$ with $m\neq0$. Inserting Eq.~\eqref{s:ladder},
\begin{equation}
\Omega=(p-q)R-i\Gamma\!\sum_{U\cup C}\!N_i+\sum_Uu_i-\sum_C\bar u_i .
\label{s:proof}
\end{equation}
Azimuth matching, $(p-q)m=m$, requires $p-q=1$, so the order $p+q=2q+1$ is odd. Then $\sum_iN_i=\sum_in_i+q+\frac12$, and $\Omega$ lies on the rung
\begin{equation}
n_t=\sum_in_i+q,\qquad \Delta=\sum_Uu_i-\sum_C\bar u_i-u_{n_t}.
\label{s:rule}
\end{equation}
The leading terms cancel identically. For the mirror target $-m$, interchange $U$ and $C$. If $p+q$ is even, the damping level $\sum_iN_i$ is an integer and no rung is reached.

\paragraph{Two families.} Let $B$ and $C$ belong to one family $\mathcal B$ and $A$ to a family $\mathcal A$. In $\omega_A+\omega_B-\bar\omega_C$ the real parts $R_{\mathcal B}$ cancel exactly, leaving
\begin{equation}
R_{\mathcal A}-i\big[N_A\Gamma_{\mathcal A}+(n_B+n_C+1)\Gamma_{\mathcal B}\big]+O(u).
\end{equation}
This is the rung $n_t=n_A+n_B+n_C+1$ of $A$'s ladder only if $\Gamma_{\mathcal B}=\Gamma_{\mathcal A}$. The condition holds within one family; for Schwarzschild at eikonal order, where $\Gamma=1/\sqrt{27}$ for every $\ell$; and near extremality whenever $\mathcal B$ is principal, since all zero-damped families share $\Gamma=\epsilon/2$ and the offsets $\frac12+\frac12$ of $B$ and $C$ add to an integer ($\mathcal A$ may be any zero-damped family).

In Kerr at finite spin $\Gamma$ depends on $\mu$, and the condition fails. Table~\ref{tab:twofam} gives the distance $d$ of $(2,2,0)+(2,0,0)-\overline{(2,0,0)}$ from $(2,2,1)$, where the $(2,0,0)$ mode stays damped while the $(2,2)$ spacing closes, and, with two principal families, that of $(2,2,0)+(3,3,0)-\overline{(3,3,0)}$.

\begin{smtable}[0.62\textwidth]
\caption{Distance $d$ of two-family products from $(2,2,1)$ in Kerr.}
\label{tab:twofam}
\begin{ruledtabular}
\begin{tabular}{lcc}
$\chi$ & $(2,2,0)+(2,0,0)-\overline{(2,0,0)}$ & $(2,2,0)+(3,3,0)-\overline{(3,3,0)}$\\ \hline
$0.7$ & $0.052$ & $0.04775$\\
$0.9$ & $0.138$ & $0.02045$\\
$0.99$ & $0.98$ & $0.002816$\\
\end{tabular}
\end{ruledtabular}
\end{smtable}

For zero-damped multiplets with parents $\ell\le4$, targets $\ell\le6$ and $k\le3$, the leading near-horizon pole formula has 114 exact identities, all of the form $A+B-\bar C$ with $B$ and $C$ in one principal multiplet and $k_t=k_a+k_b+k_c+1$, and none at even order.

\paragraph{Schwarzschild.} At eikonal order
\begin{equation*}
\sqrt{27}\,\omega\simeq\pm L-iN,
\end{equation*}
a lattice. For positive-frequency factors, $\sqrt{27}\,\RE\Omega=\sum_UL_i-\sum_CL_i$ is a half-integer if and only if $p-q$ is odd, and $\sqrt{27}\,\gamma_\Omega=\sum_iN_i$ is a half-integer if and only if $p+q$ is odd. Since $p\pm q$ have the same parity, odd products land on lattice sites and even products on the centers of its cells. At cubic order, $p-q=\pm3$ would require $\ell_t=\ell_a+\ell_b+\ell_c+1$, which the triangle rule for a product of three harmonics excludes; only $p-q=\pm1$ remains, with $\ell_t=\ell_a+\ell_b-\ell_c$.

\paragraph{Even orders.} On a common ladder an even product has an integer damping level and misses the nearest rungs by $\Gamma/2$, which is $1/(2n_t+1)$ of the linewidth of rung $n_t$: a large fraction of a linewidth only for low $n_t$, while a high overtone is broad enough to contain it. Table~\ref{tab:even} gives $d$ for $2\omega_{220}$ against the $(4,4)$ ladder.

\begin{smtable}[0.5\textwidth]
\caption{Distance $d$ of $2\omega_{220}$ from the rungs $(4,4,0)$ and $(4,4,1)$; $\chi=0$ is Schwarzschild.}
\label{tab:even}
\begin{ruledtabular}
\begin{tabular}{lcc}
$\chi$ & $(4,4,0)$ & $(4,4,1)$\\ \hline
$0$ & $1.10565$ & ---\\
$0.7$ & $1.2994$ & $0.4626$\\
$0.999$ & $1.4645$ & $0.4886$\\
\end{tabular}
\end{ruledtabular}
\end{smtable}

\paragraph{Channels at $\chi=0.7$.} For the products in Fig.~1 of the Letter we form $\Omega$ from the tracked complex frequencies by Eq.~\eqref{s:signed}; Table~\ref{tab:chan} gives the results.

\begin{smtable}[0.62\textwidth]
\caption{Products of Fig.~1 of the Letter at $\chi=0.7$. Each entry gives $(n_t,d)$, with $d=|\Omega-\omega_t|/(-\IM\omega_t)$. The first two columns of results use the $(2,2,n_t)$ target from Eq.~\eqref{s:rule}. The last uses the $(4,4,n_t)$ rung minimizing $d$ for the quadratic product alone.}
\label{tab:chan}
\begin{ruledtabular}
\begin{tabular}{lccc}
 & \multicolumn{2}{c}{Cubic} & Quadratic\\
Product & ${}\times\bar I_0$ & ${}\times\bar I_1$ & alone\\ \hline
$I_0^2$ & $(1,0.04745)$ & $(2,0.10818)$ & $(1,0.46258)$\\
$I_0 I_1$ & $(2,0.05387)$ & $(3,0.10796)$ & $(2,0.29354)$\\
$I_1^2$ & $(3,0.07055)$ & $(4,0.11075)$ & $(3,0.22032)$\\
\end{tabular}
\end{ruledtabular}
\end{smtable}

\paragraph{Scope.} Away from a common principal ladder even orders can come close (Table~\ref{tab:scope}).

\begin{smtable}[0.62\textwidth]
\caption{Distance $d$ of two even-order products from their nearest modes at high spin: (i) two $(4,1,0)$ zero-damped modes against $(8,2,1)$, with the pole-limit value in the last row; (ii) $(2,0,0)+2(2,2,0)-\overline{(4,4,0)}$ against $(2,0,0)$.}
\label{tab:scope}
\begin{ruledtabular}
\begin{tabular}{lcc}
$\chi$ & (i) & (ii)\\ \hline
$0.999$ & $0.000276143$ & $0.46666$\\
$0.9999$ & --- & $0.15390$\\
$0.99999$ & $0.000257521$ & $0.04931$\\
Pole limit & $0.000257336$ & ---\\
\end{tabular}
\end{ruledtabular}
\end{smtable}

(i)~Supplementary families. With damping offsets $h_{\ell m}=\frac12+\eta_{\ell m}$, two $(\ell,1,0)$ zero-damped modes miss $(2\ell,2,1)$ in the pole limit by
\begin{equation*}
|2h_{\ell1}-h_{2\ell,2}-1|/(h_{2\ell,2}+1)
\end{equation*}
of its linewidth, which is $O(\ell^{-2})$ because $h_{\ell m}=\ell+1+O(1/\ell)$ at fixed $m$. For $\ell=4$, $h_{41}=4.76749387$ and $h_{82}=8.53744206$ give the pole-limit entry of Table~\ref{tab:scope}, and Leaver gives the entries at $\chi=0.999$ and $0.99999$.

(ii)~A near-zero-frequency combination. The real part and the damping of $2\omega_{220}-\bar\omega_{440}$ both vanish as $\epsilon\to0$, so the fourth-order product $(2,0,0)+2(2,2,0)-\overline{(4,4,0)}$, with $m=0$, approaches the ordinary mode $(2,0,0)$ ($\omega=0.425144-0.071807i$ at $\chi=0.99999$). Its angular couplings $(2,2)(2,2)\to(4,4)$, $(4,4)(4,-4)\to(0,0)$ and $(0,0)(2,0)\to(2,0)$ have Clebsch-Gordan coefficients $1$, $1/3$ and $1$.

\paragraph{Search for coincidences.} Among same-family products of $n=0,1$ parents with $p-q=1$ and targets $n\le7$, the closest cubic is $I_0^2\bar I_0\to I_1$ for $(2,2)$ and $(3,3)$ at every spin of Table~\ref{tab:eik}, and the closest quintic is $I_0^3\bar I_0^2\to I_2$, with $d=0.0818180$ and $0.000401843$ for $(2,2)$ at $\chi=0.7$ and $0.999$ (for Schwarzschild $(2,2)$, $I_1^3\bar I_0^2$ lies closer, $0.105942$ from $I_4$). Table~\ref{tab:cubch} gives $d$ for the $(2,2)$ cubic channels $I_0I_1\bar I_0\to I_2$ and $I_0I_1\bar I_1\to I_3$.

\begin{smtable}[0.5\textwidth]
\caption{Distance $d$ of two further $(2,2)$ cubic channels from their targets.}
\label{tab:cubch}
\begin{ruledtabular}
\begin{tabular}{lcc}
$\chi$ & $I_0I_1\bar I_0\to I_2$ & $I_0I_1\bar I_1\to I_3$\\ \hline
$0$ & $0.11031$ & $0.19853$\\
$0.7$ & $0.05387$ & $0.10796$\\
$0.9$ & $0.02512$ & $0.05379$\\
$0.99$ & $0.003250$ & $0.006697$\\
$0.999$ & $0.000261$ & $0.000614$\\
\end{tabular}
\end{ruledtabular}
\end{smtable}

An atlas of all products of up to three modes from 99 parent tracks ($\ell\le4$, all $m$, $n\le3$, and the near-horizon branches) against targets with $\ell\le6$ on 53 spins has $13{,}807{,}548$ product-spin rows. Between grid spins we screened $2{,}625{,}966{,}720$ subintervals for a common zero of both components of $\Delta$ and refined all $3{,}961$ retained intervals.

None contains an exact coincidence; the closest, at $d\simeq1.28\times10^{-6}$, include $I_0^2\bar I_0\to I_1$ at $\chi=0.999941830$, where the smooth and reflected terms of Sec.~\ref{sec:nhek} nearly cancel, and an isolated quadratic crossing, $(2,-1,1)+(2,1,2)\to(4,0,3)$, reaches $d=1.8240\times10^{-5}$ at $\chi=0.922573593$. At high spin the closest quadratic is the supplementary channel $(3,1,k{=}0)+(3,1,k{=}2)\to(6,2,k{=}3)$, with
\begin{equation*}
\Delta=0.01110922293\,i\epsilon+0.1146142\,\epsilon^2+o(\epsilon^2)
\end{equation*}
and $d\to0.002370710$.

\section{Eikonal detuning}\label{sec:eik}

\paragraph{Radial action.} In this section $u=\omega/L$ denotes the scaled frequency. Set
\begin{equation*}
\Delta_K=r^2-2r+\chi^2,\qquad W=(r^2+\chi^2)u-\chi\mu,\qquad \Lambda=Q+(\mu-\chi u)^2,\qquad F=W^2-\Delta_K\Lambda .
\end{equation*}
The scaled Carter constant $Q(u;\mu)$ is fixed by the polar action,
\begin{equation}
\int_{\theta_-}^{\theta_+}\big(Q+\chi^2u^2\cos^2\theta-\mu^2\cot^2\theta\big)^{1/2}d\theta=\pi(1-|\mu|),
\end{equation}
and varies with $u$ (freezing it gives wrong coefficients for inclined orbits). The unstable spherical orbit $(r_c,u_c)$ solves $F=\partial_rF=0$ with $\partial_r^2F>0$, $r_c>r_+$. The radial action
\begin{equation*}
P(u)=(2\pi i)^{-1}\oint\sqrt F\,dr/\Delta_K
\end{equation*}
around the two turning points that split from $r_c$ has the Taylor coefficients
\begin{equation}
P(u_c+\xi)=\sum_jc_j\xi^j,\qquad c_j=\mathop{\rm Res}_{r=r_c}[\xi^j]\frac{\sqrt{F(r,u_c+\xi)}}{\Delta_K},
\end{equation}
with $c_1>0$. Outgoing waves at the inverted-oscillator barrier quantize $P=-iN/L$ at leading order, and inverting the series for $\omega=L(u_c+\xi)$ gives
\begin{equation}
\Gamma=\frac1{c_1},\qquad B_2=\frac{c_2}{c_1^3},\qquad C_3=\frac{2c_2^2-c_1c_3}{c_1^5},
\end{equation}
with
\begin{equation*}
\RE\omega_n=Lu_c+(d_0+B_2N^2)/L,\qquad \IM\omega_n=-N\Gamma+(d_1N+C_3N^3)/L^2
\end{equation*}
up to higher orders. The constants $d_0$ and $d_1$ collect transport corrections to the action, which shift $Lu$ by a constant at order $L^{-1}$ and by a term linear in $N$ at order $L^{-2}$. The field-spin term adds no $N$-independent damping at order $L^{-1}$. Its radial part, $is\,d\log[(W+\sqrt F)/\sqrt{\Lambda\Delta_K}]$, has no winding around the turning points, its angular part is odd about the equator, and spin reversal is isospectral.

\paragraph{Detuning.} For $p-q=1$ and $N_t=\sum_iN_i$ the terms in $Lu_c$, $N\Gamma$, $d_0$ and $d_1$ cancel, and
\begin{equation}
\RE\Delta=\frac{B_2}{L}\Big(\sum_i\sigma_iN_i^2-N_t^2\Big),\qquad
\IM\Delta=\frac{C_3}{L^2}\Big(\sum_iN_i^3-N_t^3\Big),
\label{s:eikdet}
\end{equation}
up to $O(L^{-2})$ and $O(L^{-3})$, with $\sigma_i=+1$ for unconjugated and $-1$ for conjugated factors. The brackets are $-2$ and $-3$ for the fundamental cubic and $-6$ and $-15$ for the fundamental quintic. At fixed subextremal spin $\gamma_t=O(1)$, so $d\propto1/L$.

\paragraph{Prograde equatorial orbits.} For $\mu=1$, the limit of $\ell=m$, one has $Q=0$,
\begin{equation*}
r_{\rm p}=2[1+\cos(\tfrac23\arccos(-\chi))],\qquad u_c=2/[\sqrt{r_{\rm p}}(r_{\rm p}+3)],
\end{equation*}
and the double root
\begin{equation*}
F(r,u_c)=u_c^2r(r-r_{\rm p})^2(r+2r_{\rm p})
\end{equation*}
reduces each residue to derivatives at $r_{\rm p}$. With $g=u_c[r(r+2r_{\rm p})]^{1/2}$, $F_1=\partial_uF$ and $F_2=\frac12\partial_u^2F$ at $u_c$, and $T_j[f]=f^{(j)}(r_{\rm p})/j!$,
\begin{align}
c_1&=T_0\Big[\frac{F_1}{2g\Delta_K}\Big],\quad c_2=T_0\Big[\frac{F_2}{2g\Delta_K}\Big]-T_2\Big[\frac{F_1^2}{8g^3\Delta_K}\Big],\nonumber\\
c_3&=-T_2\Big[\frac{F_1F_2}{4g^3\Delta_K}\Big]+T_4\Big[\frac{F_1^3}{16g^5\Delta_K}\Big],
\end{align}
and the result is
\begin{align}
\Gamma&=\frac{\sqrt3(r_{\rm p}-1)}{r_{\rm p}(r_{\rm p}+3)},\qquad B_2=-\frac{5(r_{\rm p}-1)^3}{96\,r_{\rm p}^{5/2}},\nonumber\\
C_3&=\frac{5(r_{\rm p}-1)^4(33-310r_{\rm p}+37r_{\rm p}^2)}{27648\sqrt3\,r_{\rm p}^4}.
\end{align}
For Schwarzschild, $r_{\rm p}=3$ and
\begin{equation*}
\sqrt{27}(\Gamma,B_2,C_3)=(1,-5/36,-235/3888),
\end{equation*}
the $N^2$ and $N^3$ coefficients of the Schwarzschild expansion~\cite{Dolan:2009nk}. Near extremality $r_{\rm p}-1=2\epsilon/\sqrt3+O(\epsilon^2)$, so
\begin{equation*}
d\simeq10\epsilon^2/(27\sqrt3\,L)
\end{equation*}
when $L\to\infty$ is taken first; at fixed $\ell$ the limit $\epsilon\to0$ is governed by the throat (Sec.~\ref{sec:nhek}).

\paragraph{Comparison with exact modes.} Table~\ref{tab:eik} compares Leaver's $d$ with
\begin{equation*}
[(2B_2/L)^2+(3C_3/L^2)^2]^{1/2}/(\tfrac32\Gamma)
\end{equation*}
at the actual $\mu=\ell/L$. At $\chi=0.7$ the action gives $d=0.0349$ against $0.0475$ for $\ell=2$, a 26\% error; at $\ell=4$ the error is 1.1\%, and at $\ell=32$ the two agree to 0.1\%; at fixed $\ell$ the estimate degrades toward extremality, where the orbit approaches the horizon. The inclined mode $(\ell,m)=(49,33)$ at $\chi=0.7$ gives $d=0.00196437$, against $0.00196417$ from the action.

\begin{smtable}[0.92\textwidth]
\caption{Distance $d$ of $I_0^2\bar I_0$ from $I_1$ for the $(\ell,\ell)$ families: Leaver continued fractions, with the photon-orbit estimate of Eq.~\eqref{s:eikdet} in parentheses.}
\label{tab:eik}
\begin{ruledtabular}
\begin{tabular}{lllll}
$\chi$ & $\ell=m=2$ & $\ell=m=3$ & $\ell=m=4$ & $\ell=m=32$\\ \hline
0 & 0.101716 (0.076558) & 0.060788 (0.053822) & 0.044600 (0.041583) & 0.0057064 (0.0056992)\\
0.7 & 0.047452 (0.034914) & 0.025031 (0.023467) & 0.017871 (0.017682) & 0.0022472 (0.0022497)\\
0.9 & 0.020532 (0.018669) & 0.010910 (0.011189) & 0.0073615 (0.0079938) & 0.00091164 (0.00091834)\\
0.99 & 0.0028072 (0.015278) & 0.0016182 (0.0037252) & 0.0010457 (0.0017825) & 0.00011547 (0.00011856)\\
0.999 & 0.00023762 (0.012075) & 0.00017916 (0.0011325) & 0.00011944 (0.00035672) & 0.000012612 (0.000013119)\\
\end{tabular}
\end{ruledtabular}
\end{smtable}

\section{Near-extremal detuning}\label{sec:nhek}

\paragraph{Matching.} In the overlap $\epsilon\ll r-1\ll1$ the ingoing near-horizon solution (hypergeometric) and the outgoing far-zone solution (confluent hypergeometric) share the powers $(r-1)^{-1/2-s\pm i\delta}$. Matching their ratios, with ingoing behavior at the horizon and no incoming wave from infinity, gives for $w_n=(\omega_n-m\Omega_H)/h_a=m-\delta-iN+b_n$
\begin{equation}
\frac1{\Gamma(-n-ib_n)}=\frac{\mathcal C}{\Gamma(-n+2i\delta-ib_n)},
\label{s:match}
\end{equation}
\begin{equation}
\mathcal C=e^{-\pi\delta}m^{-2i\delta}(8x_a)^{-i\delta}\bigg[\frac{\Gamma(2i\delta)}{\Gamma(-2i\delta)}\bigg]^2
\times\prod_{\sigma=\pm1}\frac{\Gamma(\frac12+\sigma s-im-i\delta)}{\Gamma(\frac12+\sigma s-im+i\delta)},
\end{equation}
with $x_a=1-\chi$, real logarithms of positive bases, and the root connected to $b_n=0$ as the reflection is switched off~\cite{Hod:2008zz,Yang:2013uba,Casals:2019vdb}. The modulus of $\mathcal C$ is fixed while its phase rotates as $\epsilon^{-2i\delta}$. Expanding $1/\Gamma$ at its zero,
\begin{equation}
b_n=b_0\,\frac{(1-2i\delta)_n}{n!}+O(B^2),\qquad b_0=\frac{i\mathcal C}{\Gamma(2i\delta)},
\end{equation}
with $B=|b_0|$. The leading detuning of a same-family odd product is $h_a(\sum_Ub_{n_i}-\sum_C\bar b_{n_i}-b_{n_t})$, since the equal-ladder terms of Eq.~\eqref{s:zdm} cancel identically. For the fundamental cubic, $b_1=(1-2i\delta)b_0$ and
\begin{equation}
\Delta/h_a=2b_0-\bar b_0-b_1=(1+2i\delta)b_0-\bar b_0+O(B^2).
\label{s:refl}
\end{equation}
For $(2,2)$, $\delta=2.05092896618$; Table~\ref{tab:floor} gives $B$ for $(2,2)$, $(3,3)$ and $(4,4)$.

\paragraph{The floor.} With $b_0=Be^{i\varphi}$ and $\varphi=-2\delta\log\epsilon+{\rm const}$,
\begin{equation*}
|\Delta|/h_a=B|(1+2i\delta)e^{2i\varphi}-1|
\end{equation*}
lies between $B[(1+4\delta^2)^{1/2}\mp1]$. With $\gamma_1=\frac32h_a$ at this order,
\begin{equation}
\tfrac23B\big[(1+4\delta^2)^{1/2}-1\big]\le d\le\tfrac23B\big[(1+4\delta^2)^{1/2}+1\big],
\end{equation}
which Table~\ref{tab:floor} evaluates. On this limiting floor the leading complex ratio $\Delta/\epsilon$ has period $\pi/\delta$ in $\log\epsilon$ ($1.53179$ for $(2,2)$). Its modulus depends on $e^{2i\varphi}$, so the period of $d$ is $\pi/(2\delta)$. Rouch\'e's theorem applied to Eq.~\eqref{s:match} bounds the contribution from higher powers of the reflection. They change the bracket of Eq.~\eqref{s:refl} by less than $9.86\times10^{-9}$.

\begin{smtable}[0.62\textwidth]
\caption{Reflection amplitude $B=|b_0|$ and the lower and upper ends of the floor of $d$ for $I_0^2\bar I_0\to I_1$. For $(2,2)$ and $(3,3)$ the floor is the first-order range; for $(4,4)$ the matching puts the floor between the values given.}
\label{tab:floor}
\begin{ruledtabular}
\begin{tabular}{lccc}
Family & $B$ & Lower & Upper\\ \hline
$(2,2)$ & $4.86378036\times10^{-6}$ & $1.045\times10^{-5}$ & $1.693\times10^{-5}$\\
$(3,3)$ & $2.9\times10^{-8}$ & $8.92\times10^{-8}$ & $1.27\times10^{-7}$\\
$(4,4)$ & $2.1\times10^{-10}$ & $8.8\times10^{-10}$ & $1.2\times10^{-9}$\\
\end{tabular}
\end{ruledtabular}
\end{smtable}

Table~\ref{tab:floorch} compares the range of $10^6|\Delta|/\epsilon$ for $I_0I_1\bar I_0\to I_2$ and $I_0I_1\bar I_1\to I_3$ with that for $I_0^2\bar I_0\to I_1$.

\begin{smtable}[0.5\textwidth]
\caption{Range of $10^6|\Delta|/\epsilon$ on the near-extremal floor for three $(2,2)$ channels.}
\label{tab:floorch}
\begin{ruledtabular}
\begin{tabular}{lc}
Channel & $10^6|\Delta|/\epsilon$\\ \hline
$I_0^2\bar I_0\to I_1$ & $7.836$--$12.699$\\
$I_0I_1\bar I_0\to I_2$ & $20.996$--$25.859$\\
$I_0I_1\bar I_1\to I_3$ & $37.331$--$57.866$\\
\end{tabular}
\end{ruledtabular}
\end{smtable}

\paragraph{The smooth term.} The equal ladder also misses a smooth correction of order $\epsilon^3$, which we derive from the Mano-Suzuki-Takasugi (MST) recurrence~\cite{Mano:1996vt} without fitting frequencies. Here $\nu$ denotes the renormalized angular momentum and $v=-\frac12-i\delta$ its leading value. With $\varpi=2\omega$ and $\mathsf t=(\varpi-m\chi)/\epsilon$, retaining the exterior connection that gives $b_n=0$ imposes the smooth pole condition
\begin{equation*}
\nu+1-i\mathsf t=-n .
\end{equation*}
The off-diagonal coefficients of the three-term MST secular equation for $\nu$ are $O(\epsilon)$. Expanding
\begin{equation*}
\nu=v+G\mathsf t\epsilon+(H_0+H_2\mathsf t^2)\epsilon^2
\end{equation*}
at fixed $\mathsf t$, with $G$, $H_0$, $H_2$ imaginary, and denoting the leading root by $\mathsf t_n=-i(v+n+1)=-\delta-iN$, we obtain
\begin{equation}
\omega_n^{\rm pole}=\frac m2+\frac\epsilon2\mathsf t_n-\epsilon^2\Big(\frac m4+\frac{iG\mathsf t_n}2\Big)
+\frac{\epsilon^3}2\big[-i(H_0+H_2\mathsf t_n^2)-G^2\mathsf t_n\big]+O(\epsilon^4).
\end{equation}
The constants and the terms linear in $N$ cancel in signed sums, leaving
\begin{equation}
\Delta^{\rm pole}=\frac H2\Big(N_t^2-\sum_i\sigma_iN_i^2\Big)\epsilon^3,\qquad H=-iH_2,
\label{s:smooth}
\end{equation}
that is, $H\epsilon^3$ for the fundamental cubic and $3H\epsilon^3$ for the fundamental quintic. In closed form, with $A$, $A'$ and $A''$ evaluated at the spheroidal parameter $c=m/2$ and $\mathcal J=v(v+1)$,
\begin{align}
f&=\tfrac12(7m-A')+\frac{m(s^2+m^2)}{\mathcal J},\nonumber\\
f_{\mathcal J}&=-\frac{m(s^2+m^2)}{\mathcal J^2},\qquad b=\tfrac74-\tfrac18A''+\frac{s^2+3m^2}{\mathcal J},\nonumber\\
\mathcal P(y)&=\frac{m^2[(y+s)^2+m^2][(y-s)^2+m^2]}{y^2(4y^2-1)},\nonumber\\
\mathcal U&=\frac{\mathcal P(v+1)}{2(v+1)}-\frac{\mathcal P(v)}{2v},\nonumber\\
H&=\frac1{2\delta}\Big(\mathcal U-b+\frac{f^2}{4\delta^2}+f_{\mathcal J}f\Big),
\label{s:Hclosed}
\end{align}
which is real since $v+1=-\bar v$. Table~\ref{tab:H} gives $A$, $A'$, $A''$ and $H$ for $(2,2)$ and $(3,3)$. Dividing by $\gamma_1=\frac34\epsilon$,
\begin{equation*}
d=\tfrac43H\epsilon^2=0.1344762671\,\epsilon^2
\end{equation*}
for $(2,2)$, which describes the trend until the reflected term becomes comparable at $1-\chi$ of a few times $10^{-5}$.

\begin{smtable}[0.62\textwidth]
\caption{Spheroidal eigenvalue and its derivatives at $c=m/2$, and the smooth coefficient $H$ of Eq.~\eqref{s:Hclosed}.}
\label{tab:H}
\begin{ruledtabular}
\begin{tabular}{lcccc}
Family & $A$ & $A'$ & $A''$ & $H$\\ \hline
$(2,2)$ & $0.543690376$ & $-4.29446035$ & $-1.76053977$ & $0.100857200326$\\
$(3,3)$ & $5.695722352$ & $-3.86073219$ & $-1.48000231$ & $0.069574537224$\\
\end{tabular}
\end{ruledtabular}
\end{smtable}

The two contributions to the detuning give
\begin{equation}
\Delta=H\epsilon^3+\frac\epsilon2\big[(1+2i\delta)b_0-\bar b_0\big]
+O(\epsilon^4,\,B\epsilon^2\log\epsilon,\,B^2\epsilon).
\label{s:double}
\end{equation}
The two terms interfere, and near $1-\chi=5\times10^{-5}$ they partially cancel ($d=6.14876\times10^{-6}$ at $\chi=0.99995$).

\paragraph{Checks.} Table~\ref{tab:nhek} compares both terms with exact poles. A full two-sided MST solution agrees with the Leaver poles to $1.13\times10^{-22}$ at the spins of the table, and published values at $\chi=0.9999$~\cite{Casals:2019vdb} agree to $2.44\times10^{-16}$. At $1-\chi$ from $10^{-8}$ to $10^{-14}$ the MST solution gives values of $d$ inside the floor (Table~\ref{tab:mst}), and an independent radial integration down to $\epsilon=10^{-10}$ agrees with the roots of Eq.~\eqref{s:match} to $4.7\times10^{-10}$ in $2(\omega-m/2)/\epsilon$. An independent continued-fraction calculation~\cite{Stein:2019mop}, extended in spin through $\chi=0.999$, reproduces the printed detunings of the three $(2,2)$ channels compared at $\chi=0$, $0.7$, $0.9$, $0.99$ and $0.999$.

\begin{smtable}[0.85\textwidth]
\caption{Near-extremal $(2,2)$ detuning, $10^5d$ for $I_0^2\bar I_0\to I_1$: exact (Leaver), the leading reflected term of Eq.~\eqref{s:refl}, the smooth term $H\epsilon^3/\gamma_{221}$, and an analytic approximation keeping three MST indices, with no fitted frequency. All columns use the exact $\gamma_{221}$.}
\label{tab:nhek}
\begin{ruledtabular}
\begin{tabular}{lllll}
$\chi$ & Leaver & Reflected & Smooth & Three indices\\ \hline
0.99 & 280.7232 & 2.02503 & 321.099 & 279.244\\
0.998 & 50.2964 & 1.79250 & 58.4264 & 49.6032\\
0.999 & 23.7619 & 1.12844 & 28.5334 & 23.7526\\
0.9999 & 2.24815 & 1.71260 & 2.74111 & 2.24104\\
0.99995 & 0.614876 & 1.05899 & 1.36302 & 0.618921\\
0.99999 & 1.43011 & 1.07457 & 0.270579 & 1.43023\\
\end{tabular}
\end{ruledtabular}
\end{smtable}

\begin{smtable}[0.6\textwidth]
\caption{Near-extremal $(2,2)$ detuning $10^5d$ for $I_0^2\bar I_0\to I_1$ from the MST solution.}
\label{tab:mst}
\begin{ruledtabular}
\begin{tabular}{lcccc}
$1-\chi$ & $10^{-8}$ & $10^{-9}$ & $10^{-10}$ & $10^{-14}$\\ \hline
$10^5d$ & $1.68374$ & $1.08225$ & $1.67002$ & $1.65888$\\
\end{tabular}
\end{ruledtabular}
\end{smtable}

\section{The near-degenerate pair}\label{sec:pair}

\paragraph{Identity.} Here $u=e^{-i\omega_t\tau}$ and $v=e^{-i\Omega\tau}$ denote the target and source waveforms. Their sum can be written
\begin{equation}
h=Bu+Cv=B_{\rm d}u+K\frac{u-v}{D},
\label{s:pair}
\end{equation}
with $B_{\rm d}=B+C$ and $K=-DC$. The map $(B,C)\mapsto(B_{\rm d},K)$ has determinant $-D$, so the split coefficients
\begin{equation*}
B=B_{\rm d}+K/D,\qquad C=-K/D
\end{equation*}
are poles in the detuning, while
\begin{equation*}
B_{\rm d}=h(0),\qquad K=(\partial_\tau+i\omega_t)h|_{\tau=0}
\end{equation*}
are fixed by the waveform.
Figure~\ref{fig:pole} shows the two descriptions on the exactly solvable ladder of Sec.~\ref{sec:pt}; Table~\ref{tab:kerrz} gives the same quantities for Kerr.

\paragraph{Causal response.} Near the target pole the projected field obeys
\begin{equation*}
(\partial_\tau+i\omega_t)h=\mathcal Nv\,\Theta(\tau),
\end{equation*}
with retarded Green function $\Theta(\tau)u$, so a source switched on at $\tau=0$ gives
\begin{equation*}
h_{\rm D}=\mathcal N(u-v)/D\to\mathcal N\tau u\qquad(\Delta\to0).
\end{equation*}
If the response to a drive at $\Omega$ is
\begin{equation*}
z(\Omega)=R_t/(\Omega-\omega_t)+z_{\rm reg}(\Omega)
\end{equation*}
per unit parent product $\mathcal P$, the outgoing tone $C=z\mathcal P$ has
\begin{equation}
K=-i\big[R_t+\Delta\,z_{\rm reg}(\Omega)\big]\mathcal P\;\longrightarrow\;-iR_t\mathcal P\quad(\Delta\to0),
\label{s:Kreg}
\end{equation}
so $K=\mathcal N$ for a pure pole. One drive frequency fixes $K$ but not its parts, since $(R_t,z_{\rm reg})\to(R_t+\Delta g,\,z_{\rm reg}-g)$ leaves $z(\Omega)$ unchanged.

\begin{smfigure}
\centering
\includegraphics[width=8.6cm]{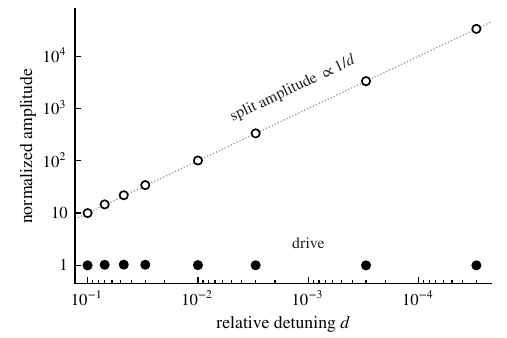}
\caption{Normalized split amplitude $|C|\gamma_t/|K_0|$ (open circles) and drive $|K|/|K_0|$ (filled circles) against the relative detuning $d$ in the P\"oschl-Teller evolutions of Sec.~\ref{sec:pt}, with $K_0$ the drive at the smallest detuning. As $d$ falls from $0.1$ to $3\times10^{-5}$, $|C|$ grows by 3.5 decades while the drive changes by $3\%$, so the rise follows $|C|\gamma_t=|K|/d$ (dotted line).}
\label{fig:pole}
\end{smfigure}

\paragraph{White-noise projections.} For $\langle f,g\rangle=\int_0^\infty\bar f g\,d\tau$, write $k=2\gamma_t$ for the target decay scale and
\begin{equation*}
k_c=2\gamma_\Omega,\qquad S=k+D,\qquad w=D/S .
\end{equation*}
At fixed $\omega_t$ a free amplitude absorbs $\delta B=Ck/S$ from an omitted $Cv$. The fraction of its norm left in the residual is $|w|\simeq d/2$. Fitting the complex frequency adds the tangent $\tau u$ and reduces this fraction to $|w|^2$. For the switched drive $\mathcal N(u-v)/D$ the corresponding fractions are $\sqrt{k/(k+k_c)}$ and $\sqrt{k/(k+k_c)}\,|w|$. Fitted alone by a single free exponential, the resonant drive $\tau u$ gives a damping rate $\gamma_t/3$ and an absorbed power fraction $27/32$. Section~\ref{sec:obs} gives finite-window, detector-weighted thresholds.

\paragraph{Free-frequency degeneracy.} At resonance
\begin{equation*}
(u-v)/D\to\tau u=i\,\partial u/\partial\omega_t,
\end{equation*}
so a free secular drive and a freely fitted overtone frequency span the same direction. A fit with free $\omega_t$ absorbs the drive as $B\,\delta\omega_t=iK$, and a frequency fitted about $B_{\rm d}$ shifts by $iK/B_{\rm d}$. The regular basis $\{u,(u-v)/D\}$ removes the $1/d$ ill-conditioning of the amplitudes but not this degeneracy.

\paragraph{Conditioning.} For $I_0^2\bar I_0$ near $I_1$, with unit-normalized columns on a window of $60M$, the condition number of $\{u,v\}$ rises from 49.01 at $\chi=0.30$ ($d=0.08091$) through 82.57 at $0.692085$ to 363.90 at $0.95$ ($d=0.01098$), while that of $\{u,(u-v)/D\}$ stays between 2.399 and 2.413, close to the infinite-window value $1+\sqrt2$ set by the normalized overlap $1/\sqrt2$ of $u$ and $\tau u$. Table~\ref{tab:cond} gives the same comparison with several overtones. The split basis degrades as $1/d$; the regular basis does not.

\begin{smtable}[0.62\textwidth]
\caption{Condition numbers with several overtones: the split basis $\{u_0,u_1,v\}$ against the regular basis $\{u_0,u_1,(u_1-v)/D\}$, and the same comparison after adding $u_2$.}
\label{tab:cond}
\begin{ruledtabular}
\begin{tabular}{lcccc}
 & \multicolumn{2}{c}{Without $u_2$} & \multicolumn{2}{c}{With $u_2$}\\
$\chi$ & Split & Regular & Split & Regular\\ \hline
$0$ & 91 & 8.0 & 363 & 51\\
$0.692085$ & 196 & 8.1 & 859 & 64\\
$0.95$ & 873 & 8.3 & 4019 & 70\\
\end{tabular}
\end{ruledtabular}
\end{smtable}

\section{An exactly solvable ladder}\label{sec:pt}

\paragraph{Modes.} For the P\"oschl--Teller barrier $V_0\,{\rm sech}^2x$~\cite{Ferrari:1984zz}, put $\varrho=(V_0-\frac14)^{1/2}$ and use $s=-i\omega$ as the local Laplace frequency. With $y=\tanh x$ and hyperboloidal time $\tau=t-\log\cosh x$, both ends $y=\pm1$ are future null observers. On $e^{s\tau}q(y)$ the wave operator, divided by $1-y^2$, is
\begin{equation}
\mathsf P(s)q=-(1-y^2)q''+2(1+s)yq'+(s^2+s+V_0)q .
\end{equation}
On a monomial $y^j$ its diagonal coefficient is $(s+j+\frac12)^2+\varrho^2$ and its only lower power is $-j(j-1)y^{j-2}$. The solution regular at $y=1$,
\begin{equation*}
Q(s,y)={}_2F_1(s+\tfrac12+i\varrho,s+\tfrac12-i\varrho;1+s;\tfrac{1-y}2),
\end{equation*}
terminates at $s_n=-N-i\varrho$:
\begin{equation*}
\omega_n=\pm\varrho-iN
\end{equation*}
exactly, and $q_n=P_n^{(s_n,s_n)}(y)/P_n^{(s_n,s_n)}(1)$ has parity $(-1)^n$. We take $V_0=4.66$, so that $\varrho=2.1$ equals $\RE\omega_{220}/(2\gamma_{220})$ for Schwarzschild.

\paragraph{Residue.} With $f_R(s,x)=(2\cosh x)^{-s}Q(s,\tanh x)$ and $f_L(s,x)=f_R(s,-x)$, the Wronskian is
\begin{equation*}
J(s)=2s\Gamma(1+s)\Gamma(s)/[\Gamma(s+\tfrac12+i\varrho)\Gamma(s+\tfrac12-i\varrho)],
\end{equation*}
and the retarded Green function, continued from $\RE s>0$, has residues
\begin{equation*}
(-1)^nf_R(s_n,x)f_R(s_n,x')/J'(s_n).
\end{equation*}
For a source $e^{s_n\tau}g(y)$ in the divided equation the coefficient of $\tau e^{s_n\tau}$ is
\begin{equation}
N(y)=\frac{q_n(y)}{\mathcal B_n}\int_{-1}^1(1-y'^2)^{s_n}q_n(y')g(y')\,dy',\qquad
\mathcal B_n=\frac{2^{2s_n+1}n!\,\Gamma(1+s_n)^2}{\Gamma(n+2s_n+1)}=(-1)^n2^{2s_n}J'(s_n),
\label{s:ptres}
\end{equation}
where $\mathcal B_n=\int(1-y^2)^{s_n}q_n[2s_n+1+2y\partial_y]q_n\,dy$ follows from continued Jacobi orthogonality. The pairing is bilinear, and endpoint moments are continued analytically from convergent exponents; 90-digit checks confirm $J'(s_n)$ and $\mathcal B_n$.

\paragraph{Parity rule.} The cubic product $2s_0+\bar s_0=s_1$ of the fundamental has multiplicity three for $\psi^3$. Its secular coefficient is, for the three couplings,
\begin{align*}
{\rm sech}^2x\,\psi^3&:\quad 0,\\
\tanh x\,{\rm sech}^2x\,\psi^3&:\quad 3|A|^2A\,y/(2s_1+3),\qquad 2s_1+3=-2i\varrho,\\
\psi\psi_t\psi_x&:\quad -(s_0^2+2|s_0|^2)|A|^2A\,y/(2s_1)\quad\text{at finite $x$}.
\end{align*}
In general the modes have parity $(-1)^n$ and $n_t=\sum_in_i+1$, so for a parity-even coupling source and target have opposite parity and Eq.~\eqref{s:ptres} vanishes; a parity-odd coupling, one radial derivative, or an asymmetric barrier lifts the zero. The even cubic still radiates an ordinary exponential at $s_1$, of equal sign at both ends, so the frequency alone does not reveal the rule.

\paragraph{Time evolution.} The real data $\psi_1=1-y^2$, $\partial_\tau\psi_1=0$ give $A=0.661737523105360-0.077017868145410i$. In two independent evolutions, Chebyshev-Lobatto with fourth-order Runge-Kutta and a monomial-coefficient solver, fits on $\tau\in[4,9]$ with all prompt and product tones as nuisance columns give for the odd cubic $N_+=0.0245103+0.2100614i$ against the prediction $0.0244162+0.2097842i$ (0.14\%), with the opposite sign at the other end.

The quadratic sources $\mathrm{sech}^2x\,\psi^2$ and $\tanh x\,{\rm sech}^2x\,\psi^2$ have integer damping levels. Neither can resonate with a half-integer rung, for either parity. With a larger nuisance basis the fitted secular coefficients have magnitudes $1.6\times10^{-6}$ for the even cubic and $1.4\times10^{-6}$ and $4.9\times10^{-8}$ for the even and odd quadratics, consistent with zero.

For the derivative coupling, integrating the causal kernel
\begin{equation*}
\tfrac12P_{-1/2+i\varrho}(Z),\qquad Z=[\cosh(t-t')+\sinh x\sinh x']/(\cosh x\cosh x'),
\end{equation*}
the secular coefficients fitted at $x=\pm2,\pm4,\pm8$ agree with the prediction to $9.8\times10^{-6}$; this bare vertex also radiates a wave growing linearly with the extraction radius, so its waveform has no finite limit at null infinity.

\paragraph{Detuning.} Adding $\eta\,{\rm sech}^2x\tanh^6x$ to the barrier detunes the ladder. Here the initial data are a pure fundamental with $A=1/2$. At coincidence the odd cubic gives $N_+=3|A|^2A/(-2i\varrho)=0.08928571i$. Its dependence on $|A|^2A$ accounts for the different magnitude and phase with localized initial data. The three smallest positive detunings give the scaling
\begin{equation*}
|C_\Omega|\propto d^{-0.99867}.
\end{equation*}
Table~\ref{tab:ptscan} gives $|C_\Omega|$ across the scan and the fitted drive, which agrees with the frequency-domain prediction to $7.45\times10^{-10}$.

\begin{smtable}[0.55\textwidth]
\caption{P\"oschl-Teller detuning scan: split amplitude $|C_\Omega|$ and fitted drive $N_+$ of the odd cubic.}
\label{tab:ptscan}
\begin{ruledtabular}
\begin{tabular}{lcc}
$d$ & $|C_\Omega|$ & $N_+$\\ \hline
$3\times10^{-5}$ & $1984.25$ & ---\\
$0.003$ & $19.964$ & $0.00076163+0.08963949i$\\
$0.1$ & $0.664$ & $0.02456875+0.08579801i$\\
\end{tabular}
\end{ruledtabular}
\end{smtable}

At $d=0.003$ the separately fitted $C_\Omega=-18.1605-8.2930i$ and $C_1$ sum to $0.003202-0.000656i$, the condition number with unit-normalized columns is $3275$ in the split basis and $27.76$ in the regular basis, and a fixed-frequency overtone absorbs 99.06\% of the cubic power.

\paragraph{Schwarzschild scalar.} For the reduced field $\psi=r\Phi_{20}$ let $x=r_*/(2M)$, $\hat t=t/(2M)$ and $\xi=(x-x_{\rm peak})/2$, with $x_{\rm peak}$ at the maximum of the scalar potential. The two radial sources are $\mathcal G\tanh\xi\,{\rm sech}^2\xi\,\psi^3$ and $\mathcal G\psi(\partial_{\hat t}\psi)(\partial_x\psi)$, with the spatial derivative at fixed $\hat t$ and $\mathcal G=\int Y_{20}^4d\Omega=15/(28\pi)$. In remnant-mass units
\begin{equation*}
\omega_0=0.483643872211-0.096758775978i,\qquad \omega_1=0.463850579020-0.295603936988i,
\end{equation*}
and $d=0.0693419482$. With a pure fundamental seed, fits of the full real waveform recover the predicted secular coefficient to the accuracy of Table~\ref{tab:ptschw}; at future null infinity the fits include a smooth tail. The background model moves the finite-radius derivative-vertex values by up to 3.9\%.

\begin{smtable}[0.7\textwidth]
\caption{Schwarzschild scalar: relative difference between the fitted and the predicted secular coefficient, at two finite observers, at the future horizon and at future null infinity.}
\label{tab:ptschw}
\begin{ruledtabular}
\begin{tabular}{lcccc}
Vertex & Observer 1 & Observer 2 & Horizon & Null infinity\\ \hline
Localized & 0.085\% & 0.57\% & 0.031\% & 0.71\%\\
Derivative & 0.27\% & 0.20\% & --- & ---\\
\end{tabular}
\end{ruledtabular}
\end{smtable}

\section{A cubic scalar on Kerr}\label{sec:scalar}

\paragraph{Formulation.} A real scalar obeys $\Box\phi=\lambda\phi^3$. In the horizon-penetrating hyperboloidal coordinates $\tau=t-\mathsf h(r)$, $\psi=\phi_{\rm BL}+\mathsf j(r)$, with
\begin{equation*}
\mathsf h=r+2\log(r-r_-)-(2r_+/d_H)\log x,\qquad \mathsf j=(\chi/d_H)\log x,
\end{equation*}
$x=(r-r_+)/(r-r_-)$ and $r_\pm=1\pm\epsilon$ and $d_H=r_+-r_-=2\epsilon$, the parent is
\begin{equation}
\phi_1=A_0e^{-i\omega_0\tau+im\psi}S_0(\theta)\frac{u_0(x)}{r-r_-}+{\rm c.c.},\qquad u_0(1)=1,
\end{equation}
where $u_0$ denotes the regular radial eigenfunction. Its normalization makes $A_0$ the outgoing amplitude of $r\phi$ at null infinity in the normalized spheroidal harmonic. At a drive frequency $\Omega$ the projected source is
\begin{equation}
g_\Omega=3\,\frac{r^2C_0(\Omega)+\chi^2C_2(\Omega)}{(r-r_-)^2}\,u_0^2\bar u_0,\qquad
C_j(\Omega)=2\pi\int_{-1}^1S_\Omega\,\mu^jS_0^2\bar S_0\,d\mu,
\end{equation}
where the factor three counts the placements of the conjugated parent and $\chi^2C_2$ comes from $\Sigma=r^2+\chi^2\mu^2$. Holding the source profile fixed on the slice defines the continuation off the physical frequency $\Omega_c=2\omega_0-\bar\omega_0$; $z(\Omega)$ is the outgoing amplitude divided by $\lambda A_0^2\bar A_0$. A Chebyshev expansion of the regular radial field reproduces 48 QNMs of $(2,2)$ and $(3,3)$ to $4.4\times10^{-14}$, an independent inhomogeneous recurrence agrees to $7.8\times10^{-12}$ in $z(\Omega_c)$, and at $\chi=0$ the solver reproduces the projected secular coefficient of the time evolutions of Sec.~\ref{sec:pt} to 0.003\%.

\paragraph{Frequency scans.} At fixed spin we solve along a line through $\omega_1$ parallel to $\Delta$ (22 offsets $q=\Omega-\omega_1$ within $0.24$ of the pole spacing), fit
\begin{equation*}
qz=R_1+q\mathcal P_7(q)
\end{equation*}
with a degree-seven polynomial, and withhold the physical point, which the fit then predicts to $4.0\times10^{-8}$; a circle integral gives the same $R_1$ to $3.4\times10^{-9}$. Table~\ref{tab:scan} lists the pole fraction
\begin{equation*}
F=|R_1/\Delta|/(|R_1/\Delta|+|\mathcal P_7(\Delta)|),
\end{equation*}
about 96--97\% at the sampled spins through $\chi=0.9$, and the same fraction for $(3,3)$. From $\chi=0$ to $0.8$, $|z(\Omega_c)|$ grows by a factor 2.48 while the drive at finite detuning, $|\Delta z(\Omega_c)|$, falls by 22\%.

\begin{smtable}[0.75\textwidth]
\caption{Scalar $\Box\phi=\lambda\phi^3$ on Kerr, $\ell=m=2$: distance $d$, first-overtone residue, regular part at the physical drive, and pole fraction. Last column: pole fraction for $\ell=m=3$.}
\label{tab:scan}
\begin{ruledtabular}
\begin{tabular}{llllll}
$\chi$ & $d$ & $|R_1|$ & $|z_{\rm reg}(\Omega_c)|$ & $F$ & $F$, $(3,3)$\\ \hline
0 & 0.069342 & 0.00512540 & 0.011680 & 0.9554 & $0.968$\\
0.5 & 0.045414 & 0.00480726 & 0.012219 & 0.9683 & $0.978$\\
0.7 & 0.033250 & 0.00435881 & 0.014905 & 0.9708 & $0.980$\\
0.8 & 0.026335 & 0.00388293 & 0.019163 & 0.9691 & ---\\
0.9 & 0.019027 & 0.00286815 & 0.032812 & 0.9567 & $0.978$\\
0.99 & 0.015833 & 0.00122120 & 0.222170 & 0.7894 & $0.880$\\
0.999 & 0.011135 & 0.00320693 & 1.19180 & 0.8806 & $0.953$\\
\end{tabular}
\end{ruledtabular}
\end{smtable}

The Laurent terms of the neighboring poles at the drive, $P_n=|R_n/(\Omega_c-\omega_n)|$, have $P_0/P_1\le0.300$ and $P_2/P_1\le0.061$ for $\chi\le0.99$. Closer to extremality $P_0/P_1$ reaches the values of Table~\ref{tab:laurent}, so one drive frequency cannot identify the residue there; at $\chi=0.99$ the near equality of $|R_1|=0.00122120$ and $|\Delta z|=0.00125153$ hides a regular amplitude $0.222$.

\begin{smtable}[0.6\textwidth]
\caption{Ratio $P_0/P_1$ of the Laurent terms of the fundamental and the first overtone at the drive, close to extremality.}
\label{tab:laurent}
\begin{ruledtabular}
\begin{tabular}{lcccc}
$\epsilon\simeq$ & $6.5\times10^{-5}$ & $10^{-5}$ & $2.2\times10^{-6}$ & $10^{-6}$\\ \hline
$P_0/P_1$ & $1.450$ & $1.055$ & $1.442$ & $0.163$\\
\end{tabular}
\end{ruledtabular}
\end{smtable}

\paragraph{A removable vertex.} Since $\Box(\phi_1^3)=3\phi_1^2\Box\phi_1+6\phi_1(\nabla\phi_1)^2$, the vertex $\phi(\nabla\phi)^2$ is removed by the field redefinition $\phi_3=\phi_1^3/6$ and radiates nothing, yet its frozen-source scan has first-overtone residues of $(1.081$--$1.780)\times10^{-4}$, which cancel exactly against the regular part at $\Omega_c$. A frozen-source residue is not by itself physical; the on-shell $z(\Omega_c)$ is.

\paragraph{Photon-sphere parity.} For Schwarzschild, with $f=1-2/r$, $U=f/r^2$ and $\psi=r\phi_{\ell m}$, the resonant cubic source is $3C_\ell UP$, $P=\psi_0^2\bar\psi_0$, $C_\ell=\int|Y_{\ell\ell}|^4d\Omega\sim\sqrt L/(2\sqrt2\pi^{3/2})$. Near the orbit, with $y=(L\alpha)^{1/2}(r_*-r_{*c})$ and $\alpha=(-U_c''/2)^{1/2}=1/27$, the modes obey
\begin{equation*}
[\partial_y^2+y^2-i(2n+1)-L^{-1/2}by^3]\psi_n=O(L^{-1})
\end{equation*}
with $b=U_c'''/(6\alpha^{5/2})=2/(3\sqrt3)$. At leading order $\psi_n$ has parity $(-1)^n$ and the derivative-free source has no projection on $\psi_1$; the cubic barrier term gives, with the bilinear outgoing pairing, $\mathcal P_1\sim3C_\ell U_cb/\sqrt L$ against $\mathcal P_0\sim3C_\ell U_c$, a local suppression
\begin{equation*}
\mathcal P_1/\mathcal P_0=2/(3\sqrt{3L}).
\end{equation*}
A vertex with one radial derivative, $\phi^2(\partial_{r_*}\phi)_t$, is odd and couples at leading order.

The normalization at null infinity undoes the suppression, because in the oscillator region a unit-radiation overtone $n$ carries an extra factor $L^{-n/2}$. Matched WKB for $\ell=m\to\infty$ gives $R_1\sim K_1L^{-1/2}$ and $R_0\sim K_0L^{-1/2}$ with
\begin{equation*}
K_1/K_0=2/(3r_{\rm p}\rho_c).
\end{equation*}
For the height function $\mathsf h$ of this section, outward transport normalized at infinity gives
\begin{equation*}
 \log\rho_c=-\int_{r_{\rm p}}^\infty\!\left[
 \Gamma\left(\frac{q_\omega}{p_r}-\mathsf h'\right)
 -\frac{1}{\xi(1+\xi)}\right]dr ,
\end{equation*}
where $\xi=r-r_{\rm p}$, $p_r=u_c\xi\sqrt{r(r+2r_{\rm p})}$, and $q_\omega=\mathcal A(\mathcal A u_c-\chi)/\Delta_K+\chi(1-\chi u_c)$ with $\mathcal A=r^2+\chi^2$. The equatorial orbit fixes $r_{\rm p}$, $u_c$ and $\Gamma$ as in Sec.~\ref{sec:eik}. The subtraction cancels the orbit singularity. Table~\ref{tab:rhoc} compares the resulting $K_1/K_0$ with the computed $|R_1/R_0|$ at $\ell=512$.

\begin{smtable}[0.55\textwidth]
\caption{Photon-sphere parity: $\rho_c$ from the integral above, the matched ratio $K_1/K_0$, and the computed $|R_1/R_0|$ at $\ell=512$.}
\label{tab:rhoc}
\begin{ruledtabular}
\begin{tabular}{lccc}
$\chi$ & $\rho_c$ & $K_1/K_0$ & $|R_1/R_0|$\\ \hline
$0$ & $0.267154800$ & $0.831810705$ & $0.8318111$\\
$0.7$ & $0.490591627$ & $0.674951792$ & $0.6745686$\\
\end{tabular}
\end{ruledtabular}
\end{smtable}

The fitted powers of $|R_1|$ on $256\le\ell\le512$ are $-0.500890$ and $-0.500631$, and the derivative vertex gives $R_{1,d}=-0.0000040371+0.0266348213i$ against the predicted $iC_\ell/54=0.0266347231i$. Both residues fall as $L^{-1/2}$ with a ratio of order one; the split amplitude $|R_1/\Delta|$ grows as $\sqrt L$, while the causal pole contribution over a damping time, $-iR_1te^{-i\omega_1t}$, falls as $L^{-1/2}$.

\section{Third-order coupling on Schwarzschild}\label{sec:grav}

\paragraph{Reference values.} Reference~\cite{Khera:2026cub} gives the cubic strain at $\Omega$ in the spherical $(2,2)$ harmonic as $C=z|A_0|^2A_0$, summed over the channels with the same parent product, and $z=0.398322+0.090007i$ for $I_0^2\bar I_0$ at $\chi_*=0.692085$ in its Table~I. Reference~\cite{Khera:2026rxn} describes the method, and the channel-resolved data of the two papers for the six products at spins from 0 to 0.9~\cite{KheraYang:2026data} come at two resolutions; we use the finer one, from commit d5e37a8. These values are an independent check of ours, below and in Sec.~\ref{sec:kerr3}, where one paragraph also compares with the first version of Ref.~\cite{Khera:2026cub}.

\paragraph{Method.} At $\chi=0$ we computed the coupling of $I_0^2\bar I_0$ from second- and third-order Regge-Wheeler-Zerilli theory with Bondi strain extraction. The parent is the polar pair $H_{22}=A_0e^{-i\omega_0u}$, $H_{2,-2}=\bar A_0e^{i\bar\omega_0u}$ with $u$ now the retarded time of an inertial Bondi frame. At second order $2\otimes2$ gives the polar $(4,4)$ field at $m=4$ and, at $m=0$, where the parents have distinct signed frequencies, the polar $L=0,2,4$ and axial $L=1,3$ fields. We used the regulated quadratic sources of Ref.~\cite{Bucciotti:2024zyp}; the mixed frequency $\omega_0-\bar\omega_0=-2i\gamma_0$ lies on the branch cut, and, as in Refs.~\cite{Khera:2026cub,Khera:2026rxn}, we take the mean of its two lateral continuations. The driven monopole and dipole keep the forced mass and spin profiles, with stationary shifts fixed by the final remnant (a stationary shift times the parent radiates at $\omega_0$, not at $\Omega_c$).

The cubic source
\begin{equation*}
8\pi T^{\rm eff}=-G^{[2]}(h_+,h_{11})-G^{[2]}(h_-,h_{20})-\tfrac12G^{[3]}(h_+,h_+,h_-),
\end{equation*}
with $h_\pm$ the signed-frequency parents and $h_{20}$, $h_{11}$ the second-order fields, is projected on tensor harmonics~\cite{Martel:2005ir} and propagated with a compact hyperboloidal Zerilli equation, and the strain includes the nonlinear Bondi corrections.

\paragraph{Validation.} Table~\ref{tab:schwval} compares the quadratic $(4,4)$ ratio with Ref.~\cite{Bucciotti:2024zyp} and with Ref.~\cite{Chen:2026wlo}, which computed Schwarzschild response kernels to arbitrary order, the $(6,6)$ cubic strain of three positive-frequency parents with Ref.~\cite{Chen:2026wlo}, and the decaying Bondi charges per $|A_0|^2e^{-2\gamma_0u}$ with those read from the metric. The second-order metric satisfies the Einstein equations to $1.3\times10^{-9}$, and the cubic Bianchi identities hold to $7.2\times10^{-11}$.

\paragraph{The on-shell coupling.} We find
\begin{equation*}
z_c=0.134972+0.017258i
\end{equation*}
(radial spread $2\times10^{-6}$). The data of Ref.~\cite{Khera:2026cub} give $0.1349724+0.0172576i$, which differs from ours by $1.3\times10^{-7}$ in absolute terms. The drive $K=-i\Delta z_c$ per unit parent product is $0.00141385-0.00351766i$.

\begin{smtable}[0.85\textwidth]
\caption{Validation of the Schwarzschild calculation. Comparison column: agreement with Refs.~\cite{Bucciotti:2024zyp,Chen:2026wlo} for the quadratic ratio, and the value of Ref.~\cite{Chen:2026wlo} for the cubic strain. The two Bondi charges, per $|A_0|^2e^{-2\gamma_0u}$, agree with those read from the metric to $5\times10^{-12}$.}
\label{tab:schwval}
\begin{ruledtabular}
\begin{tabular}{lll}
Quantity & This calculation & Comparison\\ \hline
Quadratic $(4,4)$ ratio & $0.153122626963-0.010443911002i$ & to $2\times10^{-12}$\\
$(6,6)$ cubic strain & $0.04034431403-0.00653401298i$ & $0.040344314019-0.006534012981i$\\
Bondi charge $|\omega_0|^2/(16\pi\gamma_0)$ & $0.032994992688$ & \\
Bondi charge $2\RE\omega_0/(16\pi\gamma_0)$ & $0.167126089311$ & \\
\end{tabular}
\end{ruledtabular}
\end{smtable}

\paragraph{The frozen-source scan.} Holding the completed source fixed and scanning the drive through $\omega_1$ gives the residue $R_1=0.00605018-0.00210627i$, a pole term $R_1/\Delta=0.191060-0.127928i$ and a regular part $-0.056088+0.145186i$ at $\Omega_c$, which interfere destructively; the pole carries 59.63\% of the summed magnitudes.

In gravity this split is not physical. Here $\nu=\omega_0-\bar\omega_0$ is the neutral-sector frequency in remnant-mass units. The monopole coordinate changes
\begin{equation*}
\xi^t=Y_{00}T_j(\sigma)e^{-i\nu\tau},\qquad T_1=256\sigma^4(1-\sigma)^4,\qquad T_2=(2\sigma-1)T_1,\qquad \sigma=2/r,
\end{equation*}
of order $A_0\bar A_0$ preserve the asymptotic frame, the horizon condition and the on-shell strain ($|\delta z_c|<2\times10^{-15}$), yet change the refrozen residue by $-0.02611791-0.01559704i$ and $-0.00640905+0.01819062i$, and their real combinations move $R_1$ in any direction. The Laurent term of the second overtone at the drive is 3.32 times that of the first. As for the removable scalar vertex, only the on-shell $z_c$ and $K$ are physical.

\paragraph{Channel dependence.} Table~\ref{tab:contrib} decomposes $z_c$ into seven contributions, which sum to the total to $4.8\times10^{-12}$; individual rows depend on gauge and subtraction conventions. The low multipoles satisfy the null-infinity reconstruction equations of Ref.~\cite{Khera:2026cub},
\begin{equation*}
\Psi_2^\circ=\Phi_{22}^\circ/(-i\nu)-2\Lambda^\circ,\qquad \Psi_1^\circ=2\Phi_{12}^\circ/(-i\nu)+\Phi_{01}^\circ,
\end{equation*}
for the monopole and the dipole, to $3.0\times10^{-11}$ and $3.4\times10^{-9}$. The radial Green function of Ref.~\cite{Chen:2026wlo} applied to our source gives $0.134972446616+0.017257586659i$, in agreement to $2.4\times10^{-10}$.

\begin{smtable}[0.55\textwidth]
\caption{Contributions to the Schwarzschild strain $z_c$ of $I_0^2\bar I_0$ in the spherical $(2,2)$ harmonic, including the Bondi coordinate-shift and shear-contact terms assigned to each source.}
\label{tab:contrib}
\begin{ruledtabular}
\begin{tabular}{ll}
Source & Strain\\ \hline
Direct cubic & $-0.001870-0.057534i$\\
$(4,4)$ polar exchange & $+0.055959-0.169016i$\\
$(0,0)$ polar exchange & $-0.172506+0.095208i$\\
$(1,0)$ axial exchange & $+0.070044+0.163901i$\\
$(2,0)$ polar exchange & $+0.176474-0.013801i$\\
$(3,0)$ axial exchange & $-0.001193+0.003031i$\\
$(4,0)$ polar exchange & $+0.008065-0.004531i$\\ \hline
Total & $+0.134972+0.017258i$\\
\end{tabular}
\end{ruledtabular}
\end{smtable}

Omitting the driven monopole and dipole gives $0.237435-0.241851i$ and violates the cubic Bianchi identities (normalized residual $0.116882$ at $r=4M$). Either lateral continuation of the neutral fields alone moves $z_c$ by $0.0014$. Re-expanding about the initial stationary state gives the same result as expanding about the final state. The drive is invariant under a consistent stationary redefinition of the remnant.

We computed the other five products $I_aI_b\bar I_c$ with $a,b,c\in\{0,1\}$, retaining all exchanges. The second-order Einstein residuals are at most $2.6\times10^{-9}$ and the cubic Bianchi residuals at most $8\times10^{-10}$. The product $I_0^2\bar I_1$ shares the positive pair and its $(4,4)$ exchange with $I_0^2\bar I_0$. All five of its neutral exchanges, including the driven monopole and dipole, occur at the off-axis frequency $\omega_0-\bar\omega_1$. We obtain $0.0340058715+0.0106717167i$.

In the four products containing $I_0\bar I_0$ or $I_1\bar I_1$ the neutral frequencies $-2i\gamma_0$ and $-2i\gamma_1$ lie on the branch cut. All contours lie above the critical angle of each drive, and varying the contour angle by $3^\circ$ or the grid changes each coupling by less than $10^{-4}$ in relative terms. The data of Ref.~\cite{Khera:2026cub} agree with all six values to between $1.8\times10^{-9}$ and $2.4\times10^{-6}$ in absolute terms, as the last column of Table~\ref{tab:channels} shows. The time evolution below needs no continuation and confirms our value for $I_0^2\bar I_0$.

\begin{smtable}[0.72\textwidth]
\caption{Our Schwarzschild couplings for the six products $I_aI_b\bar I_c$ with $a,b,c\in\{0,1\}$ at $\chi=0$, the neutral pair on the imaginary axis that each product's second-order fields contain, and the distance from the data of Ref.~\cite{Khera:2026cub} at the finer resolution~\cite{KheraYang:2026data}.}
\label{tab:channels}
\begin{ruledtabular}
\begin{tabular}{lllc}
Product & On-axis pair & This calculation & $|z-z_{\rm Ref}|$\\ \hline
$I_0^2\bar I_1$ & none & $0.0340059+0.0106717i$ & $1.8\times10^{-9}$\\
$I_1^2\bar I_0$ & none & $0.0249990-0.0539926i$ & $3.2\times10^{-7}$\\
$I_0^2\bar I_0$ & $I_0\bar I_0$ & $0.1349725+0.0172576i$ & $1.3\times10^{-7}$\\
$I_0I_1\bar I_0$ & $I_0\bar I_0$ & $0.1837750-0.0587556i$ & $4.5\times10^{-8}$\\
$I_0I_1\bar I_1$ & $I_1\bar I_1$ & $0.0596129-0.0297049i$ & $5.8\times10^{-7}$\\
$I_1^2\bar I_1$ & $I_1\bar I_1$ & $0.0023131-0.0308190i$ & $2.4\times10^{-6}$\\
\end{tabular}
\end{ruledtabular}
\end{smtable}

\paragraph{Helicity channels.} Each parent combines the even and odd modes into single-helicity parts, $U=(E+O)/2$, which is the Teukolsky mode $q$ of Ref.~\cite{Khera:2026cub}, and $B=(E-O)/2$, the conjugated contribution of the reflected mode $\tilde q$; the odd mode is the Regge-Wheeler partner normalized by the Chandrasekhar map, and $U+B$ reproduces the polar parent. With mixed-parity second-order fields, each product splits into eight helicity channels whose sum reproduces the polar coupling to $1.5\times10^{-10}$. The channel with all three parents conjugated vanishes, to $10^{-8}$ in $I_0^2\bar I_0$ on both lips, as Ref.~\cite{Khera:2026rxn} shows at every order.

The two self-conjugate second-order pairs, $q_0\bar q_0$ and $\bar{\tilde q}_0\tilde q_0$, carry complex-conjugate $(2,0)$ strains, $-0.012656\pm0.044140i$, which with a small remaining pair, $0.000207$, give the real strain $-0.025105$ of $I_0\bar I_0$; the neutral field is real only when both pairs are kept. The cubic channels that contain $\bar{\tilde q}_0\tilde q_0$ raise $|z_c|$ by a factor of 1.83. Section~\ref{sec:kerr3} gives the same decomposition on Kerr.

\paragraph{Time-domain check.} We evolved the full Regge-Wheeler-Zerilli hierarchy on hyperboloidal slices from the horizon to null infinity. The parent and its mirror drive the quadratic fields, including the constrained monopole and dipole. The cubic source retains the radiative transients. Across 15 windows with starts $8$--$16M$ and durations $18$--$30M$, the quadratic $(4,4)$ and same-sign cubic $(6,6)$ couplings agree with Ref.~\cite{Chen:2026wlo} to $1.8\times10^{-9}$ and $1.6\times10^{-7}$, respectively.

Fitting the mixed $(2,2)$ Bondi strain with independently evolved exchange transients gives a median
\begin{equation*}
\hat z=0.13432+0.01673i
\end{equation*}
and a maximum excursion $|\delta z|=0.00257$ across the windows. Varying the resolution, transient templates and filter over the adopted range increases the excursion to $0.01916$, rounded outward to an empirical error radius of $0.020$.

The causal impulse response gives $0.135014+0.017141i$. Both estimates agree with the frequency-domain value $z_c=0.134972+0.017258i$ obtained with the same source conventions and Bondi extraction. The distance from $\hat z$ to $z_c$ is $0.00084$, inside the empirical radius. This radius measures sensitivity to the numerical choices and has no Gaussian interpretation.

\section{Third-order calculation on Kerr}\label{sec:kerr3}

\paragraph{Formulation.}
We expand the metric about Kerr, $g=g_{\rm Kerr}+h_1+h_2+h_3$, and write $G^{[j]}$ for the $j$th metric derivative of the Einstein tensor, as in the Schwarzschild calculation above. The parent is the reflection-symmetric $(2,2,0)$ mode, $h_1=A_0x_++\bar A_0x_-$ with $x_-=\bar x_+$, normalized so that the spherical $(2,2)$ harmonic of its strain at null infinity is $A_0e^{-i\omega_0u}$. Each $x_\pm$ is the sum of two helicity parts reconstructed from Hertz potentials in outgoing radiation gauge~\cite{Green:2019nam}, $x_+=U_++B_+$, with $U_+$ the mode $q_0$ of Ref.~\cite{Khera:2026cub} and $B_+$ the conjugated contribution of its reflected mode $\tilde q_0$; at $\chi=0$ they reduce to the parts $U$ and $B$ used above. The second-order metric is
\begin{equation*}
h_2=A_0^2h_{++}+2|A_0|^2h_{+-}+\bar A_0^2h_{--},
\end{equation*}
with
\begin{equation}
G^{[1]}(h_{++})=-\tfrac12G^{[2]}(x_+,x_+),\qquad
G^{[1]}(h_{+-})=-\tfrac12G^{[2]}(x_+,x_-),
\label{s:kerr2}
\end{equation}
and the part of $h_3$ proportional to $A_0^2\bar A_0$ obeys $G^{[1]}(h_3)=S_3$,
\begin{equation}
S_3=-G^{[2]}(x_-,h_{++})-2G^{[2]}(x_+,h_{+-})
-\tfrac12G^{[3]}(x_+,x_+,x_-).
\label{s:kerr3}
\end{equation}
The first term is the exchange of the $m=4$ pair at frequency $2\omega_0$, the second the exchange of the neutral $m=0$ pair at $\omega_0-\bar\omega_0=-2i\gamma_0$, and the third the direct cubic vertex.

\paragraph{Second-order metrics.}
We solve all ten components of Eq.~\eqref{s:kerr2} for the metric itself, in the gauge $h_{ab}n^b=0$ with $n^a$ the ingoing principal null direction, by spectral least squares in radius and polar angle. The radial coordinate runs along a ray rotated into the complex plane, on which the outgoing solution decays; the solution includes the driven monopole and dipole of the neutral sector. At $\chi=0.692085$ the least-squares residuals of the three helicity pairs of $h_{++}$ are below $5\times10^{-11}$, the Einstein equations evaluated between the collocation points hold to $5\times10^{-9}$, and the spherical $(4,4)$ strain agrees with an independent radial Teukolsky solve to $4\times10^{-9}$ and with the fits of Ref.~\cite{Khera:2024bjs} to $0.2\%$, well inside their stated accuracy; for the neutral metric the Einstein residuals are at most $2\times10^{-6}$.

\paragraph{The neutral pair.}
The frequency $-2i\gamma_0$ lies on the branch cut of the radial functions along the negative imaginary axis. As in Refs.~\cite{Khera:2026cub,Khera:2026rxn} and in the Schwarzschild calculation above, we take the mean of the two lateral continuations of $h_{+-}$; Ref.~\cite{Khera:2026rxn} obtains this mean by taking the integral along the cut in principal value. The two continuations give values of $z$ that differ by $1.0\%$ at $\chi=0.3$, $0.22\%$ at $\chi=0.692085$ and $0.03\%$ at $\chi=0.9$. Their radiative content is fixed by outgoing solutions of the radial Teukolsky equation matched at null infinity. The difference of the two continuations is a vacuum perturbation regular at the horizon, which we reconstruct from Hertz potentials, so the mean follows from one continuation and half the contribution of this difference.

\paragraph{Third order and strain.}
From $S_3$ we form the source of the Teukolsky equation for $\psi_4^{(3)}$ at $\Omega=2\omega_0-\bar\omega_0$ and $m=2$, solve the separated radial equations with ingoing behavior at the horizon and outgoing behavior at infinity, and read the strain from $r\psi_4^{(3)}$ at null infinity. With outgoing second-order fields the transformation to a Bondi frame changes the strain at this frequency only at order $1/r$, so no contact terms arise. Projecting on spin-weighted spherical harmonics gives the couplings
\begin{equation*}
Z_{L2}=H^{(3)}_{L2}/(A_0^2\bar A_0);
\end{equation*}
the coupling of the Letter is $z=Z_{22}$. Splitting each parent into $U$ and $B$ gives eight helicity channels, labeled by the parts taken for the two factors $x_+$ and for $x_-$.

\paragraph{Validation.}
(i)~At $\chi=0$ the Kerr calculation gives $z=0.13490+0.01697i$, against $0.13497+0.01726i$ from the Regge-Wheeler-Zerilli calculation above, a difference of $0.2\%$; the helicity channels agree to $3\times10^{-5}$, and to $1.3\times10^{-4}$ for those containing the pair $B_+B_-$.

(ii)~The third variation of the Einstein tensor, which combines $G^{[1]}$, $G^{[2]}$ and $G^{[3]}$, vanishes along the Kerr family in mass and spin to $1.5\times10^{-12}$ and along pure-gauge families to $2.3\times10^{-14}$, at real and at complex radii.

(iii)~For the product $I_0^2\bar I_1$ the neutral pair has frequency $\omega_0-\bar\omega_1$ off the cut and no continuation is needed. Table~\ref{tab:kerrval} compares our couplings at $\chi=0.692085$ with Table~I of Ref.~\cite{Khera:2026cub}; the differences are within our numerical error for this channel ($1.1\times10^{-3}$ in $Z_{22}$).

\begin{smtable}[0.7\textwidth]
\caption{Couplings of $I_0^2\bar I_1$ at $\chi=0.692085$: our values, those of Table~I of Ref.~\cite{Khera:2026cub}, and the relative differences.}
\label{tab:kerrval}
\begin{ruledtabular}
\begin{tabular}{lccc}
 & This calculation & Ref.~\cite{Khera:2026cub} & Difference\\ \hline
$Z_{22}$ & $0.0972+0.0401i$ & $0.096999+0.039882i$ & $0.27\%$\\
$Z_{32}$ & $0.01586-0.00787i$ & $0.015839-0.007880i$ & $0.14\%$\\
$Z_{42}$ & $-0.00034+0.00231i$ & $-0.000341+0.002315i$ & $0.08\%$\\
\end{tabular}
\end{ruledtabular}
\end{smtable}

\paragraph{The coupling of $I_0^2\bar I_0$.}
Table~\ref{tab:kerrz} gives the complete and reduced couplings through $\chi=0.995$. The value at $\chi=0$ comes from the Regge-Wheeler-Zerilli calculation. Up to $\chi=0.8$ the drive per unit $A_0|A_0|^2$,
\begin{equation*}
K=-i\Delta z,\qquad \Delta=2\omega_0-\bar\omega_0-\omega_1,
\end{equation*}
stays between $3.8\times10^{-3}$ and $4.9\times10^{-3}$ in modulus, with its maximum at $\chi=0.6$, so the growth of $z$ is that of $1/\Delta$. From $\chi=0.8$ to $0.99$ the drive falls sixfold. Over the last five spins in the table it varies little as $|z|$ rises to $8.0$. At $\chi=0.692085$ the strain in the spherical $(3,2)$ harmonic is $Z_{32}=0.05100-0.01778i$, so that $Z_{32}/z=0.1122-0.0700i$.

\begin{smtable}[0.8\textwidth]
\caption{Coupling $z$ of $I_0^2\bar I_0$ into the spherical $(2,2)$ strain on Kerr; Table~\ref{tab:kerrky} compares it with Ref.~\cite{Khera:2026cub}. Third column: factor by which the channels $BBU$ and $UBU+BUU$ raise $|z|$, with $z_{\rm red}$ the coupling without them. Last two columns: drive per unit $A_0|A_0|^2$ and its modulus.}
\label{tab:kerrz}
\begin{ruledtabular}
\begin{tabular}{lcccc}
$\chi$ & $z$ & $|z/z_{\rm red}|$ & $10^3(-i\Delta z)$ & $10^3|\Delta z|$\\ \hline
$0$ & $0.1350+0.0173i$ & 1.83 & $1.41-3.52i$ & 3.79\\
$0.1$ & $0.1556+0.0195i$ & 1.79 & $1.47-3.78i$ & 4.06\\
$0.2$ & $0.1798+0.0228i$ & 1.75 & $1.54-4.04i$ & 4.32\\
$0.3$ & $0.2083+0.0277i$ & 1.72 & $1.60-4.27i$ & 4.56\\
$0.4$ & $0.2423+0.0354i$ & 1.69 & $1.66-4.46i$ & 4.76\\
$0.5$ & $0.2834+0.0470i$ & 1.68 & $1.72-4.58i$ & 4.89\\
$0.6$ & $0.3349+0.0648i$ & 1.67 & $1.78-4.60i$ & 4.93\\
$0.692085$ & $0.3983+0.0900i$ & 1.68 & $1.81-4.48i$ & 4.83\\
$0.75$ & $0.4535+0.1134i$ & 1.70 & $1.82-4.29i$ & 4.66\\
$0.8$ & $0.5202+0.1429i$ & 1.73 & $1.81-4.03i$ & 4.42\\
$0.825$ & $0.5649+0.1637i$ & 1.75 & $1.80-3.85i$ & 4.25\\
$0.85$ & $0.6217+0.1917i$ & 1.77 & $1.78-3.62i$ & 4.04\\
$0.875$ & $0.6961+0.2321i$ & 1.79 & $1.74-3.34i$ & 3.76\\
$0.9$ & $0.7968+0.2950i$ & 1.81 & $1.68-2.96i$ & 3.41\\
$0.925$ & $0.9349+0.4036i$ & 1.82 & $1.56-2.47i$ & 2.92\\
$0.95$ & $1.113+0.610i$ & 1.77 & $1.33-1.79i$ & 2.23\\
$0.96$ & $1.185+0.739i$ & 1.72 & $1.16-1.45i$ & 1.86\\
$0.97$ & $1.249+0.892i$ & 1.60 & $0.94-1.10i$ & 1.44\\
$0.98$ & $1.370+1.024i$ & 1.41 & $0.63-0.76i$ & 0.99\\
$0.985$ & $1.625+1.053i$ & 1.32 & $0.45-0.65i$ & 0.79\\
$0.9875$ & $1.943+1.062i$ & 1.30 & $0.36-0.63i$ & 0.73\\
$0.99$ & $2.590+1.101i$ & 1.34 & $0.28-0.64i$ & 0.70\\
$0.9925$ & $4.02+1.29i$ & 1.45 & $0.24-0.68i$ & 0.72\\
$0.995$ & $7.71+2.20i$ & 1.61 & $0.26-0.72i$ & 0.77\\
\end{tabular}
\end{ruledtabular}
\end{smtable}

A calculation with coupled radial and angular equations~\cite{ZhangKerrSlow} continues the full response beyond the range of the channel decomposition,
\begin{equation*}
\begin{array}{c|cc}
 \chi & z & 10^3|K|\\ \hline
 0.998 & 24.76+14.07i & 0.625\\
 0.999 & 20.96+39.91i & 0.338
\end{array}
\end{equation*}
Here $z$ includes both helicities and uses the same mean of the two neutral continuations as Table~\ref{tab:kerrz}. The two numerical formulations in Ref.~\cite{ZhangKerrSlow} differ by less than $8\times10^{-4}$ in $z$ at these spins. The further decrease in $|K|$ confines the plateau to a finite spin range.

\begin{smtable}
\caption{Helicity channels of $I_0^2\bar I_0$ at $\chi=0.692085$: contributions to the spherical $(2,2)$ and $(3,2)$ strains per unit $A_0^2\bar A_0$. The three letters give the helicity parts of the two unconjugated factors and of the conjugated factor; mixed rows sum both orderings. Below the sum: the sum without $BBU$ and $UBU+BUU$, and the values in Table~I of Ref.~\cite{Khera:2026cub}.}
\label{tab:kerrchannels}
\begin{ruledtabular}
\begin{tabular}{lcc}
Channel & $(2,2)$ & $(3,2)$\\ \hline
$UUU$ & $-0.0155+0.0493i$ & $\phantom{-}0.0000+0.0033i$\\
$UUB$ & $\phantom{-}0.2665+0.0923i$ & $\phantom{-}0.0550+0.0123i$\\
$UBU+BUU$ & $\phantom{-}0.1108+0.0073i$ & $-0.0072-0.0273i$\\
$UBB+BUB$ & $-0.0174-0.0763i$ & $-0.0038-0.0045i$\\
$BBU$ & $\phantom{-}0.0539+0.0174i$ & $\phantom{-}0.0070-0.0016i$\\
$BBB$ & $0$ & $0$\\ \hline
Sum & $\phantom{-}0.3983+0.0900i$ & $\phantom{-}0.0510-0.0178i$\\
Without $BBU$, $UBU+BUU$ & $\phantom{-}0.2336+0.0653i$ & $\phantom{-}0.0512+0.0111i$\\ \hline
Ref.~\cite{Khera:2026cub}, Table~I & $\phantom{-}0.398322+0.090007i$ & $\phantom{-}0.050996-0.017777i$\\
\end{tabular}
\end{ruledtabular}
\end{smtable}

\paragraph{Comparison with Ref.~\cite{Khera:2026cub}.}
Table~\ref{tab:kerrchannels} gives the helicity channels at $\chi=0.692085$. Five channels contribute. The channel with all three factors of type $B$ vanishes, as shown in Ref.~\cite{Khera:2026rxn}. Its channel-resolved data~\cite{KheraYang:2026data} agree with our channels one by one, to $3.1\times10^{-5}$ or better in absolute terms at the eight common spins from 0.1 to 0.9. Our $UUU$, $UUB$, $UBU+BUU$, $UBB+BUB$ and $BBU$ correspond to its channels $+++$, $++-$, $+-+$, $+--$ and $--+$. Table~\ref{tab:kerrky} compares the sums, which agree to $7.2\times10^{-5}$ in absolute and $8.4\times10^{-5}$ in relative terms at all ten spins, within our errors.

References~\cite{Khera:2026cub,Khera:2026rxn} reconstruct the lower-order metrics in two light-cone gauges joined at an interface and solve the Teukolsky equations at each order on hyperboloidal slices along complex radial contours. We solve the second-order Einstein equations for the metric itself in the gauge $h_{ab}n^b=0$ by spectral least squares and form the mean of the two lateral continuations from one continuation and a reconstructed vacuum difference. Both calculations average the two lateral continuations of the neutral pair. The zero-spin evolution in Sec.~\ref{sec:grav} tests this shared prescription without analytic continuation.

A real, reflection-symmetric perturbation contains both the mode and its mirror. Pairing each with its own conjugate gives two pairs. The two cross pairs complete the set. The neutral second-order field is twice the sum over these four pairs. At $\chi=0.692085$ the $(2,0)$ strain of this field at null infinity, per $2|A_0|^2$, is $-0.070780$, real to $5\times10^{-9}$ as required by reflection symmetry. The mode paired with its conjugate alone gives $-0.035410+0.026293i$ and the corresponding mirror pair gives the complex conjugate. The cross pairs give $4\times10^{-5}$ and zero. Reality also holds at $\chi=0.8$ (to $10^{-9}$) and at $\chi=0$. In the radiated energy and angular momentum, the mode alone and its mirror alone each carry exactly half.

In the channels $BBU$ and $UBU+BUU$ the reflected mode is paired with its own conjugate. As the third column of Table~\ref{tab:kerrz} shows, they raise $|z|$ by a factor between 1.67 and 1.83 at each computed spin up to 0.96, and by 1.30 to 1.61 from 0.97 to 0.995. The row below the sum in Table~\ref{tab:kerrchannels} gives the coupling without them at $\chi=0.692085$. Each channel includes its direct, $m=4$ and neutral terms. At $\chi=0$, removing only the exchange through the pair $\bar{\tilde q}_0\tilde q_0$ gives a different number. For $I_0^2\bar I_1$, which contains no such pair, the two calculations agree as stated above.

\begin{smtable}[0.8\textwidth]
\caption{Coupling $z$ of $I_0^2\bar I_0$ compared with Ref.~\cite{Khera:2026cub}: our value, its value (its data~\cite{KheraYang:2026data} at the finer resolution, and its Table~I at $\chi=0.692085$), the modulus of the difference, and our error. At $\chi=0$ our error is the difference between our two determinations, the Green-function value and the helicity sum of Sec.~\ref{sec:grav}.}
\label{tab:kerrky}
\begin{ruledtabular}
\begin{tabular}{lcccc}
$\chi$ & This calculation & Ref.~\cite{Khera:2026cub} & Difference & Our error\\ \hline
$0$ & $0.1349724+0.0172575i$ & $0.1349724+0.0172576i$ & $3\times10^{-8}$ & $1\times10^{-7}$\\
$0.1$ & $0.15565+0.01947i$ & $0.15565+0.01946i$ & $6\times10^{-6}$ & $1\times10^{-4}$\\
$0.2$ & $0.17982+0.02276i$ & $0.17982+0.02275i$ & $4\times10^{-6}$ & $1\times10^{-4}$\\
$0.3$ & $0.20832+0.02775i$ & $0.20832+0.02775i$ & $3\times10^{-6}$ & $1\times10^{-4}$\\
$0.4$ & $0.24227+0.03537i$ & $0.24227+0.03538i$ & $3\times10^{-6}$ & $2\times10^{-4}$\\
$0.5$ & $0.28338+0.04702i$ & $0.28338+0.04702i$ & $2\times10^{-6}$ & $2\times10^{-4}$\\
$0.6$ & $0.33492+0.06484i$ & $0.33491+0.06483i$ & $2\times10^{-5}$ & $3\times10^{-4}$\\
$0.692085$ & $0.39833+0.08999i$ & $0.398322+0.090007i$ & $2\times10^{-5}$ & $1\times10^{-4}$\\
$0.8$ & $0.52016+0.14293i$ & $0.52016+0.14294i$ & $8\times10^{-6}$ & $1.3\times10^{-4}$\\
$0.9$ & $0.79677+0.29503i$ & $0.79684+0.29503i$ & $7\times10^{-5}$ & $2.5\times10^{-4}$\\
\end{tabular}
\end{ruledtabular}
\end{smtable}

\paragraph{Earlier version of Ref.~\cite{Khera:2026cub}.}
The first version of Ref.~\cite{Khera:2026cub} (arXiv:2610.20547v1) contained three of the five channels, $UUU$, $UUB$ and $UBB+BUB$, at the coarser of the two resolutions of the released data~\cite{KheraYang:2026data}. Without $BBU$ and $UBU+BUU$ our calculation reproduces the entries of its Table~I for $I_0^2\bar I_0$ at $\chi=0.692085$, $0.233595+0.065330i$ in the $(2,2)$ and $0.051180+0.011079i$ in the $(3,2)$ harmonic, to $6\times10^{-5}$ and $3\times10^{-5}$ in relative terms. The other two rows of that table are unchanged between versions.

We also compared with the values in Fig.~3 of that version, read from the vector paths. Our calculation reproduces the plotted values at $\chi=0$, $0.3$, $0.5$ and $0.8$ to $1.7\times10^{-4}$, $1.8\times10^{-4}$, $3.1\times10^{-4}$ and $2.2\times10^{-3}$ in relative terms, consistent with the resolution of that version. The plotted values equal the sums of the same three channels in the coarser data to $2\times10^{-9}$ in absolute terms.

At zero spin the values of that version for the four products with an on-axis pair equal the sums of their channels without the reflected mode paired with its own conjugate, in the coarser data, to $4.3\times10^{-7}$ in absolute terms. The complete values are larger in modulus by factors of 1.83, 1.37, 1.15 and 1.24 for $I_0^2\bar I_0$, $I_0I_1\bar I_0$, $I_0I_1\bar I_1$ and $I_1^2\bar I_1$.

The first version of this Letter (arXiv:2612.07949v1) reported the difference, and the revision of Ref.~\cite{Khera:2026cub} includes all five channels. We retain the couplings of the first Letter except at $\chi=0.3$ and $0.5$, which we recomputed at higher resolution. The values moved by $1.0\times10^{-4}$ and $1.8\times10^{-4}$ in absolute terms, inside the errors quoted there.

\paragraph{Accuracy.}
All errors are distances in the complex plane. At $\chi=0.692085$, raising the radial resolution of the neutral metric from 40 to 64 points moves $z$ by $4.4\times10^{-4}$. Of this, $3.8\times10^{-4}$ lies in the channels $UUU$, $UUB$ and $UBB+BUB$ and $6\times10^{-5}$ in $BBU$ and $UBU+BUU$. Two different extrapolations of the cubic source to the horizon agree to $4\times10^{-5}$ at the higher resolution, and the contribution of the difference of the two continuations is converged to $10^{-5}$. We quote $1\times10^{-4}$ for $z$ and $3\times10^{-5}$ for $Z_{32}$ at this spin. For the other nonzero spins Table~\ref{tab:kerracc} gives the errors and their basis.

From $\chi=0.95$ on, the neutral metrics of the cross pairs need at least 22 points in polar angle; with 18 points $z$ stops converging in the radial resolution. The curvature conditions that fix the radiative content of the neutral metric are imposed multipole by multipole up to a truncation $\ell_{\max}$, which is converged at $\ell_{\max}=10$: raising it from 8 to 12 moves $z$ by $2\times10^{-4}$ at $\chi=0.95$ and by $1.1\times10^{-3}$ at $0.98$. We use $\ell_{\max}=8$ below $\chi=0.985$ and $\ell_{\max}=12$ from there on.

Two settings shared by all runs were varied as controls. Changing the angle of the complex radial contour from $-50^\circ$ to $-60^\circ$ moves $z$ by $6\times10^{-6}$, $7\times10^{-4}$, $7\times10^{-3}$ and $6\times10^{-3}$ at $\chi=0.8$, $0.99$, $0.9925$ and $0.995$. Moving the inner edge of the grid of the neutral metric, at $|u|=0.02$ with $u=(r-r_+)/(r-r_-)$, out to $0.03$ moves $z$ by $1.4\times10^{-4}$ at $\chi=0.99$ and $4.4\times10^{-3}$ at $0.995$. Moving it in to $0.01$ moves $z$ by $1.3\times10^{-3}$ at $\chi=0.99$ once the radial resolution is raised, since at equal resolution the smaller edge loses accuracy near the horizon. At $0.995$ this sequence did not converge at the available resolutions. Its last residual, $4.2\times10^{-2}$, enters the error at that spin.

The source is extrapolated from a polynomial fitted on $0.06\le|u|\le0.6$. At $\chi=0.99$ the degree-12 fits with lower cutoffs $0.06$ and $0.08$ differ by $5.8\times10^{-3}$, while both lie within $3.7\times10^{-3}$ of the adopted value. Fits starting at $|u|=0.03$ are not used at the highest spins, because they sample the region next to the inner edge, where the neutral metric is least accurate, and they depend on the contour angle.

\paragraph{Pole and remainder.}
Write the radial Teukolsky function of multipole $\ell$ as $R_\ell=P_\omega(r)f_\ell(u)$, $u=(r-r_+)/(r-r_-)$, where the Leaver factor $P_\omega$ carries the ingoing behavior at the horizon and the outgoing behavior at null infinity. Then $f_\ell$ is regular at $u=0$ and $u=1$, and the radial operator obeys $L_r(\omega)(P_\omega f)=\Phi P_\omega L_u(\omega)f$. Holding the source $T_\ell$ at $\Omega$ fixed in this factored form and varying the frequency of the radial operator defines
\begin{equation}
L_u(\omega)f_\ell(u;\omega)=\frac{T_\ell}{\Phi P_\Omega},\qquad Z(\omega)=\sum_\ell c_\ell f_\ell(1;\omega),
\label{s:Zomega}
\end{equation}
with $c_\ell$ the projections on the spherical $(2,2)$ strain. $Z(\Omega)$ is the coupling computed with one lateral continuation of the neutral pair, while $z$ includes half the difference of the two continuations; the two differ by $0.5\%$ at $\chi=0.3$ and by less than $10^{-4}$ of $z$ from $\chi=0.95$ on. The function $Z$ is meromorphic, with poles at the $(2,2,n)$ frequencies $\omega_n$ and residues $R_n$. Table~\ref{tab:pole} gives the split $Z(\Omega)=R_1/\Delta+Z_{\rm reg}$. The pole term $R_1/\Delta$ is 4.6 to 5.0 times $|Z(\Omega)|$ from $\chi=0.3$ to $0.9$ and rises to 11.7 times at $0.9875$; at $0.9925$ and $0.995$ it is 9.0 and 6.4 times, as the cancellation weakens while $z$ grows. Most of the cancellation comes from the fundamental pole. At $\chi=0.99$ the terms $R_n/(\Omega-\omega_n)$ are $30.51-11.80i$ for $n=0$ and $-26.57+15.52i$ for $n=1$, against $Z(\Omega)=2.590+1.101i$. The residues obey
\begin{equation*}
R_1/R_0=\rho\,\Delta/\kappa,\qquad \kappa=\epsilon/[2(1+\epsilon)],
\end{equation*}
with $\rho$ in the last column of Table~\ref{tab:pole}: the first-overtone residue is of order $\Delta$.

\begin{smtable}[\textwidth]
\caption{Numerical errors in the Kerr coupling $z$ of Table~\ref{tab:kerrz} at the nonzero spins other than $\chi=0.692085$, as distances in the complex plane. Levels: radial resolutions of the neutral metric, from $\chi=0.95$ on at 24 polar points, except the middle level at $\chi=0.9925$ and $0.995$, at 30. The radial column compares the two finest resolutions, except at $\chi=0.95$ (104 and 136 points) and at $\chi=0.8$ and $0.9$ (remaining error extrapolated from three). The source column compares horizon extrapolations, at $\chi=0.99$ using degree 12 with lower cutoffs 0.045 and 0.06. Further columns give the changes under the variations described in the text (polar points 30 for 24 or 24 for 18; $\ell_{\max}$ 8 or 12, at $0.985$ on 144 radial points; finer $m=4$ metric; contour angle; inner edge). At $0.995$ the edge entry is the residual of an unconverged sequence, used as a bound. The last column gives empirical error estimates at least as large as the quadrature sums of the displayed changes, both to one significant figure.}
\label{tab:kerracc}
\footnotesize
\begin{ruledtabular}
\begin{tabular}{lccccccccc}
$\chi$ & Levels & Resolution & Source & Polar & $\ell_{\max}$ & $m=4$ & Contour & Edge & Error\\ \hline
$0.1$ & 2 & $2.7\times10^{-5}$ & $<2\times10^{-6}$ & --- & --- & --- & --- & --- & $1\times10^{-4}$\\
$0.2$ & 2 & $4.8\times10^{-5}$ & $<2\times10^{-6}$ & --- & --- & --- & --- & --- & $1\times10^{-4}$\\
$0.3$ & 2 & $1.0\times10^{-4}$ & $4\times10^{-7}$ & --- & --- & --- & --- & --- & $1\times10^{-4}$\\
$0.4$ & 2 & $1.2\times10^{-4}$ & $<2\times10^{-6}$ & --- & --- & --- & --- & --- & $2\times10^{-4}$\\
$0.5$ & 2 & $1.8\times10^{-4}$ & $2\times10^{-6}$ & --- & --- & --- & --- & --- & $2\times10^{-4}$\\
$0.6$ & 2 & $2.8\times10^{-4}$ & $4\times10^{-6}$ & --- & --- & --- & --- & --- & $3\times10^{-4}$\\
$0.75$ & 2 & $2.0\times10^{-4}$ & $4\times10^{-6}$ & --- & --- & --- & --- & --- & $3\times10^{-4}$\\
$0.8$ & 3 & $7\times10^{-5}$ & $4.3\times10^{-5}$ & --- & --- & --- & $6\times10^{-6}$ & --- & $1.3\times10^{-4}$\\
$0.825$ & 2 & $2.2\times10^{-5}$ & $6\times10^{-6}$ & --- & --- & --- & --- & --- & $1\times10^{-4}$\\
$0.85$ & 3 & $6.5\times10^{-5}$ & $8\times10^{-6}$ & $5\times10^{-7}$ & --- & $1.1\times10^{-5}$ & --- & --- & $1\times10^{-4}$\\
$0.875$ & 2 & $1.9\times10^{-4}$ & $1.1\times10^{-4}$ & $1.9\times10^{-6}$ & --- & $1.6\times10^{-5}$ & --- & --- & $2\times10^{-4}$\\
$0.9$ & 3 & $6\times10^{-5}$ & $1.8\times10^{-4}$ & --- & --- & --- & --- & --- & $2.5\times10^{-4}$\\
$0.925$ & 2 & $4.4\times10^{-5}$ & $1.9\times10^{-4}$ & --- & --- & --- & --- & --- & $3\times10^{-4}$\\
$0.95$ & 3 & $1.3\times10^{-4}$ & $5.6\times10^{-4}$ & --- & $2\times10^{-4}$ & --- & --- & --- & $7\times10^{-4}$\\
$0.96$ & 2 & $1.0\times10^{-4}$ & $1.3\times10^{-3}$ & --- & --- & --- & --- & --- & $1.3\times10^{-3}$\\
$0.97$ & 3 & $6.5\times10^{-4}$ & $1.5\times10^{-3}$ & --- & --- & $2.2\times10^{-4}$ & --- & --- & $2\times10^{-3}$\\
$0.98$ & 3 & $9.1\times10^{-4}$ & $4.4\times10^{-3}$ & --- & $1.1\times10^{-3}$ & $1.8\times10^{-3}$ & --- & --- & $7\times10^{-3}$\\
$0.985$ & 3 & $1.8\times10^{-4}$ & $1.1\times10^{-3}$ & $8.8\times10^{-5}$ & $5.2\times10^{-4}$ & $7\times10^{-4}$ & --- & --- & $2\times10^{-3}$\\
$0.9875$ & 2 & $5.0\times10^{-4}$ & $4\times10^{-3}$ & --- & --- & --- & --- & --- & $4\times10^{-3}$\\
$0.99$ & 3 & $5.2\times10^{-4}$ & $6\times10^{-4}$ & $4\times10^{-5}$ & $9.3\times10^{-4}$ & $5.6\times10^{-4}$ & $7\times10^{-4}$ & $1.3\times10^{-3}$ & $4\times10^{-3}$\\
$0.9925$ & 3 & $4.9\times10^{-4}$ & $2\times10^{-2}$ & ${}\le1.3\times10^{-3}$ & --- & $2.5\times10^{-3}$ & $7\times10^{-3}$ & --- & $2.5\times10^{-2}$\\
$0.995$ & 3 & $4.0\times10^{-3}$ & $5\times10^{-2}$ & $1.4\times10^{-3}$ & --- & $1.2\times10^{-2}$ & $6\times10^{-3}$ & $4.2\times10^{-2}$ & $7\times10^{-2}$\\
\end{tabular}
\end{ruledtabular}
\end{smtable}

\begin{smtable}[0.8\textwidth]
\caption{Split of $Z(\Omega)$ with the source held fixed as in Eq.~\eqref{s:Zomega}: first-overtone pole term, remainder $Z_{\rm reg}=Z(\Omega)-R_1/\Delta$, ratio of the pole term to $|Z(\Omega)|$, and $\rho=(R_1/R_0)(\kappa/\Delta)$.}
\label{tab:pole}
\begin{ruledtabular}
\begin{tabular}{lcccc}
$\chi$ & $R_1/\Delta$ & $Z_{\rm reg}$ & $|R_1/\Delta|/|Z(\Omega)|$ & $\rho$\\ \hline
$0.3$ & $\phantom{-0}0.764-0.695i$ & $\phantom{0}{-}0.556+0.724i$ & 4.9 & $4.56\,e^{-85.5^\circ i}$\\
$0.5$ & $\phantom{-0}0.774-1.081i$ & $\phantom{0}{-}0.491+1.129i$ & 4.6 & $3.58\,e^{-85.3^\circ i}$\\
$0.692085$ & $\phantom{-0}0.464-1.804i$ & $\phantom{0}{-}0.066+1.895i$ & 4.6 & $2.51\,e^{-87.2^\circ i}$\\
$0.8$ & $\phantom{0}{-}0.294-2.510i$ & $\phantom{-0}0.814+2.653i$ & 4.7 & $1.90\,e^{-90.3^\circ i}$\\
$0.825$ & $\phantom{0}{-}0.644-2.710i$ & $\phantom{-0}1.208+2.874i$ & 4.7 & $1.76\,e^{-91.3^\circ i}$\\
$0.85$ & $\phantom{0}{-}1.123-2.915i$ & $\phantom{-0}1.744+3.106i$ & 4.8 & $1.62\,e^{-92.5^\circ i}$\\
$0.875$ & $\phantom{0}{-}1.800-3.103i$ & $\phantom{-0}2.496+3.335i$ & 4.9 & $1.49\,e^{-93.9^\circ i}$\\
$0.9$ & $\phantom{0}{-}2.807-3.224i$ & $\phantom{-0}3.603+3.519i$ & 5.0 & $1.36\,e^{-95.6^\circ i}$\\
$0.95$ & $\phantom{0}{-}7.379-2.329i$ & $\phantom{-0}8.492+2.939i$ & 6.1 & $1.14\,e^{-100.1^\circ i}$\\
$0.97$ & $-12.372+0.245i$ & $\phantom{-}13.621+0.648i$ & 8.1 & $1.09\,e^{-101.0^\circ i}$\\
$0.98$ & $-17.271+3.964i$ & $\phantom{-}18.640-2.939i$ & 10.4 & $1.06\,e^{-100.2^\circ i}$\\
$0.985$ & $-21.081+7.804i$ & $\phantom{-}22.706-6.752i$ & 11.6 & $1.03\,e^{-99.5^\circ i}$\\
$0.9875$ & $-23.557+10.893i$ & $\phantom{-}25.500-9.832i$ & 11.7 & $1.01\,e^{-99.2^\circ i}$\\
$0.99$ & $-26.567+15.521i$ & $\phantom{-}29.157-14.421i$ & 10.9 & $0.989\,e^{-99.2^\circ i}$\\
$0.9925$ & $-30.263+23.195i$ & $\phantom{-}34.280-21.903i$ & 9.0 & $0.957\,e^{-99.8^\circ i}$\\
$0.995$ & $-34.672+38.400i$ & $\phantom{-}42.387-36.199i$ & 6.4 & $0.922\,e^{-101.9^\circ i}$\\
\end{tabular}
\end{ruledtabular}
\end{smtable}

The split depends on how the source is continued off $\Omega$. Holding $T_\ell$ itself fixed instead of $T_\ell/(\Phi P_\Omega)$ changes $R_1$ by a factor between 1.0 and 2.1 in modulus for $\chi\ge0.8$. At $\chi=0.99$ the contributions to $R_1$ from $|r-r_+|<\epsilon$, from $\epsilon$ to 1 and from 1 to $1/\epsilon$ are 595, 599 and 263 times $|R_1|$ and cancel, so a change of order $\Delta$ in the continuation moves $R_1$ by its own size. Only $z$ itself is unambiguous.

\section{Overtone fits and the resonant drive}\label{sec:obs}

\paragraph{Calibration.}
In the nonprecessing simulation SXS:BBH:0305~\cite{Boyle:2019kee} the remnant mass is $M_f=0.9520M_{\rm i}$, with $M_{\rm i}$ the initial binary mass, and the remnant spin $\chi_f=0.692085$ is similar to those inferred for GW150914 and GW250114~\cite{LIGOScientific:2025obp,LIGOScientific:2025rlw}. At $3M_{\rm i}$ after the peak we take the amplitudes from the joint fit of the first version of Ref.~\cite{Khera:2026cub} (arXiv:2610.20547v1, its Fig.~10), which we call the first fit: $|A_0|$ for the fundamental and, with the coupling used in that fit, a split overtone amplitude whose modulus and phase relative to $A_0$ are listed in Table~\ref{tab:calib}. The sum of its overtone and cubic tones, in the phase convention of that fit, is the dressed amplitude $B_{\rm d}$, which the data fix.

Reference~\cite{Khera:2026cub} uses the complete coupling in the revised fit. The relative change in the complex first-overtone amplitude between the linear and joint fits with $N=4$ overtones at $3M_{\rm i}$ is $9.0\%$, against $5.3\%$ in the first fit, a ratio of 1.70 for a ratio of 1.68 between the moduli of the two couplings.

We reconstructed the complex amplitudes of both fits at $3M_{\rm i}$, in the phase frame of the fit, from Figs.~9 and 10 of the two versions of Ref.~\cite{Khera:2026cub}, reading the moduli and fitting the phases. The split overtone amplitude is $-1.3843-1.5466i$ with a cubic tone of modulus $0.1211$ in the first fit, and $-1.4581-1.5379i$ with $0.2037$ in the current one. As the cubic tone grows by a factor of 1.68, the split overtone changes by $3.6\%$ in complex amplitude and by $2.1\%$ in modulus. Their sum $B_{\rm d}$ changes by $0.66\%$, from $-1.2642-1.5306i$ to $-1.2550-1.5211i$.

Two effects enter the projection onto the first overtone. The three other products with revised couplings leak into the fit, and the cubic tone differs from the overtone in real frequency. The current split amplitude has modulus $2.119$, $0.6\%$ below the value $|B|=2.133$ that Table~\ref{tab:calib} obtains from the first fit with the complete coupling. Table~\ref{tab:calib} and the tables derived from it retain the amplitudes of the first fit.

With the coupling of Sec.~\ref{sec:kerr3}, $z=0.3983+0.0900i$, the cubic tone is
\begin{equation*}
C=z|A_0|^2A_0,
\end{equation*}
a fraction $|z||A_0|^2$ of the fundamental and $|C/B_{\rm d}|$ of the dressed overtone; the split amplitude is then
\begin{equation*}
B=B_{\rm d}-C .
\end{equation*}
At this spin the pair of Eq.~\eqref{s:pair} has the drive $K=-i\Delta C$, and $iK/B_{\rm d}$ is $-0.19\%$ in frequency and $-0.29\%$ in damping rate, relative to $\omega_{221}$.

\begin{smtable}[0.92\textwidth]
\caption{Amplitudes, detuning and drive for SXS:BBH:0305 at $3M_{\rm i}$ after the peak. The first three entries of the left column are from the first fit (see text), the split overtone amplitude being the one obtained there; $B_{\rm d}$ is fixed by the data; all other entries use the coupling of Sec.~\ref{sec:kerr3}.}
\label{tab:calib}
\begin{ruledtabular}
\begin{tabular}{ll@{\hspace{2em}}ll}
Quantity & Value & Quantity & Value\\ \hline
$|A_0|$ & $0.7934$ & $C/B$ & $-0.0713+0.0638i$\\
Split overtone amplitude, modulus and phase & $2.076$, $-2.1609$ & $|C/B|$ & $0.096$\\
$B_{\rm d}$ & $-1.26418-1.53060i$ & $\Delta$ & $0.011677+0.001911i$\\
$|z||A_0|^2$ & $0.257$ & $d$ & $0.04826$\\
$|C/B_{\rm d}|$ & $0.103$ & $K=-i\Delta C$ & $0.000584-0.002342i$\\
$|B|$ & $2.133$ & $iK/B_{\rm d}$ & $-0.000978+0.000722i$\\
\end{tabular}
\end{ruledtabular}
\end{smtable}

\paragraph{What fits measure.}
The cubic tone decays at $3\gamma_{220}$, within $|\IM\Delta|$ of $\gamma_{221}$ (Table~\ref{tab:imdelta}). At the four lower spins in the table it decays slightly more slowly than the overtone, while at $\chi=0.999$ the table gives a negative $\IM\Delta$.

\begin{smtable}[0.62\textwidth]
\caption{Imaginary part of the detuning of $I_0^2\bar I_0$ from $I_1$ for $(2,2)$.}
\label{tab:imdelta}
\begin{ruledtabular}
\begin{tabular}{lccccc}
$\chi$ & $0$ & $0.7$ & $0.9$ & $0.99$ & $0.999$\\ \hline
$\IM\Delta$ & $0.007028$ & $0.001860$ & $0.000644$ & $4.11\times10^{-6}$ & $-1.247\times10^{-7}$\\
\end{tabular}
\end{ruledtabular}
\end{smtable}

A later start time does not remove it. A linear fit returns the dressed amplitude $B_{\rm d}=B+C$, up to a fraction of order $d$ of the cubic tone (Sec.~\ref{sec:pair}), not $B$. For a third-order response that starts from zero, the pole part of the field is $K(u-v)/D$, so $B_{\rm d}$ is the amplitude of linear theory up to nonresonant corrections, and the resonance adds only the secular term $K\tau u$, $|K|/(\gamma_{221}|B_{\rm d}|)=0.5\%$ of the overtone per damping time. The split amplitude $B$ is what a fit returns when the cubic tone is added as a separate term with its theoretical coupling, as in Ref.~\cite{Khera:2026cub}; it differs from $B_{\rm d}$ by a tenth. Neither choice biases a comparison of data and numerical relativity analyzed in the same way.

\paragraph{The drive in isolation.}
For a noise-weighted inner product, fit columns $X$ and an omitted signal $h_{\rm om}$, the bias of the fitted parameters is
\begin{equation*}
\delta\beta=G^{-1}X^\dagger Wh_{\rm om},\qquad G=X^\dagger WX .
\end{equation*}
We project the outgoing tone $h_{\rm om}=Cv$ onto the complex frequency tangent $-iB\tau u$ while refitting all amplitudes; at first order in $C/B$ and in the detuning the result agrees with the shift $iK/B_{\rm d}$. With $\delta\omega_{\rm proj}$ the frequency component of $\delta\beta$ and $\sigma_\omega$ the Fisher error per quadrature, the shift equals one standard deviation at the ringdown signal-to-noise ratio
\begin{equation*}
\rho_{\rm RD}=(\sigma_\omega\rho_{\rm RD})/|\delta\omega_{\rm proj}|,
\end{equation*}
where $\rho_{\rm RD}$ refers to the full $(2,2)$ waveform in the window $3$--$60M_{\rm i}$ after the peak, with tapers of width $M_{\rm i}$; in the convention of Ref.~\cite{Bhagwat:2021kwv}, which starts $10M$ after the peak of the luminosity, the same signals have signal-to-noise ratios smaller by a factor of 2.4 to 2.6 at $10^6M_\odot$.

We take $M_{f,z}=68M_\odot$ for the ground-based detectors and $10^6M_\odot$ for LISA~\cite{LISA:2017pwj}, and the noise of LIGO~\cite{LIGO:O5c} and Virgo~\cite{LIGO:VirgoO5} in O5, Einstein Telescope (ET-D)~\cite{Hild:2010id}, the 40\,km Cosmic Explorer~\cite{Evans:2021gyd}, and LISA with a four-year Galactic foreground~\cite{Robson:2018ifk}. In Table~\ref{tab:frequency} the thresholds are about $5\times10^2$ when the fundamental and the first overtone are fitted, and close to $10^4$ with five modes, nearly independently of the detector.

\begin{smtable}
\caption{Ringdown signal-to-noise ratio at which the frequency shift of the first overtone caused by the drive equals one standard deviation, for a signal like SXS:BBH:0305 that contains only the fitted modes and the cubic tone. All listed amplitudes and the complex $\omega_{221}$ are free; the other frequencies are fixed.}
\label{tab:frequency}
\begin{ruledtabular}
\begin{tabular}{lrrr}
 Noise & $221$ only & $220+221$ & $220$--$224$\\ \hline
 White & 224 & 447 & 7\,561\\
 O5    & 242 & 486 & 8\,593\\
 ET-D  & 246 & 493 & 8\,735\\
 CE    & 237 & 475 & 8\,342\\
 LISA  & 257 & 516 & 9\,300\\
\end{tabular}
\end{ruledtabular}
\end{smtable}

\paragraph{The drive in a merger ringdown.}
These thresholds assume that the signal contains nothing else. In the Cauchy-characteristic-extracted strain of SXS:BBH:0305~\cite{MaganaZertuche:2021syq,SXS:CCEcatalog}, analyzed without noise in the remnant rest frame with the LISA weighting, the content that a two-mode model does not track moves the fitted $\omega_{221}$ by 46 times the shift caused by the drive when the fit starts $3M_{\rm i}$ after the peak. With four and five modes the ratio falls to 16 and 2.3, while the threshold for the drive rises to $4.7\times10^3$ and $9.3\times10^3$.

A drive fitted as a free coefficient of $(u-v)/D$ is degenerate with the overtones left out of the model. With four overtones the fit returns $-0.0007-0.0153i$ against the predicted $0.0006-0.0023i$, and a waveform built from the measured linear tones alone, with no drive, returns nearly the same number. A relaxing mass and spin add a term of the same form, since a fundamental frequency $\omega_0+\delta\omega_0e^{-2\gamma_0\tau}$ contributes
\begin{equation*}
-iA_0[\delta\omega_0/(2\gamma_0)](u_0-v)
\end{equation*}
with $u_0=e^{-i\omega_0\tau}$~\cite{Sberna:2021eui,May:2024rrg}. Joint fits of the $(2,2)$ and $(3,2)$ harmonics do not separate the drive either, because the estimate depends on the start time and on the number of $(3,2)$ modes, and control frequencies near $\Omega$ lower the residual as much as $\Omega$ itself. We therefore claim no numerical-relativity evidence for the drive in the dominant harmonic; Sec.~\ref{sec:nr} tests the third-order calculation where no overtone hides the product.

\paragraph{Two polarizations.}
The cubic tone has its own angular pattern, $Z_{32}/z=0.1122-0.0700i$ in the spherical $(3,2)$ harmonic against $0.0677-0.0321i$ for the first overtone, so an inclined source observed in both polarizations constrains the drive without relying on $\omega_{221}$. With the full LISA response and a model that contains the $(2,2)$ and $(3,2)$ towers of modes, the drive of a $10^6M_\odot$ remnant equals one standard deviation at $\rho_{\rm RD}=1.2\times10^4$, $7.5\times10^3$ and $6.1\times10^3$ for inclinations of $60^\circ$, $70^\circ$ and $80^\circ$, and only above $10^5$ for face-on or edge-on sources; Einstein Telescope gives the same numbers within $10\%$.

Applied event by event to the population catalogs of Sec.~\ref{sec:lisa}, with the cubic tone scaled by the square of the symmetric mass ratio and thresholds computed for redshifted masses from $10^5$ to $3\times10^7M_\odot$, the drive reaches one standard deviation in at most $0.003$ mergers per year, in the heavy-seed model with delays of Ref.~\cite{Klein:2015hvg} ($0.0014$ to $0.0048$ when all thresholds are multiplied by $1.2$ and $0.85$), and three standard deviations in at most $2\times10^{-4}$ per year. With three instead of four $(3,2)$ modes in the model the thresholds are lower and the corresponding rates are at most $0.017$ and $7\times10^{-4}$ per year.

\paragraph{Observations.}
GW250114 has remnant spin $0.68\pm0.01$ and a two-mode ringdown signal-to-noise ratio of 26 from $6\,t_{M_f}$ after the peak, where it constrains the overtone frequency deviation to $\delta f_{221}=0.1\pm0.3$ at 90\% credibility and leaves the damping rate unconstrained~\cite{LIGOScientific:2025rlw}; its overtone amplitude is measured to 24\% at 50\% credibility~\cite{LIGOScientific:2025obp}. The interval bounds the frequency shift at about one hundred times the predicted $-0.19\%$. One hundred events like SXS:BBH:0305 at $\rho_{\rm RD}=30$ in O5 would give a combined significance of $0.6$ standard deviations for the shift with a two-mode model and $0.03$ with five modes.

\section{Same-sign cubic coupling into \texorpdfstring{$(6,6)$}{(6,6)}}\label{sec:z66}

\paragraph{Definition.}
The product $I_0^3$ has frequency $3\omega_0$ and azimuth $m=6$. Its source is the part of the third-order equation proportional to $A_0^3$,
\begin{equation}
S_3=-G^{[2]}(x_+,h_{++})-\tfrac16G^{[3]}(x_+,x_+,x_+),
\label{s:z66}
\end{equation}
which contains the $m=4$ exchange and the direct vertex and no neutral field, so no continuation enters. The third-order Teukolsky solution at $m=6$ gives the strain coefficients $Z_{66}$ and $Z_{76}$ in the spherical $(6,6)$ and $(7,6)$ harmonics per unit $A_0^3$.

\begin{smtable}
\caption{Coupling of $I_0^3$ into the spherical $(6,6)$ and $(7,6)$ strains. The spins are those of the remnants of the simulations in Sec.~\ref{sec:nr}, of SXS:BBH:0305 ($\chi=0.692085$), and eight further values.}
\label{tab:z66}
\begin{ruledtabular}
\begin{tabular}{lccc}
$\chi$ & $|Z_{66}|$ & $\arg Z_{66}$ & $Z_{76}$\\ \hline
$0$ & $0.040870$ & $-9.20^\circ$ & $0$\\
$0.15$ & $0.040296$ & $-7.90^\circ$ & $0.00084-0.00027i$\\
$0.3$ & $0.039285$ & $-6.56^\circ$ & $0.00177-0.00051i$\\
$0.4716$ & $0.037436$ & $-5.04^\circ$ & $0.00293-0.00072i$\\
$0.5$ & $0.037044$ & $-4.79^\circ$ & $0.00313-0.00075i$\\
$0.6864$ & $0.033676$ & $-3.36^\circ$ & $0.00454-0.00085i$\\
$0.692085$ & $0.033547$ & $-3.32^\circ$ & $0.00459-0.00085i$\\
$0.7464$ & $0.032217$ & $-3.03^\circ$ & $0.00503-0.00085i$\\
$0.8$ & $0.030697$ & $-2.83^\circ$ & $0.00547-0.00084i$\\
$0.8038$ & $0.030580$ & $-2.82^\circ$ & $0.00550-0.00084i$\\
$0.8578$ & $0.028748$ & $-2.79^\circ$ & $0.00597-0.00081i$\\
$0.9$ & $0.027025$ & $-2.94^\circ$ & $0.00635-0.00078i$\\
$0.95$ & $0.024370$ & $-3.46^\circ$ & $0.00682-0.00071i$\\
\end{tabular}
\end{ruledtabular}
\end{smtable}

\paragraph{Values and checks.}
Table~\ref{tab:z66} lists the coupling. At $\chi=0$ the Kerr calculation gives $Z_{66}=0.0403443-0.0065340i$, which agrees with the Schwarzschild calculation above and with Ref.~\cite{Chen:2026wlo} to $5\times10^{-7}$ in relative terms. For $\chi=0.692085$ we vary the settings listed in Table~\ref{tab:z66err} and quote an error of $4\times10^{-7}$. At the other spins the first three variations are of the same size or smaller, and the quoted errors, between $3\times10^{-7}$ and $7\times10^{-7}$, include the same allowance for the choice of ray.

\paragraph{Overtone product.}
For $I_0^2I_1$, with source
\begin{equation*}
-G^{[2]}(x^{(1)}_+,h_{++})-2G^{[2]}(x_+,h^{(01)}_{++})-\tfrac12G^{[3]}(x_+,x_+,x^{(1)}_+)
\end{equation*}
in an obvious notation, Table~\ref{tab:ovprod} gives the coefficient of $A_0^2A_1$ in the $(6,6)$ strain and, divided by three, the multiplicity of the product in the cube of a sum, its ratio to $Z_{66}$, so products with an overtone couple a few percent less than the cube of the fundamental.

\begin{smtable}[0.62\textwidth]
\caption{Change of $Z_{66}$ at $\chi=0.692085$ under numerical variations.}
\label{tab:z66err}
\begin{ruledtabular}
\begin{tabular}{lc}
Variation & Change\\ \hline
Refinement of the third-order radial and angular resolution & $6\times10^{-10}$\\
Two extrapolations of the source to the horizon & $2\times10^{-7}$\\
Three solutions for $h_{++}$ & $2\times10^{-8}$\\
Change of the complex radial ray & $3.4\times10^{-7}$\\
\end{tabular}
\end{ruledtabular}
\end{smtable}

\begin{smtable}[0.62\textwidth]
\caption{Coefficient of $A_0^2A_1$ in the $(6,6)$ strain, and one third of it relative to $Z_{66}$: modulus ratio and phase.}
\label{tab:ovprod}
\begin{ruledtabular}
\begin{tabular}{lccc}
$\chi$ & Coefficient & Modulus ratio & Phase\\ \hline
$0$ & $0.11207-0.02585i$ & $0.938$ & $-3.8^\circ$\\
$0.692085$ & $0.09731-0.00479i$ & $0.968$ & $+0.5^\circ$\\
\end{tabular}
\end{ruledtabular}
\end{smtable}

\paragraph{Second-order couplings.}
The regressions of Sec.~\ref{sec:nr} also use second-order couplings, which we compute with the same parents from the sourced radial Teukolsky equation at second order. Table~\ref{tab:r44} gives the couplings of the $(2,2,n)$ pairs into the spherical $(4,4)$ strain; at $\chi=0$ the first entry is the value quoted above. Table~\ref{tab:r66} gives the couplings into the $(6,6)$ strain at $\chi=0.6864$, each parent having unit strain in its own spherical harmonic. The pairs with overtones, $(2,2,1)\times(4,4,0)$, $(2,2,0)\times(4,4,1)$ and $(2,2,1)\times(4,4,1)$, differ from that of $(2,2,0)\times(4,4,0)$ by $2.2\%$, $1.0\%$ and $2.4\%$ of its value.

\begin{smtable}[0.75\textwidth]
\caption{Second-order couplings used in Sec.~\ref{sec:nr}: coefficients of $A_0^2$, $A_0A_1$ and $A_1^2$ in the spherical $(4,4)$ strain, for parents $(2,2,0)$ and $(2,2,1)$ of unit spherical $(2,2)$ strain; the coefficient of $A_0A_1$ includes both orderings.}
\label{tab:r44}
\begin{ruledtabular}
\begin{tabular}{lccc}
$\chi$ & $A_0^2$ & $A_0A_1$ & $A_1^2$\\ \hline
$0$ & $0.1531{-}0.0104i$ & $0.2918{-}0.0359i$ & $0.1602{-}0.0163i$\\
$0.6864$ & $0.1399{-}0.0028i$ & $0.2727{-}0.0044i$ & $0.1426{+}0.0033i$\\
$0.692085$ & $0.1396{-}0.0027i$ & $0.2722{-}0.0041i$ & $0.1422{+}0.0034i$\\
$0.7464$ & $0.1369{-}0.0024i$ & $0.2676{-}0.0022i$ & $0.1389{+}0.0042i$\\
$0.8038$ & $0.1336{-}0.0021i$ & $0.2618{-}0.0006i$ & $0.1348{+}0.0047i$\\
$0.8578$ & $0.1297{-}0.0021i$ & $0.2551{+}0.0003i$ & $0.1303{+}0.0047i$\\
\end{tabular}
\end{ruledtabular}
\end{smtable}

\begin{smtable}[0.5\textwidth]
\caption{Second-order couplings into the spherical $(6,6)$ strain at $\chi=0.6864$.}
\label{tab:r66}
\begin{ruledtabular}
\begin{tabular}{lc}
Pair & Coupling\\ \hline
$(2,2,0)\times(4,4,0)$ & $\phantom{-}0.5328-0.0051i$\\
$(2,2,0)\times(5,4,0)$ & $-0.0976-0.0270i$\\
$(3,2,0)\times(4,4,0)$ & $-0.0713+0.0519i$\\
\end{tabular}
\end{ruledtabular}
\end{smtable}

\section{Third-order coupling in numerical relativity}\label{sec:nr}

\paragraph{Data.}
We use the public simulations of the SXS collaboration with Cauchy-characteristic extraction~\cite{Boyle:2019kee,SXS:CCEcatalog}, mapped to the rest frame of the remnant, including the supertranslation that removes the late-time memory offset~\cite{MaganaZertuche:2021syq}. Strain harmonics $h_{\ell m}$ are in units of the remnant mass $M_f$, times $t$ are measured from the peak of $|h_{22}|$ in units of the initial mass $M_{\rm i}$, and quasinormal frequencies are those of Kerr with the remnant mass and spin of the simulation. A lower resolution, a second extraction radius and an independent solution for the frame change the results below by at most $0.6\%$, and by $2.2\%$ in SXS:BBH:0305, whose $(6,6)$ harmonic is ten to twenty times noisier than in the other runs.

\paragraph{Regression.}
A harmonic is fitted on $[t_0,70M_{\rm i}]$ by unweighted linear least squares. For the $(6,6)$ harmonic,
\begin{equation}
h_{66}=\sum_{n\le N_6}a_n\,e^{-i\omega_{66n}t}+\sum_{n\le1}b_n\,e^{-i\omega_{76n}t}+a_{\rm c}
+h^{(2)}_{66}+Z_{66}\,T_3 ,
\label{s:reg66}
\end{equation}
with free complex amplitudes $a_n$, $b_n$ and $a_{\rm c}$; the $(7,6,n)$ modes enter through spherical-spheroidal mixing. The second-order content has no free parameter,
\begin{equation}
h^{(2)}_{66}=R_{(220)(440)}\,a\,c+R_{(220)(540)}\,a\,d+R_{(320)(440)}\,b\,c ,
\label{s:h2}
\end{equation}
with the couplings of Sec.~\ref{sec:z66} at the remnant spin and with $a$, $b$, $c$, $d$ the linear parts of the measured $h_{22}$, $h_{32}$, $h_{44}$ and $h_{54}$. Here $b$ and $d$ are the $(3,2,n\le1)$ and $(5,4,n\le1)$ modes fitted in $h_{32}$ and $h_{54}$; $a$ is $h_{22}$ minus the part of $b$ that mixes into the spherical $(2,2)$ harmonic; and $c$ is $h_{44}$ minus its own second-order content, the products $a^2$ and $ab$ with the couplings of Table~\ref{tab:r44} and of the pair $(2,2,0)\times(3,2,0)$, and minus the part of $d$ that mixes into it.

At $\chi_f=0.686$, where they have been computed, the couplings of the pairs with overtones replace that of the fundamental pair in $ac$. In the three opposite-spin runs and SXS:BBH:0305 we also include $R_{(330)(330)}h_{33}^2$. A direct second-order Kerr calculation in the same strain convention gives
\begin{align*}
 R_{(330)(330)}(0.6864)&=0.26882-0.01892i,\\
 R_{(330)(330)}(0.692085)&=0.26891-0.01871i .
\end{align*}
We use the first value for the three opposite-spin runs and the second for 0305. The identical pair carries one copy of the quadratic vertex, compared with two for distinct parents~\cite{Bucciotti:2024zyp}. The cubic template is
\begin{equation}
T_3=a^3+3\epsilon_{001}A_0^2A_1\,e^{-i(2\omega_{220}+\omega_{221})t} ,
\label{s:t3}
\end{equation}
with
\begin{equation*}
\epsilon_{001}=Z_{66}^{(001)}/(3Z_{66})-1,
\end{equation*}
which gives the product of two fundamentals and one overtone its own coupling $Z_{66}^{(001)}$; $A_0$ and $A_1$ are the amplitudes fitted in $h_{22}$, and $\epsilon_{001}$ lies between $-0.032+0.008i$ at $\chi_f=0.686$ and $-0.021+0.025i$ at $0.858$. At $\chi_f=0.686$ the product $(2,2,0)^2(3,2,0)$, with coupling $-0.0312-0.0024i$, is subtracted from the data, which moves the estimate by $0.1\%$. The coefficient $Z_{66}$ of $T_3$ is then the only nonlinear amplitude in the fit.

We divide each complex coefficient by its Kerr value and take the medians of the real and imaginary parts over 21 fits, with $N_6=3,4,5$ and seven start times in steps of $2M_{\rm i}$. For the equal-mass runs the first start is $8M_{\rm i}$ at $\chi_f\le0.75$. The longer-lived overtones at $\chi_f=0.80$ and $0.86$ call for starts of $10M_{\rm i}$ and $12M_{\rm i}$, respectively. In SXS:BBH:0305 the first start is $6M_{\rm i}$. The uncertainty quoted in the table combines in quadrature half the central $68\%$ range of the 21 values, the larger change under the two numerical variants above, and the change when the $(7,6,2)$ mode is added. This definition was fixed on the four runs with $\chi_f=0.686$ and then applied once to the others. At the three higher spins we infer $\epsilon_{001}$ from the analogous second-order couplings. The inferred values differ from the direct calculation by less than $0.002$.

\paragraph{Second-order controls.}
The same method applied to $h_{44}$, with linear modes $(4,4,n\le5)$ and $(5,4,n\le2)$ and the theory products $(2,2,n)\times(3,2,n')$ subtracted, returns the coefficient of $h_{22}^2$ as $0.998\pm0.006$ of the Kerr coupling in SXS:BBH\_ExtCCE:0001, for start times from $8$ to $24M_{\rm i}$, and $1.001\pm0.001$ in 0004, for start times from $12M_{\rm i}$. For the coupling of $(2,2,0)\times(4,4,0)$ into $(6,6)$ the simulations gave $0.538\pm0.010$ at a phase of $-1.5^\circ\pm2^\circ$ before the theory value, $0.5328$ at $-0.55^\circ$, had been computed.

\begin{smtable}
\caption{Coefficient of $h_{22}^3$ in $h_{66}$ from numerical relativity, compared with the third-order Kerr coupling $Z_{66}$ of Table~\ref{tab:z66} at the remnant spin $\chi_f$. The first four simulations have equal masses and equal spins $\chi_{1,2}$ along the orbital angular momentum; the next three have equal masses and opposite spins; SXS:BBH:0305 has mass ratio 1.22. The last column gives the phase of the ratio.}
\label{tab:nr}
\begin{ruledtabular}
\begin{tabular}{llccc}
Simulation & $\chi_{1},\chi_{2}$ & $\chi_f$ & Ratio to $|Z_{66}|$ & Phase\\ \hline
ExtCCE:0001 & $0,\,0$ & 0.6864 & $0.990\pm0.019$ & $+1.9^\circ$\\
ExtCCE:0002 & $0.2,\,0.2$ & 0.7464 & $0.987\pm0.017$ & $+2.3^\circ$\\
ExtCCE:0003 & $0.4,\,0.4$ & 0.8038 & $0.999\pm0.019$ & $+2.1^\circ$\\
ExtCCE:0004 & $0.6,\,0.6$ & 0.8578 & $1.013\pm0.023$ & $+1.7^\circ$\\ \hline
ExtCCE:0005 & $0.2,\,-0.2$ & 0.6863 & $0.990\pm0.021$ & $+2.2^\circ$\\
ExtCCE:0006 & $0.4,\,-0.4$ & 0.6859 & $0.988\pm0.030$ & $+2.7^\circ$\\
ExtCCE:0007 & $0.6,\,-0.6$ & 0.6852 & $0.978\pm0.045$ & $+3.6^\circ$\\
BBH:0305 & $0.33,\,-0.44$ & 0.6921 & $1.023\pm0.078$ & $+2.7^\circ$\\
\end{tabular}
\end{ruledtabular}
\end{smtable}

\paragraph{Result.}
Table~\ref{tab:nr} lists the eight simulations. In the four equal-spin runs the ratio of the coefficient to the third-order Kerr coupling has a mean of $0.997$ and a scatter of $1.2\%$, and its phase exceeds that of the coupling by $1.7^\circ$ to $2.3^\circ$, with a central $68\%$ spread of order $\pm1^\circ$ to $\pm2^\circ$ in each run. The measured modulus falls by $12.6\%$ from the lowest to the highest spin, compared with $14.6\%$ in Kerr. Even the largest fitted value at the high-spin endpoint lies below the smallest at the low-spin endpoint. The ordering persists at lower resolution and at a second extraction radius. In the three opposite-spin runs the phase excess grows with the spin difference. These systems also excite modes with odd $m$, which vanish by symmetry in the four equal-spin runs.

SXS:BBH:2420 is an independent evolution of the SXS:BBH\_ExtCCE:0002 binary (19.8 orbits against 19.0) with public Cauchy-characteristic strain~\cite{Giesler:2024hcr,Giesler:2025data}. That strain carries the opposite overall sign in our convention and lacks the energy-flux term; we restore both, and the same estimator then gives a ratio of 0.988 and a phase of $+2.6^\circ$, against 0.987 and $+2.3^\circ$ in Table~\ref{tab:nr}. The public strain of SXS:BBH:2423 from the same source, with remnant spin 0.92, fails both second-order controls and is not used.

\begin{smfigure}[\textwidth]
\centering
\includegraphics[width=0.98\textwidth]{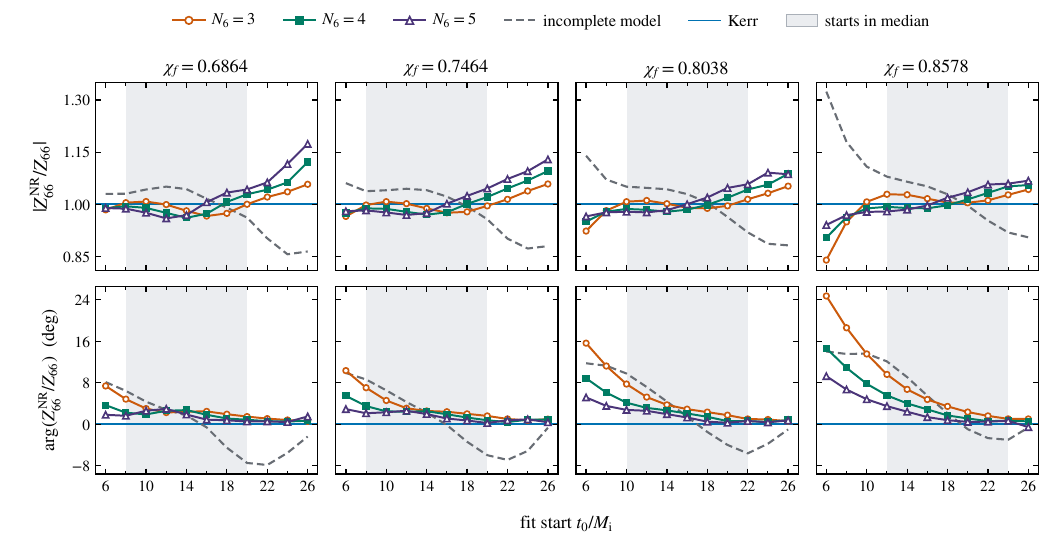}
\caption{Modulus ratio and phase offset of the fitted cubic coefficient relative to Kerr, against the fit start $t_0$. In each column both rows use the same fits of Eq.~\eqref{s:reg66} with $N_6=3$, 4 and 5 overtones of $(6,6)$. Shading marks the starts used for the medians. The dashed curves omit $(7,6,1)$ and allow a free quadratic coupling.}
\label{fig:scan}
\end{smfigure}

\paragraph{Start times.}
All 84 nominal strain fits in the four equal-spin runs have positive phase offsets (Fig.~\ref{fig:scan}). Using the first three start times at each overtone depth gives leads of $2.6^\circ$ to $4.0^\circ$, against $0.7^\circ$ to $1.3^\circ$ for the last three. Of the 132 fits shown for this model only one has a negative offset, in 0004 at $t_0=26M_{\rm i}$ with $N_6=5$. Its modulus exceeds Kerr by $6.8\%$.

Fits to the native $(6,6)$ curvature, described below, give $2.1^\circ$ to $2.4^\circ$ over the full set of starts. With a free $(7,6,2)$ mode the central $68\%$ range of strain fits in each run includes zero. The windows share most of their samples, so these ranges measure sensitivity to the choice of fit.

\paragraph{Extraction and phase.}
Figure~\ref{fig:ccecontrols} compares the same three measurements at two worldtubes in each of the four equal-spin evolutions. For the shorter records at the outermost worldtubes we fix the remnant frame at $110M_{\rm i}$ after the peak and repeat the nominal extraction with that choice. Changing the frame time alone moves the complex cubic ratios by less than $0.05\%$. The medians at the two radii differ by less than $0.1\%$ of the Kerr modulus. Both extractions and the independent evolution retain the positive offset. Varying the fit window changes the phase more than varying the spin in Kerr across this range.

Equatorial reflection tests for a common phase rotation of the stored strain. Write $x=h_{\ell m}$ and $w=(-1)^\ell\bar h_{\ell,-m}$ and conjugate the first argument of the inner product. For $(2,2)$, $(4,4)$ and $(6,6)$ the inferred rotation $\tfrac12\arg\langle w,x\rangle$ on $8$ to $40M_{\rm i}$ is below $3\times10^{-6}$ degrees in absolute value modulo $180^\circ$. The remaining sign cancels between $h_{66}$ and $h_{22}^3$. The quadratic controls also test the sign convention used in the subtractions.

We fit $h_{44}$ and $h_{66}$ together on the same 21 windows. Let $r$ multiply the quadratic prediction $T$ in $h_{44}$. This changes the linear parent $c$ to $c-(r-1)T$, hence the quadratic prediction $B$ in $h_{66}$ to $B-(r-1)D$, where $D$ passes $T$ through the same linear operations as $c$. With $C$ the predicted cubic strain and $P_4,P_6$ projecting out the fitted linear modes and the constant in $(6,6)$, we minimize
\begin{equation*}
 \|P_4(h_{44}-rT)\|^2+
 \|P_6[h_{66}-q\{B-(r-1)D\}-z_c C]\|^2
\end{equation*}
over three complex multipliers $r,q,z_c$. Under $h_{\ell m}\mapsto u v^m h_{\ell m}$ with $|u|=|v|=1$, the multipliers become $r/u,q/u,z_c/u^2$. The phase of $z_c/(rq)$ is therefore independent of both polarization and azimuth. Its medians range from $1.2^\circ$ to $2.2^\circ$, with zero inside each central $68\%$ range. The common lead in the fixed-quadratic fit depends on the waveform model.

\begin{smfigure}[\textwidth]
\centering
\includegraphics[width=0.98\textwidth]{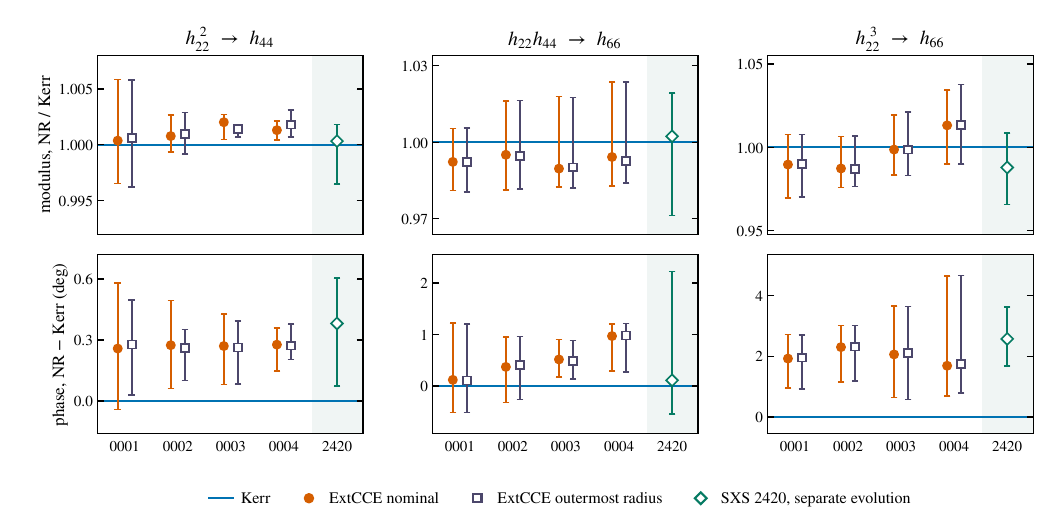}
\caption{Modulus ratio and phase difference between numerical relativity (NR) and Kerr. The left column shows the quadratic control in $h_{44}$ over seven starts from $12$ to $24M_{\rm i}$, the middle column the quadratic control in $h_{66}$ with the cubic coefficient free, and the right column the cubic coefficient with quadratic couplings fixed. The last two columns use the same 21 fits as Eq.~\eqref{s:reg66}. Bars span the central $68\%$ of the fits. Circles and squares use the nominal and outermost worldtubes of the same simulations. Diamonds show SXS:BBH:2420, an independent evolution of the 0002 configuration.}
\label{fig:ccecontrols}
\end{smfigure}

\paragraph{A quadratic contribution from the eighth harmonic.}
The product of $(8,8,0)$ with the mirror of $(2,2,0)$ radiates into $(6,6)$. We add the predicted contribution
\begin{equation*}
 Q_{880\,\overline{220}} C_{880}\bar A_0
 e^{-i(\omega_{880}-\bar\omega_{220})t}
\end{equation*}
to Eq.~\eqref{s:h2}. We compute $Q_{880\,\overline{220}}$ from the second-order Kerr equation and extract $C_{880}$ from $h_{88}$. The $(440)^2$ and $(220)(660)$ products enter the parent fit with their Kerr couplings fixed. We extract the linear $(6,6,0)$ parent from the same simulation after projecting out the nonlinear templates with free amplitudes. We average the complex amplitudes $C_{880}$ fitted from $20$, $24$ and $28M_{\rm i}$ to a common end at $70M_{\rm i}$.

In the four equal-spin runs the phase leads fall to $0.34^\circ$--$1.00^\circ$ and each central $68\%$ interval includes zero. With the cubic coefficient refitted in both models, adding the product reduces the residual in 31 of the 36 fits at the last three start times. Over all starts in each simulation, the added term increases the square root of the summed residual power by $8\%$--$11\%$. The amplitude of the first overtone in $h_{88}$ is itself sensitive to the start time. We retain the estimates in Table~\ref{tab:nr} and use the additional product to gauge their model dependence.

\paragraph{Fixed coupling.}
With $Z_{66}$ also fixed, no nonlinear amplitude is free. In 0001, where $|h_{66}|\simeq2\times10^{-3}$, Table~\ref{tab:resid} gives the root-mean-square residual without a cubic term, with the Schwarzschild coupling and with the Kerr coupling, against that when $Z_{66}$ is free. The Kerr coupling leaves 15 to 27 times less residual than no cubic term and 4 to 7 times less than the Schwarzschild coupling.

\begin{smtable}[0.62\textwidth]
\caption{Root-mean-square residual of the $(6,6)$ fit, in units of $10^{-6}$, against the start time $t_0$, for the simulation SXS:BBH\_ExtCCE:0001.}
\label{tab:resid}
\begin{ruledtabular}
\begin{tabular}{lcccc}
$t_0/M_{\rm i}$ & No cubic term & Schwarzschild $Z_{66}$ & Kerr $Z_{66}$ & Free $Z_{66}$\\ \hline
$6$ & $20$ & $5.9$ & $1.4$ & $0.32$\\
$8$ & $8.6$ & $2.3$ & $0.35$ & $0.07$\\
$10$ & $3.7$ & $1.0$ & $0.14$ & $0.05$\\
$12$ & $1.8$ & $0.5$ & $0.10$ & $0.03$\\
\end{tabular}
\end{ruledtabular}
\end{smtable}

\paragraph{Role of the linear model.}
Leaving the quadratic coupling of $h_{22}h_{44}$ free and omitting $(7,6,1)$ makes the fitted coefficient oscillate with start time (Fig.~\ref{fig:scan}). In 0001 the modulus ranges from $0.86$ to $1.05$ times the Kerr prediction for starts from $6$ to $26M_{\rm i}$. Selecting a stationary window picks the first crest, giving $1.03$ to $1.07$ across the eight simulations. Injections of a known coefficient into synthetic data built on the measured harmonics reproduce this excess, with a median of $+5.6\%$ in 0001 and $+3.1\%$ in 0004.

With the $(7,6,1)$ mode and the fixed quadratic couplings the spread over start times falls from $5.4\%$ to $1.9\%$ in modulus and from $2.6^\circ$ to $0.9^\circ$ in phase; both ingredients are needed, and moving the frequency of the added mode by $\pm0.1$ to $\pm0.2$ raises the spread to between $2.4\%$ and $4.9\%$.

\paragraph{Further overtone products.}
In $T_3$ the products of three $(2,2,n)$ modes with two overtones, or with the second overtone, carry the coupling of the fundamental. Table~\ref{tab:further} gives their own couplings at $\chi=0.6864$ and their relative differences from $3Z_{66}$. Adding these two corrections to $T_3$, with the same relative deviations at every spin, moves the four equal-spin ratios of Table~\ref{tab:nr} to the values of Table~\ref{tab:furtherratio}, with phase differences between $1.9^\circ$ and $2.6^\circ$ and half-ranges of $2.1\%$ to $2.8\%$.

\begin{smtable}[0.6\textwidth]
\caption{Couplings at $\chi=0.6864$ of two products of three $(2,2,n)$ modes, and their relative differences from $3Z_{66}$.}
\label{tab:further}
\begin{ruledtabular}
\begin{tabular}{lcc}
Product & Coupling & Relative difference\\ \hline
$(2,2,0)(2,2,1)^2$ & $0.0994-0.0024i$ & $-0.016+0.034i$\\
$(2,2,0)^2(2,2,2)$ & $0.0878-0.0092i$ & $-0.127-0.040i$\\
\end{tabular}
\end{ruledtabular}
\end{smtable}

\begin{smtable}[0.6\textwidth]
\caption{Ratio of the coefficient of $h_{22}^3$ to $|Z_{66}|$ in the four equal-spin simulations with both corrections of Table~\ref{tab:further} added to $T_3$.}
\label{tab:furtherratio}
\begin{ruledtabular}
\begin{tabular}{lcccc}
Simulation & ExtCCE:0001 & ExtCCE:0002 & ExtCCE:0003 & ExtCCE:0004\\ \hline
Ratio & $0.997$ & $0.997$ & $1.000$ & $1.016$\\
\end{tabular}
\end{ruledtabular}
\end{smtable}

We do not adopt them in the quoted estimate, because the second correction rests on the amplitude of the second overtone of $h_{22}$, which changes by $40\%$ with the start of the fit of $h_{22}$, and the couplings are known at one spin only.

Products with three overtone units have no computed coupling. If that of $(2,2,0)(2,2,1)(2,2,2)$ deviated as much as that of the second overtone, the ratios would move by $1.2\%$ to $1.7\%$ at $\chi_f\le0.75$ and by $0.6\%$ at the higher spins. None of these terms removes the phase excess of about $2^\circ$ common to the four runs.

A fifth-order product $I_0^4\bar I_0$ in the $(6,6)$ harmonic differs in frequency from the product $I_0^2I_1$ of the template by exactly $\Delta$ and cannot be told apart from it; what bounds such terms is the stability of the coefficient over the start times, between which $|A_0|^2$ falls eightfold, from $0.27$ to $0.035$.

\paragraph{On the ladder.}
Fitting $h_{22}$ to quasinormal modes and $|h_{22}|^2h_{22}$ gives an unstable coefficient. Its modulus ranges from $0.2$ to $8$ and its phase over $70^\circ$ as the number of overtones and the start time change, against $|z|=0.41$. The free overtones absorb the resonant product.

\paragraph{Inspiral.}
During the inspiral the harmonics also satisfy $h_{66}\propto h_{22}^3$, with a constant fixed by the post-Newtonian hierarchy of multipoles. At $30M_{\rm i}$ before the peak the ratio $h_{66}/h_{22}^3$ of 0001 is $0.022$ at a phase of $+30^\circ$ ($0.020$ at leading post-Newtonian order), against $0.0333$ at $-1^\circ$ for the ringdown coefficient, which is therefore not the continuation of the inspiral relation.

\paragraph{Range of remnant spins.}
The eight simulations in Table~\ref{tab:nr} cover remnant spins from $0.69$ to $0.86$. The SXS catalog~\cite{Scheel:2025jct} also provides waveforms extrapolated from finite radius for equal-mass, equal-spin binaries outside this range. In a comparison for the same binary the extrapolated and characteristic waveforms differ by $1.1\%$ in $h_{44}$ and $1.8\%$ in $h_{66}$, a thousand times the difference between two extraction radii, and the regression then returns the second-order control only to within $1.12\pm0.56$ and the cubic coefficient between $0.8$ and $2.8$ of the Kerr coupling. We therefore restrict the strain comparison in Fig.~4 of the Letter to characteristic extraction. At mass ratio 4 the cube of $h_{22}$ contributes about a tenth of the nonlinear content of $h_{66}$. The $(3,3)$ pair is also appreciable. Its waveform after projection off the linear modes is nearly degenerate with that of the $(2,2)\times(4,4)$ pair, and the cubic coefficient is poorly determined.

\paragraph{Curvature at lower spins.}
The curvature permits a test without fitting a complex cubic coefficient. We compare residuals with and without the Kerr cubic term, fixing its amplitude and phase. The third SXS catalog~\cite{Scheel:2025jct} supplies 16 equal-mass binaries with equal spins antialigned with the orbital angular momentum. We require both axial components at most $-0.05$, at least ten orbits, reference eccentricity at most 0.005 and curvature at two or more resolutions. The tolerances on mass ratio relative to unity, axial spin difference and in-plane spin components are 0.001.

For each binary we use the two highest resolutions, extrapolation orders 2, 3 and 4 and the outermost finite radius, with two choices of supertranslation. In the center-of-mass frame we remove either the electric part of the late strain or its axisymmetric component, averaging over available samples from $110$ to $145M_{\rm i}$. These products do not supply all the asymptotic fields needed to determine a separate remnant boost. For the four characteristic extractions we use their remnant frames. We use the native curvature data in both cases. In the SXS convention the corresponding template columns are $-\partial_t^2 h$, obtained from degree-seven splines on a grid of spacing $0.1M_{\rm i}$. We fit a constant separately.

For both quadratic controls we fit one complex ratio to the predicted coupling across the windows of each numerical variant. We use starts from $12$ to $24M_{\rm i}$ for $(4,4)$ and the 21 fits of Eq.~\eqref{s:reg66} for $(6,6)$, with a free cubic coefficient in each window of the second control. Projecting out the cubic column makes the latter test independent of its overall normalization. Figure~\ref{fig:lowspin}(a) shows the largest distance of each ratio from unity across the 16 variants. We chose a $10\%$ cut on both discrepancies after examining eight binaries and kept it for the other eight. Runs 3895 and 2089 passed in the first set, 2086 and 1141 in the second. Run 4072 narrowly misses at $10.17\%$ and passes for starts earlier by $2M_{\rm i}$.

\begin{smfigure}[\textwidth]
\centering
\includegraphics[width=0.98\textwidth]{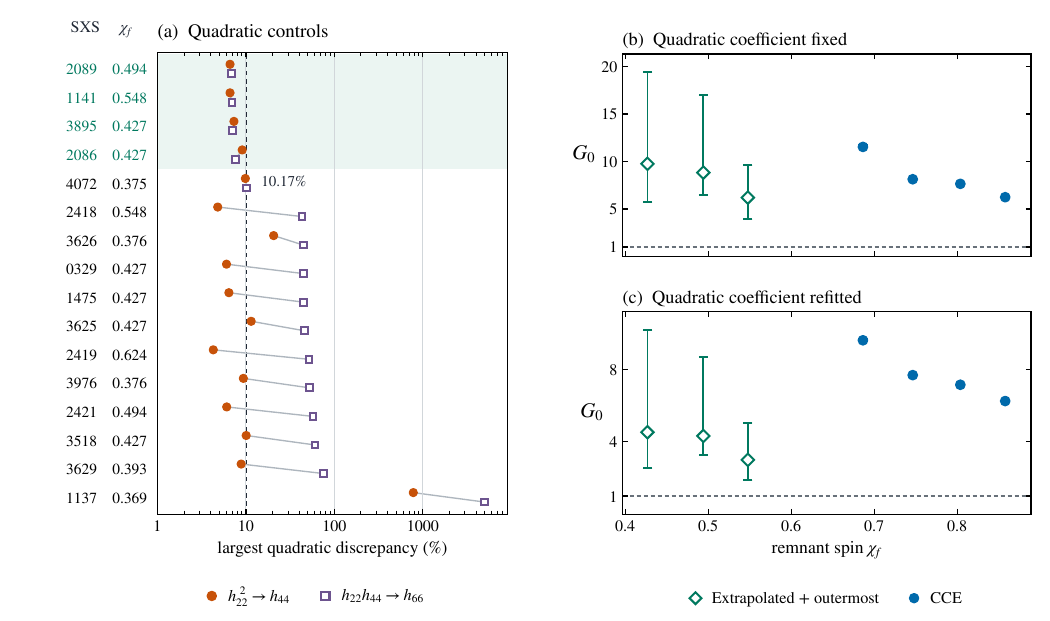}
\caption{Test of a fixed cubic response in the $(6,6)$ curvature. (a) Both quadratic discrepancies fall below $10\%$ for the four shaded systems. (b),(c) Residual norm without the cubic term divided by that with the Kerr term, with the leading quadratic coefficient fixed or refitted. Diamonds show medians over the numerical variants, averaged over the two medians at $\chi_f=0.427$. Circles show the nominal characteristic extractions. Bars span the full range over variants, including both simulations at $0.427$.}
\label{fig:lowspin}
\end{smfigure}

For each window $j$ let $r_{0,j}$ and $r_{K,j}$ be the residuals without a cubic term and with the predicted term. We refit the linear modes in each case. In Fig.~\ref{fig:lowspin}(c) we also refit the complex coefficient of the leading quadratic product separately for both hypotheses. The plotted ratio is
\begin{equation*}
 G_0=\left(\frac{\sum_j\|r_{0,j}\|^2}{\sum_j\|r_{K,j}\|^2}\right)^{1/2}.
\end{equation*}
We compute the $000$ and $001$ cubic couplings directly at the three lower spins. With the quadratic coefficient refitted, the central $G_0$ values in order of increasing spin are 4.53, 4.33 and 3.00. Across the 64 variants the minimum is 1.88, and even after dropping the earliest start at each depth all ratios exceed 1.19. The stronger early signal carries more weight in the sum. Moving the starts later and weighting the windows equally can erase the improvement. The comparison tests the predicted response against zero without resolving the small phase offset seen in strain.

\paragraph{Earlier identification.}
Reference~\cite{Dyer:2025hdt} identified a tone at $3\omega_{220}$ in the $(6,6)$ harmonic of simulations with mass ratio 4 by fits with quasinormal modes and quadratic and cubic tones of free amplitude. The amplitude of that tone divided by the cube of the fitted amplitude of $(2,2,0)$ is 6 to 15 times the Kerr coupling at the remnant spin. A tone at $3\omega_{220}$ with free amplitude absorbs the products that contain overtones, and it lies $0.3$ to $0.5$ linewidths from $(6,6,1)$, with which it is partly degenerate. The regression on the measured harmonic avoids both.

\section{The \texorpdfstring{$(6,6)$}{(6,6)} harmonic in space-based detectors}\label{sec:lisa}

\paragraph{Content of the harmonic.}
For equal masses the linear excitation of the $(6,6)$ harmonic is weak, and during the first $20M_{\rm i}$ of the ringdown the harmonic is mostly nonlinear. In SXS:BBH\_ExtCCE:0001, $10M_{\rm i}$ after the peak, the quadratic, cubic and linear parts of $h_{66}$ partly cancel (Table~\ref{tab:h66parts}).

\begin{smtable}[0.6\textwidth]
\caption{Magnitude of $h_{66}$ and of its parts, $10M_{\rm i}$ after the peak, in units of $10^{-3}$, for the simulation SXS:BBH\_ExtCCE:0001.}
\label{tab:h66parts}
\begin{ruledtabular}
\begin{tabular}{lcccc}
 & $|h_{66}|$ & Quadratic & Cubic & Linear\\ \hline
Magnitude & $2.2$ & $2.2$ & $1.2$ & $0.9$\\
\end{tabular}
\end{ruledtabular}
\end{smtable}

Over the window $3$--$60M_{\rm i}$ the unweighted norm of $h_{66}$ is $0.0061$ to $0.0064$ of that of $h_{22}$ for mass ratios $1$ to $1.22$ and remnant spins $0.69$ to $0.86$, constant to $15\%$ with detector weighting. At mass ratio 4 the ratio of norms is $3.2$ times that in SXS:BBH:0305. The product of two $(3,3)$ modes contributes appreciably at this mass ratio. The cubic part falls to $0.40$ of its equal-mass value, close to the scaling with the squared symmetric mass ratio ($0.41$).

\begin{smtable}
\caption{Ringdown signal-to-noise ratio $\rho_{\rm RD}$ of the $m=\pm2$ harmonics with $\ell=2,3$, from $3M_{\rm i}$ to $60M_{\rm i}$ after the peak, at which LISA detects the $(6,6)$ harmonic of a merger like SXS:BBH:0305 with signal-to-noise ratio 5 (columns 2 and 3) and measures its cubic coefficient to three standard deviations with the quadratic couplings fixed (columns 4 and 5), for redshifted remnant mass $M_z$ and inclination $\iota$; medians over 1024 sky and polarization positions at fixed source longitude.}
\label{tab:lisa66}
\begin{ruledtabular}
\begin{tabular}{lrrrr}
 & \multicolumn{2}{c}{Harmonic} & \multicolumn{2}{c}{Cubic coefficient}\\
$M_z/M_\odot$ & $\iota=60^\circ$ & $90^\circ$ & $60^\circ$ & $90^\circ$\\ \hline
$10^5$ & 1784 & 978 & 9\,311 & 7\,243\\
$10^6$ & 1047 & 542 & 4\,767 & 3\,033\\
$3\times10^6$ & 540 & 264 & 2\,326 & 1\,226\\
$10^7$ & 134 & 52 & 617 & 235\\
\end{tabular}
\end{ruledtabular}
\end{smtable}

\paragraph{Thresholds.}
We compute the single-link response of the LISA channels $A$ and $E$~\cite{LISA:2017pwj,Robson:2018ifk} to the $(2,2)$, $(3,2)$ and $(6,6)$ harmonics and their mirrors over $20\,\mu$Hz--$1$\,Hz, with tapers of width $M_{\rm i}$ and a sky-weighted four-year Galactic foreground. We ask when the $(6,6)$ harmonic reaches signal-to-noise ratio 5 and when the coefficient of $h_{22}^3$ reaches three standard deviations along its predicted complex direction, profiling the orthogonal quadrature, $(6,6,0)$--$(6,6,3)$, $(7,6,0)$ and a constant, taken real at $\iota=90^\circ$. Table~\ref{tab:lisa66} gives the corresponding $\rho_{\rm RD}$. Redshifted remnant masses from $3\times10^6$ to $1.5\times10^7M_\odot$, where three times the fundamental frequency is 3.4 to 17\,mHz, supply $75\%$ to $96\%$ of heavy-seed detections. In the fit with a free quadratic amplitude, one complex coefficient multiplies the combined quadratic template of 0305. The relative weight of $h_{33}^2$ is the Kerr ratio $R_{(330)(330)}/R_{(220)(440)}$ of Sec.~\ref{sec:nr}. Fitting this amplitude raises the cubic thresholds by a factor of about 4 to 5.

\begin{smtable}
\caption{LISA rates per year from public population catalogs: all mergers of the model and, among those with mass ratio $q\le1.5$, mergers whose $(6,6)$ harmonic reaches signal-to-noise ratio 5 and mergers in which the cubic coefficient is measured to three standard deviations with the quadratic couplings fixed by theory.}
\label{tab:lisarates}
\begin{ruledtabular}
\begin{tabular}{lrrr}
Model & All & $(6,6)$ & Cubic\\ \hline
Heavy seeds, no delays~\cite{Barausse:2020mdt} & $4.1\times10^{3}$ & 21 & 0.080\\
Same, with supernova feedback & $4.2\times10^{3}$ & 22 & 0.053\\
Same, high accretion~\cite{Barausse:2023yrx} & $2.4\times10^{3}$ & 14 & 0.061\\
Heavy seeds Q3, no delays~\cite{Klein:2015hvg} & $1.2\times10^{2}$ & 1.7 & 0.075\\
Heavy seeds Q3, delays~\cite{Klein:2015hvg} & 8.1 & 1.5 & 0.29\\
Light seeds, popIII~\cite{Klein:2015hvg} & $1.7\times10^{2}$ & 0.058 & 0.028\\
Light seeds, no delays~\cite{Barausse:2020mdt} & $3.2\times10^{2}$ & 0.058 & 0.022\\
\end{tabular}
\end{ruledtabular}
\end{smtable}

\paragraph{Rates.}
To integrate rates over the public merger catalogs of Refs.~\cite{Klein:2015hvg,Barausse:2020mdt,Barausse:2023yrx}, we compute luminosity-distance horizons across 1024 sky and polarization positions, 48 uniform midpoints in $|\cos\iota|$ and 16 source longitudes, on a mass grid spaced by $0.025$\,dex from $3\times10^4$ to $6\times10^7M_\odot$. Each merger's distance, rescaled by its mass-ratio gain, is compared with the interpolated horizon distribution at its redshifted mass. Relative to SXS:BBH:0305, this gain is $\eta/\eta_{\rm ref}$ times a $\log q$ interpolation of $(0.95,1.0,1.0)$ at $q=(1,1.22,4)$ for the harmonic and $(1.0,1.0,0.42)$ for the cubic coefficient. With the same catalogs and the conventions of Ref.~\cite{Yi:2024elj} we reproduce the nonzero detection counts of its Table~II to between $2\%$ and $10\%$.

Table~\ref{tab:lisarates} lists the rates for $q\le1.5$, with ``All'' the total merger rate. The $(6,6)$ harmonic is detected in 1.5 to 22 mergers per year for heavy seeds and fewer than one per decade for light seeds. A threshold of 8 instead of 5 multiplies the rates by 0.39 to 0.83, and by at most 0.40 in the three heavy-seed models of Refs.~\cite{Barausse:2020mdt,Barausse:2023yrx}. The cubic coefficient reaches three standard deviations in 0.053 to 0.29 mergers per year for heavy seeds, or 0.21 to 1.2 in four years, and at most 0.0073 per year when a quadratic amplitude is fitted.

\paragraph{Taiji and TianQin.}
We repeat the calculation for Taiji and TianQin with the same response, signal, catalogs, band and conventions. Taiji has arms of $3\times10^9$\,m, position noise $8$\,pm\,Hz$^{-1/2}$ and the acceleration noise of LISA~\cite{Hu:2017mde,Ruan:2018tsw,Liu:2023qap}. TianQin has arms of $\sqrt3\times10^8$\,m, position noise $1$\,pm\,Hz$^{-1/2}$ and acceleration noise $10^{-15}$\,m\,s$^{-2}$\,Hz$^{-1/2}$, and it observes three months in every six~\cite{TianQin:2015yph,TianQin:2020hid,Wang:2019ryf}. We add the Galactic foreground estimated for Taiji over four years~\cite{Liu:2023qap} and for TianQin over five~\cite{Huang:2020rjf}; the latter is given with the antenna pattern kept in the signal, and we multiply it by $10/3$ in power to add it to the sky-averaged sensitivity. As for LISA we use the exact single-link transfer function.

At the sampled frequencies below a fifth of the transfer frequency $f_*=c/(2\pi L)$, with $L$ the arm length, the sky-averaged strain sensitivity of the $A$ and $E$ channels reproduces each published curve to $1\%$ in amplitude. At the higher sampled frequencies the ratios of our sensitivity to the published fitted curves lie between 0.66 and 1.8 in power, and near $c/(2L)$, where the exact transfer function has sharp features, they reach about 4.5.

Taiji's face-on sky-averaged ringdown signal-to-noise ratio at 1\,Gpc is 1.7 to 2.1 times that of LISA for $M_z$ from $10^5$ to $3\times10^6M_\odot$. From $3\times10^6$ to $1.5\times10^7M_\odot$, where most heavy-seed detections lie, its gain over LISA is larger at three times the fundamental frequency than at the fundamental (at $10^6M_\odot$ the order is reversed). Between $5\times10^6$ and $10^7M_\odot$ this lowers its thresholds to 0.52--0.77 of LISA's for the harmonic and 0.54--0.80 for the cubic coefficient. In the heavy-seed models Taiji therefore detects the harmonic 1.3 to 2.6 times as often as LISA and measures the cubic coefficient 2.7 to 24 times as often; Table~\ref{tab:spacerates} lists the rates.

For $M_z$ from $10^5$ to $10^6M_\odot$ at $\iota=60^\circ$ and $90^\circ$, the thresholds of TianQin are 1.9 to 3.0 times lower than those of LISA for detecting the harmonic and 2.1 to 3.7 times lower for measuring the cubic coefficient. In the heavy-seed model without delays or supernova feedback of Ref.~\cite{Barausse:2020mdt}, however, $88\%$ of TianQin's detections of the harmonic come from $M_z$ between $3\times10^6$ and $10^7M_\odot$, where its ringdown signals are 1.7 to 3.1 times weaker and its median isotropic distance reach falls from 1.1 to 0.44 times that of LISA. Per year of observation TianQin therefore detects the harmonic 0.40 to 1.0 times as often as LISA in the heavy-seed models, and with its duty cycle 0.20 to 0.51 times as often per calendar year; it measures the cubic coefficient in at most 0.089 mergers per calendar year.

Earlier forecasts studied linear ringdown tests with TianQin, which suits lower masses while LISA performs them best above about $3\times10^6M_\odot$~\cite{Shi:2019hqa}, the detection of quadratic modes with TianQin and LISA~\cite{Shi:2024ttu}, and the ringdown signal-to-noise ratios of the three detectors~\cite{Shao:2023yjx}, about 110 for Taiji against 61 for LISA at $10^{5.5}M_\odot$ in their example, consistent with the ratio of 1.8 found here. We are unaware of an earlier forecast for the cubic coefficient of the $(6,6)$ harmonic for Taiji or TianQin.

\begin{smtable}
\caption{Rates per year for Taiji and TianQin, with the criteria and mass-ratio cut of Table~\ref{tab:lisarates}. Taiji, like LISA in Table~\ref{tab:lisarates}, observes continuously; TianQin rates are per calendar year, with three months of observation in every six.}
\label{tab:spacerates}
\begin{ruledtabular}
\begin{tabular}{lrrrr}
 & \multicolumn{2}{c}{Taiji} & \multicolumn{2}{c}{TianQin}\\
Model & $(6,6)$ & Cubic & $(6,6)$ & Cubic\\ \hline
Heavy seeds, no delays~\cite{Barausse:2020mdt} & 54 & 1.3 & 4.4 & 0.012\\
Same, with supernova feedback & 55 & 1.3 & 4.3 & 0.0048\\
Same, high accretion~\cite{Barausse:2023yrx} & 35 & 1.1 & 3.2 & 0.0092\\
Heavy seeds Q3, no delays~\cite{Klein:2015hvg} & 3.6 & 0.35 & 0.63 & 0.015\\
Heavy seeds Q3, delays~\cite{Klein:2015hvg} & 2.1 & 0.80 & 0.78 & 0.089\\
Light seeds, popIII~\cite{Klein:2015hvg} & 0.074 & 0.040 & 0.031 & 0.0099\\
Light seeds, no delays~\cite{Barausse:2020mdt} & 0.082 & 0.036 & 0.032 & 0.0067\\
\end{tabular}
\end{ruledtabular}
\end{smtable}

\paragraph{Combining mergers.}
All mergers with $q\le1.5$ constrain a common scale $A$ of the Kerr cubic coupling ($A=1$ in general relativity). With fixed quadratic couplings and no $(6,6)$ threshold, a merger with three-standard-deviation horizon $D_{C,i}$ contributes Fisher information $I_i=1/\sigma_i^2=[3D_{C,i}g_C(q_i)/D_{L,i}]^2$. This forecast assumes measured remnant parameters and unbiased templates. Combining mergers preserves a common bias. To obtain $N_3$ in Fig.~5 of the Letter we multiply the unrounded annual rates in Tables~\ref{tab:lisarates} and \ref{tab:spacerates} by the number of calendar years, keeping the quadratic couplings fixed. For each detector and population model we sum over all mergers in one mission, including those below the individual threshold, and then average over realizations of the merger population,
\begin{equation*}
 I_{\rm mission}=\sum_i I_i,\qquad
 \Sigma_A=\sqrt{\langle I_{\rm mission}\rangle}.
\end{equation*}
The resulting $\Sigma_A$ is the root mean square of the sensitivity over possible missions.

Table~\ref{tab:spacecubicstack} gives this sensitivity with the quadratic couplings fixed. For Q3 without delays, TianQin lies just below the horizontal line in Fig.~5 ($\Sigma_A=2.96$, rounded to 3 in the table). For heavy seeds the sensitivity reaches 6 to 13 standard deviations in four years with LISA, 10 to 23 with Taiji and 3 to 7 in five years with TianQin, whereas light-seed expectations reflect rare nearby mergers and have medians below one.

In the three heavy-seed models of Refs.~\cite{Barausse:2020mdt,Barausse:2023yrx}, 20 to 40 mergers supply half the information, the loudest merger supplies $7.9\%$ to $13\%$, and the median mission lies within one standard deviation of expectation. In the Q3 models of Ref.~\cite{Klein:2015hvg}, that merger supplies $63\%$ to $77\%$ ($0.046$ to $0.34$ mergers supply half), and the medians fall to 4 to 6 standard deviations with LISA, 7 to 11 with Taiji and 2 to 3 with TianQin. Fitting one quadratic amplitude per merger retains $5.0\%$ of the heavy-seed information, giving 1 to 3 standard deviations with LISA, 2 to 5 with Taiji and up to 2 with TianQin.

\begin{smtable}[0.94\textwidth]
\caption{Mission sensitivity $\Sigma_A=\sqrt{\langle I_{\rm mission}\rangle}$ in standard deviations for a common scale of the Kerr cubic coupling, with $q\leq1.5$ and fixed quadratic couplings. Columns follow the model order of Table~\ref{tab:lisarates}. Exposures are four calendar years for LISA, Taiji and each network, and five for TianQin alone, which observes half the time. Rare events dominate the light-seed expectations.}
\label{tab:spacecubicstack}
\begin{ruledtabular}
\begin{tabular}{lrrrrrrr}
Detector(s) & HS & HS+SN & High accr. & Q3-nod & Q3-d & popIII & LS\\ \hline
LISA & 12 & 13 & 10 & 6 & 8 & 7 & 4\\
Taiji & 23 & 23 & 19 & 10 & 15 & 9 & 6\\
TianQin & 7 & 7 & 6 & 3 & 5 & 2 & 2\\
LISA+Taiji & 26 & 26 & 21 & 12 & 17 & 11 & 7\\
LISA+TianQin & 14 & 14 & 11 & 6 & 9 & 7 & 4\\
Taiji+TianQin & 24 & 24 & 19 & 10 & 15 & 9 & 6\\
LISA+Taiji+TianQin & 27 & 27 & 22 & 12 & 17 & 11 & 7\\
\end{tabular}
\end{ruledtabular}
\end{smtable}

For heavy seeds, the four-year networks of Table~\ref{tab:spacecubicstack} give 2.1 to 62 detections and 0.46 to 2.4 cubic measurements per year with LISA and Taiji, and up to 65 detections and 2.5 measurements with all three detectors. Extending to $q\le4$ gives 82 to 130 LISA detections per year in the three heavy-seed models of Refs.~\cite{Barausse:2020mdt,Barausse:2023yrx}, or 35 to 53 without the harmonic's gain of $3.3$ at mass ratio 4. Heavy seeds then reach 8 to 17 standard deviations with LISA, 14 to 31 with Taiji and 4 to 9 with TianQin.

\section{Near-horizon protection}\label{sec:theorem}

\paragraph{Throat symmetry.} Put
\begin{equation*}
\kappa=d_H/(4r_+),\qquad y=(r-r_+)/d_H,\qquad T=\kappa t,\qquad \varphi=\phi_{\rm BL}-\Omega_Ht
\end{equation*}
and use $\nu=(\omega-m\Omega_H)/\kappa$ for the dimensionless corotating frequency in this section. Then a separated wave carries $e^{-i\nu T+im\varphi}$. At fixed $(y,T,\varphi)$ the limiting spacetime is the finite-temperature patch of the near-horizon extremal Kerr geometry~\cite{Bardeen:1999px,Porfyriadis:2014fja}. With $X=1+2y$, $f=X^2-1$ and $\Phi=\varphi-T$, its Killing fields
\begin{align}
\mathsf H&=-\partial_T,\qquad
\mathsf E=e^T\Big(\frac X{\sqrt f}\partial_T-\sqrt f\partial_X-\frac1{\sqrt f}\partial_\Phi\Big),\nonumber\\
\mathsf F&=e^{-T}\Big(\frac X{\sqrt f}\partial_T+\sqrt f\partial_X-\frac1{\sqrt f}\partial_\Phi\Big)
\end{align}
($\partial_T$ at fixed $\Phi$) obey
\begin{equation*}
[\mathsf H,\mathsf E]=-\mathsf E,\qquad [\mathsf H,\mathsf F]=\mathsf F,\qquad [\mathsf E,\mathsf F]=2\mathsf H,
\end{equation*}
with Casimir
\begin{equation*}
\mathcal C=\mathsf H(\mathsf H-1)-\mathsf F\mathsf E .
\end{equation*}

A primary (highest-weight state) obeys $\mathsf EU=0$ and $\mathsf HU=hU$; its descendant $\mathsf FU$ has $\mathsf H$-weight $h+1$ and the same Casimir $h(h-1)$. Since $\mathsf E$ is real, the conjugate of a primary is a primary of weight $\bar h$ and azimuth $-m$. On tensors the generators act by Lie derivatives, with the compensating frame rotation on tetrad components. The fundamental zero-damped mode of a principal family is a primary with $h=\frac12-i\delta$, $\nu_0=m-ih$ and time dependence $e^{-hT}$; the first overtone is its level-one descendant. Because $h+\bar h=1$, a product of two fundamentals and a conjugated one has
\begin{equation}
\nu_c=2\nu_0-\bar\nu_0=m-i(h+1)=\nu_1,\qquad w=2h+\bar h=h+1,
\end{equation}
so the cubic primary has the first overtone's frequency. Their Casimirs differ by
\begin{equation}
c_w-c_t=w(w-1)-h(h-1)=2h=1-2i\delta\neq0.
\label{s:gap}
\end{equation}

\paragraph{Theorem.} Let $U_A$, $U_B$, $U_C$ be on-shell fundamental primaries of principal families generating a trilinear source $S=V(U_A,U_B,\bar U_C)$ of azimuth $m_A+m_B-m_C$ and weight $w=h_A+h_B+\bar h_C$, and let $w=h_t+1$ for a target family of weight $h_t$ (for one family, $w=h+1$). Assume:
\begin{itemize}\setlength{\itemsep}{1pt}
\item[(a)] the target pole is simple, with distinct throat falloffs ($\delta\neq0$) and no Jordan chain, and the source-to-field inverse $G(\nu)$, including constraints, gauge choices modulo admissible gauge, and endpoint data, is meromorphic near $\nu_1$;
\item[(b)] $V$ is regular and intertwines the lifted throat isometries in all three legs, and $S$ decays toward the throat boundary faster than the excluded outer branch;
\item[(c)] the boundary conditions are ingoing at the future horizon and single-branch at the throat boundary, so that $\mathcal C$ moves through $G$ without endpoint or gauge-charge terms;
\item[(d)] no primary of another field with Casimir $c_w$ sits at $\nu_1$, unless it also annihilates the source;
\item[(e)] in theories with quadratic vertices, such as gravity, the second-order field entering the cubic source is itself highest weight.
\end{itemize}
Then the Laurent residue of the response at $\nu_1$, projected on the first overtone, vanishes, and an analytic continuation of the source through $\nu_1$ has a regular driven response there.

\emph{Proof.} Multilinear equivariance gives $\mathsf ES=0$, since each term has $\mathsf E$ acting on one input, and $\mathsf HS=wS$; hence $\mathcal CS=c_wS$, including angular or tensor multiplicities, and $\mathcal C$ preserves $(\nu,m)$. Off the poles, applying the field operator and its boundary conditions to $\mathcal CG$ and to $G\mathcal C$ shows by uniqueness that they agree; the Laurent coefficient at $\nu_1$, projected on the target, gives $\mathcal CP_t=P_t\mathcal C$ and therefore $(c_w-c_t)P_tS=0$. No unitarity or inner product is used. For a source switched on at $T=0$, a nonzero residue would combine with the driving pole into a double pole and a term $Te^{-i\nu_1T}$; the theorem removes it, while a finite forced field and ordinary ringing remain. $\square$

On scalar profiles $e^{-wT+im\Phi}R(X,\theta)$, $\mathsf ES=0$ gives $f\partial_XR=-(wX+im)R$, so
\begin{equation*}
R=A(\theta)f^{-w/2}[(X-1)/(X+1)]^{-im/2}:
\end{equation*}
a regular equivariant vertex fixes the radial profile of the source whatever its number of derivatives. For a Teukolsky component of boost weight $s$ the lifted profile acquires a factor $y^{-s}$.

\paragraph{Checks.} (i)~$\phi^3$. In the compact radial coordinate $u=y/(1+y)$, with $b=h-im$ and $\beta_1=-h-im$, the projected source is proportional to $R_{h+1}$, with
\begin{equation*}
R_w=u^{-i(m-iw)/2}(1-u)^w;
\end{equation*}
the radial operator obeys $L_{\nu_1}R_{h+1}=2hR_{h+1}$, and the ingoing first overtone is
\begin{equation*}
N_1=(1-2hy/\beta_1)R_{h+1}.
\end{equation*}
The Green numerator is
\begin{equation}
\FP\!\int_0^1\!u^{\beta_1-1}(1-u)^{2h-1}\Big(1-\frac{bu}{\beta_1}\Big)du
=B(\beta_1,2h)\Big(1-\frac{b}{\beta_1+2h}\Big)=0,
\label{s:betazero}
\end{equation}
since $\beta_1+2h=b$; the horizon finite part is needed because $\RE\beta_1=-\frac12$. The angular multiplier is nonzero ($Q=0.367778198683$ for $\ell=m=2$), and a 70-digit quadrature confirms the cancellation, to $6.4\times10^{-72}$ between two halves of order one.

(ii)~A non-removable derivative vertex. A wave map into a target with metric $(1+\lambda|Z|^2/2)^{-2}dZd\bar Z$, $Z=X_1+iX_2$, of Gaussian curvature $2\lambda$, obeys
\begin{equation*}
\Box Z=\lambda\bar Z\,g^{ab}\partial_aZ\partial_bZ+O(Z^5);
\end{equation*}
the curvature forbids removing the vertex by a field redefinition. Its projected throat source is $H_VR_{h+1}$ with $H_V=0.268402379522-0.105935698406i$ for $\ell=m=2$, and Eq.~\eqref{s:betazero} removes it ($|H_VI_1|=2.27\times10^{-21}$ by direct quadrature).

(iii)~Spin weights. Here $s$ is the spin weight. With the radial function $v=y(1+y)$, $\mathsf K=my+\nu/2$ and $\lambda_s=m^2+h(h-1)-s(s+1)$, the separated Teukolsky operator in the limiting principal tetrad,
\begin{equation*}
L_{s,\nu}R=v^{-s}(v^{s+1}R')'+[(\mathsf K^2-isv'\mathsf K)/v+2ism-\lambda_s]R,
\end{equation*}
has primary profiles
\begin{equation*}
F_w=y^{-s-w/2-im/2}(1+y)^{-w/2+im/2},\qquad L_{s,m-iw}F_w=[w(w-1)-h(h-1)]F_w .
\end{equation*}
The vertex $\Psi_s^2\,\mathcal D_\ell^{-2s}\bar\Psi_s$, with $\mathcal D_\ell$ the Geroch-Held-Penrose derivative along the outgoing principal null direction~\cite{Spiers:2023cip}, has the boost and spin weights of $\Psi_s$ and projects to $Q_sg_sF_{h+1}$. The horizon-normalized first overtone is $N_1=(1-2hy/\beta_s)F_{h+1}$, where $\beta_s=-s-h-im$. Its pole numerator is
\begin{equation}
\int_0^\infty v^sN_1F_{h+1}\,dy=B(\beta_s,2h)\Big[1-\frac{h-s-im}{\beta_s+2h}\Big]=0,
\end{equation}
with absolute convergence at both endpoints for $s=-1,-2$. The multipliers are nonzero, $Q_sg_s=-0.098494839811$ for $(s,\ell,m)=(-1,2,2)$ and $0.181409639711$ for $(-2,2,2)$, and the two halves of the integral cancel to $10^{-65}$ at 72 digits.

\paragraph{Detuned source.} Let the source be the primary profile $F_w$ of check (iii) with weight $w=h+1+\eta$, at its own frequency $\nu_c=m-iw$, so that $\nu_c-\nu_1=-i\eta$. Hold it fixed in the factored form of Eq.~\eqref{s:Zomega}, whose throat limit has $\Phi=1$ and $u=y/(1+y)$ exactly; at response frequency $\nu$ the source is then $u^{-i(\nu-\nu_c)/2}F_w$. With ingoing behavior at the horizon and a single outer branch, the amplitude of the outer branch $y^{-s-h}$ is exactly
\begin{equation}
a_+(\nu)\propto\frac{\Gamma(h+im-i\nu)}{\Gamma(w+im-i\nu)} .
\label{s:aplus}
\end{equation}
Its poles are the zero-damped frequencies $\nu_n=m-i(h+n)$, with residues
\begin{equation*}
\frac{R_n}{R_0}=(-1)^n\binom{\eta}{n},\qquad \frac{R_1}{R_0}=-\eta=-i(\nu_c-\nu_1).
\end{equation*}
For $\eta=0$ only the fundamental pole remains. Every overtone residue of this source vanishes. The coefficient $-i$ depends on the continuation. Holding the source itself fixed instead of its factored form multiplies it by $1.076-0.355i$ for $s=-2$, and adding to the source a term proportional to $\nu_c-\nu_1$ changes it as well, while $R_1$ vanishes linearly in $\nu_c-\nu_1$ in each case.

In the complete calculation of Sec.~\ref{sec:kerr3}, $\nu_c-\nu_1=\Delta/\kappa$, so Eq.~\eqref{s:aplus} corresponds to $\rho=-i$ in Table~\ref{tab:pole}. The measured $\rho$ moves from $4.56\,e^{-85.5^\circ i}$ at $\chi=0.3$ to $0.989\,e^{-99.2^\circ i}$ at $0.99$, where $|\rho+i|=0.16$, its smallest value; at $\chi=0.9925$ and $0.995$ it is $0.957\,e^{-99.8^\circ i}$ and $0.922\,e^{-101.9^\circ i}$, with $|\rho+i|=0.17$ and $0.21$. The source of the complete calculation approaches the equivariant profile near the horizon: fitting the $\ell=2$ source by a multiple of $F_{h+1}$ over $0.06\le|u|\le0.6$ leaves a relative rms residual that falls from $21.6\%$ at $\chi=0.95$ to $10.3\%$ at $0.99$, about $0.7\epsilon$.

\paragraph{The exception.} A coincident primary in another field evades the theorem: an auxiliary scalar obeying $(\mathcal C-c_w)V=S$ with the pure $w=h+1$ falloff has the pole numerator
\begin{equation*}
\FP\int R_w^2dy=B(1-w-im,2w-1),
\end{equation*}
which is $-1.99233-0.71016i$ at the scalar $(2,2)$ parameters.

\paragraph{Restoration.} The far zone adds the reflected branch, whose phase relative to the primary winds with $\log\epsilon$ without suppression by a power of $\epsilon$. If the unreflected problem is protected and depends smoothly on the reflection, the first allowed residue at fixed throat normalization is $C_+b_0+C_-\bar b_0+O(B^2)$, linear in the same reflection that sets the detuning floor. Since $b_0\propto\epsilon^{-2i\delta}$, the leading complex residue repeats after $\pi/\delta$ in $\log\epsilon$ and changes sign after half that interval. Its modulus $|R_1|$ therefore has period $\pi/(2\delta)$.

\paragraph{Near-extremal scalar residue.} For $\Box\phi=\lambda\phi^3$ the throat equation is
\begin{equation*}
[y(1+y)\mathcal R']'+[(my+\nu/2)^2/(y(1+y))-\lambda_*]\mathcal R=0,
\end{equation*}
with $\lambda_*=A_*-\frac34m^2$ and $\delta=0.945958469179$ for $\ell=m=2$. The unreflected overlap vanishes by Eq.~\eqref{s:betazero}. Matching to the far zone adds a reflected branch with coefficient $\mathsf q$ of modulus $0.00262423$. The restored residue is
\begin{equation*}
R_1=\mathcal M Q\,I(\nu_1)/\mathsf D'(\nu_1)+o(1),
\end{equation*}
where $\mathsf D(\nu)=\mathsf q n_+(\nu)-n_-(\nu)$ is the matching determinant of the two throat falloffs, $\nu_1$ its root continued from the first overtone, $I$ the cubic overlap and $\mathcal M$ a normalization fixed at infinity. The angular factor is $Q=3\int(1+\cos^2\theta)|S_*|^4d\Omega=0.367778198683$. At fixed amplitudes at null infinity the overlap and the frequency derivative of the Wronskian both scale as $d_H^{-1/2}$, giving $R_1\propto\epsilon^\alpha$ with $\alpha=0$. Over a cycle $|R_1|=(0.964$--$3.59)\times10^{-4}$ and $|\Delta z|=(2.02$--$3.97)\times10^{-4}$.

Fig.~\ref{fig:residue} shows the full Kerr residues approaching the matched law; Table~\ref{tab:matched} gives the complex relative difference of the matched law from the full Kerr solution. For $(3,3)$, $\delta=1.93783540200$, the reflected ratio is $5.16\times10^{-6}$ and $|R_1|=(4.88$--$10.6)\times10^{-7}$.

\begin{smtable}[0.6\textwidth]
\caption{Complex relative difference of the leading matched law for the scalar residue $R_1$ ($\ell=m=2$) from the full Kerr solution.}
\label{tab:matched}
\begin{ruledtabular}
\begin{tabular}{lcccc}
 & $\chi=0.999$ & $\epsilon=10^{-4}$ & $10^{-6}$ & $10^{-10}$\\ \hline
Difference & $29.7$ & $0.0607$ & $4.31\times10^{-4}$ & $1.46\times10^{-7}$\\
\end{tabular}
\end{ruledtabular}
\end{smtable}

\begin{smfigure}
\centering
\includegraphics[width=8.6cm]{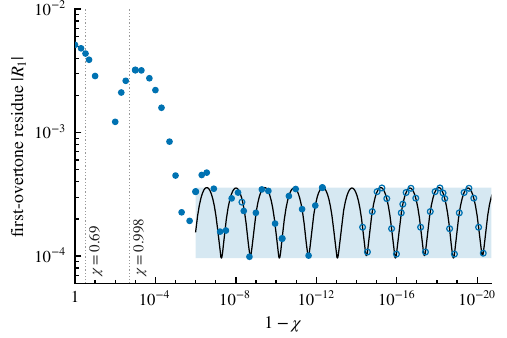}
\caption{First-overtone pole residue $|R_1|$ against $1-\chi$ for a real scalar $\Box\phi=\lambda\phi^3$ on unit-mass Kerr at $\ell=m=2$, for a parent of unit amplitude at null infinity. Points: complex-frequency scans (filled) and an independent full-Kerr multidomain solve (open). Curve: leading matched law, which oscillates in $\log\epsilon$ with period $\pi/(2\delta)$, where $\delta=0.946$ is the scalar's near-horizon parameter, inside the shaded envelope from $0.96\times10^{-4}$ to $3.6\times10^{-4}$. Dotted verticals mark spins 0.69 and 0.998.}
\label{fig:residue}
\end{smfigure}

Since $\gamma_1\propto\epsilon$, the secular term over one damping time relative to an overtone of amplitude $B$ is
\begin{equation*}
\eta_\lambda|R_1|/\gamma_1\simeq(\eta_\lambda/\epsilon)(1.3\text{--}4.8)\times10^{-4}
\end{equation*}
for $(2,2)$, where $\eta_\lambda=|\lambda||A_0|^3/|B|$. This growth holds at fixed amplitudes within $|\lambda||A_0|^2\ll\epsilon$, since a parent of unit amplitude at infinity grows as $\epsilon^{-1/2}$ in the throat.

For the wave-map vertex in check (ii), the restored residue on full Kerr has $\alpha=0$ and $|R|=(1.0290$--$3.0935)\times10^{-4}$ over 240 phases, agrees with the matched law to $1.59\times10^{-7}$ at $\epsilon=10^{-10}$, and is linear in the reflected branch, as Table~\ref{tab:linear} shows.

\begin{smtable}[0.55\textwidth]
\caption{Wave-map vertex: residue $10^4|R|$ when the reflected branch is scaled by a factor.}
\label{tab:linear}
\begin{ruledtabular}
\begin{tabular}{lcccc}
Scale & $1$ & $\frac12$ & $\frac14$ & $\frac18$\\ \hline
$10^4|R|$ & $3.0492$ & $1.5221$ & $0.76044$ & $0.38006$\\
\end{tabular}
\end{ruledtabular}
\end{smtable}

\paragraph{Static contrast.} For static perturbations of extremal Reissner-Nordstr\"om~\cite{Zhang:2026cln,ZhangZhouLong}, a radial power $r^n$ on the AdS$_2$ factor has dilation weight $-n$ and Casimir $n(n+1)$, and the regular exponents are $c=\ell\pm1$. A cubic with exponents $1+1+2=4$ projects onto $\ell=3,5$, whose target exponent is $c=4$ itself: the integer towers supply a coincident primary in another multipole, case (d), and the Casimir gap is zero. Since
\begin{equation*}
[\partial_r(r^2\partial_r)-n(n+1)]r^n\log r=(2n+1)r^n,
\end{equation*}
the projection forces $r^4\log r$ unless integrability, as for tides with a common axis, removes it. The static resonance is primary to primary; the Kerr overtone resonance is primary to descendant within one family, with gap $2h$.

\paragraph{Gravity.} The third-order source is
\begin{equation*}
-G^{[2]}(h_1,h_2)-G^{[3]}(h_1,h_1,h_1)/6,
\end{equation*}
with $G^{[j]}$ the $j$th metric derivative of the Einstein tensor. The direct term is equivariant by diffeomorphism covariance and passes the test for a highest-weight metric representative. The exchange term needs $h_2$ from
\begin{equation*}
G^{[1]}h_2=-G^{[2]}(h_1,h_1)/2,
\end{equation*}
whose radiative channels have gaps: $I_0I_0$ has $m=4$, $w_2=2h$ and $c(w_2)=-4\delta^2-2i\delta$, not real, while the separated radiative Casimirs are real at the synchronous frequency; $I_0\bar I_0$ has $m=0$, $w_2=1$ and $c(w_2)=0$, while $\ell(\ell+1)\ge6$ for $\ell\ge2$. Both admit local highest-weight particular solutions.

For the neutral ($m=0$) completion the $\ell=0$ monopole has zero gap, $c=0=w_2(w_2-1)$. Determining its projection requires the $\ell=0,1$ constraints, the integration constants specifying the mass and spin shifts, the decaying mass aspect of size $|\omega_0A_0|^2/(2\gamma_0)=O(|A_0|^2/\epsilon)$ at fixed parent strain, and the interface terms of a two-gauge reconstruction~\cite{Khera:2026cub,Khera:2026rxn}. For the sourced metric reconstruction see also Ref.~\cite{Green:2019nam}.

Let $R$ be the separated third-order daughter radial field. On either side of the interface $r_c$ it obeys the divergence-form equation $(\mathsf p R')'+V_{\nu_1}R=S_{\rm bulk}$, where $\mathsf p$ is the radial derivative coefficient, $V_{\nu_1}$ the potential at the target pole and $S_{\rm bulk}$ the angular projection of the full third-order source with its radial weight. Pairing this equation with the left daughter mode $X_L$ and integrating by parts on each side gives the obstruction
\begin{equation}
\mathcal O_{221}=\FP\!\int\!X_LS_{\rm bulk}\,dr+X_L(r_c)[\mathsf pR']
-\mathsf p(r_c)X_L'(r_c)[R]+\mathcal B_{\rm ends}.
\label{s:obstruction}
\end{equation}
Here $[g]=g_{\rm out}-g_{\rm in}$ at $r_c$, $\FP$ denotes the future-horizon finite part, and $\mathcal B_{\rm ends}$ collects the endpoint data. Moving $r_c$ leaves the full projection invariant. The projection fixes a pole residue. The observable $z$ in Sec.~\ref{sec:kerr3} also includes the regular part of the strain.

\paragraph{A JT model of the neutral sector.} In Jackiw-Teitelboim (JT) gravity~\cite{Maldacena:2016upp} coupled to a Maxwell field, impose ingoing regularity, a single outer branch and a fixed clock at the mouth, the outer boundary of the throat. A principal wave changes the dilaton and charge. The change of its radial exponent with the electric field at the mouth produces a radial logarithm. The driven solution with this shifted falloff is regular at the daughter frequency and its secular first-overtone coefficient vanishes despite absorption.

A flux into the mouth-clock degree of freedom has a different effect. Here $v$ denotes advanced time, $\tau=\kappa v$, and $E_{\rm Sch}=C_{\rm JT} b(v)/2$ the Schwarzian energy, with $C_{\rm JT}$ fixed by the leading dilaton slope. For an inward flux $dE_{\rm Sch}/dv=F_0e^{-\tau}$ and final $b=\kappa^2$, integration gives
\begin{equation*}
 b(v)=\kappa^2(1+\varepsilon_T e^{-\tau}),\qquad
 \varepsilon_T=-\frac{2F_0}{C_{\rm JT}\kappa^3},\qquad
 |\varepsilon_T|\ll1 .
\end{equation*}
The perturbed clock $f(\tau)=\tau+\eta(\tau)$ obeys
\begin{align*}
 b/\kappa^2&=f'^2-2\{f,\tau\},&
 \{f,\tau\}&=\frac{f'''}{f'}-\frac32\left(\frac{f''}{f'}\right)^2 .
\end{align*}
Hence
\begin{equation*}
2(\eta'-\eta''')=\varepsilon_Te^{-\tau}
\end{equation*}
at linear order, with resonant particular solution $\eta=-(\varepsilon_T/4)\tau e^{-\tau}$. The resulting secular coefficient is $h\varepsilon_T/2$ per parent amplitude in the boundary-normalized overtone. The thermal diffeomorphism lifts to the Kerr throat and gives
\begin{equation*}
(h_3^{\rm clock})_{\rm sec}=(h\varepsilon_T/2)\tau h_{221}^{\rm alg},\qquad h_{221}^{\rm alg}=-\mathcal L_{\mathsf F}h_1/(2h).
\end{equation*}

On a Kerr horizon cut write the real, trace-free metric perturbation as $\RE[H_{AB}(\theta)e^{im\phi_c-i(\omega_0-m\Omega_H)v}]$, with $\phi_c$ a corotating azimuth. The normalized horizon strain is
\begin{equation*}
\mathcal H^2=(2A_H)^{-1}\int H_{AB}\bar H^{AB}\,dA,
\end{equation*}
using the background horizon metric and area $A_H$. For the unreflected $220$ parent, the area and axial angular momentum deficits give, to leading order,
\begin{equation*}
 \epsilon\,\frac{\kappa_f-\kappa_K(v)}{\kappa_f}
 =\frac{\delta^2-m^2+1/4}{8}\,\mathcal H^2 e^{-\kappa v}.
\end{equation*}
The coefficient is $0.05703870304$ for $m=2$. Thus the fractional temperature change inferred from the cut grows as $1/\epsilon$ at fixed horizon strain in the perturbative regime $\mathcal H^2\ll\epsilon$.

The horizon-cut temperature and the clock at the mouth need not agree. We first compute the effect of prescribing the former as the latter.

\paragraph{A prescribed clock.} For a single $I_0$ let $A$ multiply the unit-normalized spheroidal harmonic in $r(h_+-ih_\times)$ at infinity. Taking positive flux outward at retarded time $u$ and into the horizon at advanced time $v$ gives
\begin{equation*}
 (F_E^\infty,F_J^\infty)=\frac{|A|^2e^{-2\gamma_0u}}{16\pi}
 (|\omega_0|^2,m\omega_R),\qquad
 (F_E^H,F_J^H)=U_H e^{-2\gamma_0v}(\omega_R k_R+\gamma_0^2,m k_R),
\end{equation*}
where $k=\omega_0-m\Omega_H$, subscripts $R$ denote real parts, and $U_H=A_H\mathcal H^2/(32\pi)$. Both horizon-to-infinity ratios tend to $-0.01242$ at $u=v=0$ on the unreflected branch. The leading terms cancel in the generator flux
\begin{equation*}
F_{\rm gen}^H=F_E^H-\Omega_HF_J^H=U_H|k|^2e^{-2\gamma_0v}.
\end{equation*}
For a cut of area $\mathcal A$ and spin $J_H$, $\dot J_H=F_J^H$ and its Kerr mass obeys
\begin{equation*}
\dot M_K-\Omega_H\dot J_H=\kappa\dot{\mathcal A}/(8\pi)=\kappa F_{\rm gen}^H/(\kappa+2\gamma_0).
\end{equation*}
The reversible first-law variation $dM=\Omega_HdJ$ cancels the $1/\epsilon$ in
\begin{equation*}
d\epsilon=\chi(2\chi\,dM/M-dJ/M^2)/\epsilon,
\end{equation*}
giving $d\epsilon=-2(1+\epsilon)dM/M$. Matching to infinity gives $\mathcal H^2\simeq0.0388007|A|^2/\epsilon$ and hence
\begin{equation*}
 \frac{\kappa_f-\kappa_K(v)}{\kappa}
 \simeq 0.002213\,\frac{|A|^2}{\epsilon^2}e^{-2\gamma_0v},
 \qquad \kappa=\kappa_f .
\end{equation*}

A frequency shift $\delta\omega_0e^{-2\gamma_0t}$ alone gives a fractional strain correction $-i\delta\omega_0(1-e^{-2\gamma_0t})/(2\gamma_0)$ with zero secular overtone slope. When the mass and spin in the exterior Teukolsky operator follow the horizon cut on each slice, its retarded first-overtone pole gives
\begin{equation*}
 \frac{h^{(3)}_{221,\rm pole}}{A|A|^2e^{-i\omega_1t}}
 =K_\tau\kappa\,\frac{1-e^{-i\Delta t}}{i\Delta}
 \ \xrightarrow{\Delta\to0}\ K_\tau\tau ,
\end{equation*}
with $\Delta=2\omega_0-\bar\omega_0-\omega_1$ and $\tau=\kappa t$. The analytic throat value
\begin{equation*}
K_\tau\simeq(-0.001354+0.005552i)/\epsilon^2
\end{equation*}
agrees with the numerical exterior projection to within $0.074\%$ at $\epsilon=10^{-4}$. At $t=1/\gamma_0$ the cubic term matches a linear overtone of initial amplitude $A_1$ in magnitude for $|A|\simeq9.35\,\epsilon\sqrt{|A_1/A|}$. The fractional area deficits of this metric's event horizon and of the prescribed cuts are $0.009421$ and $0.031574$ in units of $\mathcal H^2e^{-\kappa v}$. The two areas disagree because the clock was prescribed.

\paragraph{The clock at leading order.} In the JT description of the throat the clock amplitude $\varepsilon_T$ enters the dilaton equation at the order $|A|^2$ that fixes it, and conservation makes it independent of the radius. Evaluated on the horizon, it is set by the Raychaudhuri and cross-null constraints and is proportional to $2T_{\ell n}-T_{\ell\ell}$ there, with $\ell$ and $n$ the horizon null normals. Conserved weight-one sources that are $\mathsf K_+$ primaries take the form
\begin{equation*}
e^{-\tau}[c_1z\,d\tau^2+c_2z^{-1}nn+c_3(d\tau\,n+n\,d\tau)]
\end{equation*}
with $c_1=E(k_2-k_1)$, $c_3=Ek_1$ and the charge current $e^{-\tau}(k_1/z^2,-k_1/z+k_2)$, where $z=x+1$ and $E$ is the charge. For every such source, with any trace part including the non-primary attractor shift from the angular-momentum flux, $2T_{\ell n}=T_{\ell\ell}$ on the horizon, and the JT and Maxwell equations are solved with the two-dimensional metric unperturbed by
\begin{equation*}
\delta\Phi=e^{-\tau}[-4\pi Gc_2/z-8\pi GEk_2],
\end{equation*}
up to a vacuum mode removed by the dilaton at the mouth.

In the unreflected model only a non-primary traceless stress moves the clock. A null flux $fe^{-\tau}d\tau^2$ injected at the mouth gives $\varepsilon_T\propto f$, the mechanism of the previous paragraphs. The exterior acts on the throat through modulations of the dilaton and of the clock at the mouth, whose forcing of $b$ is proportional to $(\lambda^2-1)e^{-\lambda u}$ and vanishes at the synchronous rate $\lambda=1$, and through Gauss-law data. The unreflected $(2,2)$ mode sources a primary with a trace part. Hence $\varepsilon_T=0$ and the corresponding $1/\epsilon^2$ term of $K_\tau$ vanishes.

Reading the clock instead from the first law on horizon cuts gives a value proportional to $4m^2-4\delta^2-1$; a charged JT model with $E=m$ that reproduces both Kerr horizon deficits exactly assigns this nonzero value while its true clock is zero. The energy and angular-momentum balances at the horizon and at infinity and the first law then hold without further conditions, and the $98.8\%$ of the radiated energy stored in the throat sits in the $1/z$ tail of the dilaton.

\paragraph{Four-dimensional derivation.} The same conclusion follows without the two-dimensional reduction. On the throat geometry, with
\begin{equation*}
\mathsf K_+=e^\tau[\partial_\tau-(x+1)\partial_x+2\partial_\phi],\qquad H=\partial_\tau,
\end{equation*}
every conserved symmetric tensor $S$ of weight one obeys
\begin{equation*}
S\cdot\mathsf K_+=(\mathcal L_{\mathsf K_+}S)\cdot H-\nabla\cdot\mathcal A
\end{equation*}
with $\mathcal A^{x\tau}$ independent of $\tau$, so for a $\mathsf K_+$ primary the flux
\begin{equation*}
\Phi_+=\oint\sqrt{-g}\,S^x{}_\nu\mathsf K_+^\nu
\end{equation*}
through any sphere vanishes. Expanding Kerr to first order in $\epsilon$, the clock perturbation is pure gauge on the throat, and its first-order term contributes $-4\pi$ per unit clock amplitude to the same flux, the JT clock term times $8\pi$. The second-order Einstein equation integrated against $\mathsf K_+$ therefore gives
\begin{equation*}
-4\pi\epsilon\,\varepsilon_T=\Phi_+[S],\qquad S=-G^{[2]}(h_1,\bar h_1)/2,
\end{equation*}
including the full angular structure of $h_2$. Primarity of $S$ follows from that of the Teukolsky scalars and the uniqueness of the reconstructed $h_1$ up to gauge; a gauge-primary $h_1$ adds a weight-zero term with no flux. Regularity on the axis is needed, since a conical defect at the poles would give a nonzero integer flux. Hence $\varepsilon_T=0$.

The gradient part of the energy flux at the mouth is the dilaton tail $\delta\Phi=-(k/4)|\psi|^2$. It carries no $\mathsf K_+$ flux. The effect of restoring the reflected wave can be read from the current of
\begin{equation*}
 V_w=\partial_\tau-w(x+w)\partial_x+(1+w)\partial_\phi .
\end{equation*}
For a regular $m=0$ perturbation $h$ of weight $w$,
\begin{equation*}
 \Phi_{V_w}[G^{[1]}(h)]=w(w^2-1)\partial_x\mathcal A[h].
\end{equation*}
With the area slope fixed at the mouth, pairing the two branches gives $\Phi_+=-(\RE\delta\nu/m)\Phi_\phi$. For one spheroidal helicity $\Phi_\phi=|A|^2/(8\pi)$.

\paragraph{The reflected Kerr drive.}
Write $K_\tau=K/\kappa$ for the drive per unit parent product in scaled time, and $Y=\epsilon^2 K_\tau$. Use the reflection amplitude $b_0$ of Sec.~\ref{sec:nhek}. With $p=\tfrac12-i\delta$, define
\begin{equation*}
 F=\RE b_0-2\delta\,\IM b_0,\qquad
 d_B=(1+2i\delta)b_0-\bar b_0 .
\end{equation*}
To first order in reflection the clock contribution in the single-helicity convention is
\begin{equation*}
 Y_{\rm clk}^{(1)}=\frac{p}{8\pi}F,\qquad
 \max|Y_{\rm clk}^{(1)}|=\frac{|b_0|(1+4\delta^2)}{16\pi}\simeq1.725\times10^{-6}.
\end{equation*}
This is about $3\times10^{-4}$ of the prescribed-clock estimate in the same units. Two factors convert this result to the normalization of Table~\ref{tab:kerrz}. If $s_{22}$ is the limiting overlap of the unit spheroidal harmonic with the spherical $(2,2)$ harmonic, $A_0=s_{22}A$. The two helicities carry equal flux, and the daughter projection cancels one parent projection. The net factor is $2/|s_{22}|^2=2.0712$. Thus the maximum of the clock term in the convention of Sec.~\ref{sec:kerr3} is $3.572\times10^{-6}$.

At fixed final inertial Bondi cuts the decaying mass shift also accumulates an azimuthal phase. It acts on both radial powers of the parent and contributes to the regular strain. Including this rotation gives~\cite{ZhangKerrSlow}
\begin{equation}
 Y_{\rm lin}=\mu\big[pF-2d_B\big],\qquad
 \mu=\frac{1}{4\pi|s_{22}|^2},\qquad |s_{22}|=0.98267 .
 \label{s:reflected}
\end{equation}
The same winding phase fixes both terms. Where the clock term vanishes, the rotation term survives. For the equatorially symmetric harmonic response we hold the final mass, spin and Bondi cuts fixed and average the two neutral continuations. Theorem~1 of Ref.~\cite{ZhangKerrSlow} gives
\begin{align*}
 Y&=Y_*(\varphi)+\widetilde O(\sqrt\epsilon),\qquad
 \varphi=\arg b_0,\qquad |Y_*-Y_{\rm lin}|<1.92\times10^{-9},\\
 2.2944\times10^{-6}&<|Y_*|<4.5704\times10^{-6}.
\end{align*}
The tilde allows powers of $|\log\epsilon|$. These bounds concern the limiting function, whose complex value repeats after a change of $\pi/\delta$ in $\log\epsilon$. At the finite spins on the plateau in Sec.~\ref{sec:kerr3} the response is still far from this limit. The first subleading physical coefficient remains undetermined.

\end{document}